\documentclass[preprint,11pt,margin=2cm]{elsarticle}
\usepackage{tikz}
\usetikzlibrary{matrix}

\usepackage{amssymb}
\usepackage{amsmath}
\usepackage{mathtools}
\usepackage{stmaryrd} 
\usepackage{xcolor}
\usepackage{lineno}
\usepackage{subcaption}
\graphicspath{{figures/}} 
\usepackage[a4paper]{geometry}
\newdefinition{rem}{Remark}

\definecolor{darkred}{RGB}{139,0,0}

\tikzset{
  legtxt/.style={font=\footnotesize}, 
  legboxA/.style={draw=black, fill=yellow!30, dashed, line width=0.4pt},
  legboxG/.style={draw=black, fill=red!30, line width=0.4pt},
  leglineP/.style={dotted, line width=0.6pt},
  leglineR/.style={red, line width=0.8pt},
  leglineB/.style={blue, line width=0.8pt},
  leglineK/.style={black, line width=0.8pt},    
  leglineDarkR/.style={darkred, line width=0.8pt},
}
\newcommand{\legrect}[1]{\tikz[baseline=-0.6ex]\draw[#1] (0,0) rectangle (4.2mm,2.0mm);}
\newcommand{\legline}[1]{\tikz[baseline=-0.6ex]\draw[#1] (0,0) -- (6.5mm,0);}

\usetikzlibrary{arrows, arrows.meta, calc}

\definecolor{meshOne}{HTML}{5E6C84}
\definecolor{meshTwo}{HTML}{A6761D}

\definecolor{trueBoundary}{HTML}{000000}
\definecolor{trueDomain}{HTML}{ECEDED}

\definecolor{activeOne}{HTML}{CFE1F2}
\definecolor{activeTwo}{HTML}{F2D7A3}

\definecolor{projectionGray}{HTML}{62666A}

\definecolor{surrogateD}{HTML}{0072B2}
\definecolor{surrogateN}{HTML}{009E73}
\definecolor{surrogateC}{HTML}{D55E00}

\definecolor{physicalD}{HTML}{304F6B}
\definecolor{physicalN}{HTML}{365B40}
\definecolor{physicalC}{HTML}{854536}

\definecolor{projectionSlave}{HTML}{657E91}

\definecolor{projectionContact}{HTML}{9A8467}

\definecolor{projectionMaster}{HTML}{7F788B}

\newcommand{\LegendLine}[3]{%
    \tikz[baseline=-0.6ex]
    \draw[draw=#1,line width=#2,#3] (0,0)--(0.65,0);%
}

\newcommand{\LegendArrow}[2]{%
    \tikz[baseline=-0.6ex]
    \draw[-{Latex[length=1.5mm]},draw=#1,line width=#2]
    (0,0)--(0.65,0);%
}

\newcommand{\LegendPatch}[3]{%
    \tikz[baseline=-0.6ex]
    \path[
        fill=#1,
        draw=#2,
        fill opacity=#3,
        draw opacity=1
    ]
    (0,-0.10) rectangle (0.50,0.10);%
}

\usepackage{pgfplots}
\usepackage{graphicx}
 \usepackage{booktabs}
\pgfplotsset{compat=1.18}

\journal{CMAME}

\begin{document}

\begin{frontmatter}

\title{An immersed isogeometric approach to contact mechanics: Shifted Boundary Methods and local multipatch refinement}

\author[UPC,CIMNE]{Andrea Gorgi}
\author[PSU]{Kangan Li}
\author[UPC,CIMNE]{Nicolò Antonelli \corref{cor1}}
\author[UPC,CIMNE]{Alejandro Cornejo}
\author[UPC,CIMNE]{Riccardo Rossi}
\author[Duke]{Guglielmo Scovazzi}

\cortext[cor1]{Corresponding author: nantonelli@cimne.upc.edu}

\address[UPC]{Universitat Politècnica de Catalunya - BarcelonaTech (UPC), ETSECCPB, Campus Nord UPC, 08034 Barcelona, Spain}
\address[CIMNE]{Centre Internacional de Mètodes Numèrics a l'Enginyeria (CIMNE), Campus Nord UPC, 08034 Barcelona, Spain}
\address[PSU]{The Pennsylvania State University, Department of Geosciences, USA}
\address[Duke]{Duke University, Department of Civil and Environmental Engineering, USA}

\begin{abstract}
This work develops immersed isogeometric formulations for frictionless contact between elastic bodies represented by independent, non-matching spline discretizations. A biased one-pass master--slave
Nitsche formulation with segmentation-based mortar integration couples the
bodies without requiring matching background meshes, parametrizations,
surrogate boundaries, or a common computational contact interface. Within this common enforcement framework, two immersed contact formulations are developed and assessed: the Shifted Boundary Method (SBM), which transfers contact quantities through shifted operators, and the Gap-Shifted Boundary Method (Gap–SBM), which reconstructs the omitted geometrical region and evaluates contact contributions on the physical interface. We also extend Gap--SBM multipatch coupling to box-localized refinement,
enabling independent choices of mesh size and spline degree near contact
and in the surrounding bulk.

The formulations are assessed in two-dimensional, small-strain linear
elasticity through contact patch tests, a Hertzian cylinder benchmark,
and a gear--pinion application. In the rotated patch test, the standard closest-point projection leads to incomplete contact-traction transfer near contact corners. While an alternative SBM boundary projection recovers the uniform stress state to numerical precision by exploiting the particular constant-stress configuration, the Gap--SBM achieves the same accuracy through direct reconstruction of the physical contact interface. In the Hertzian
benchmark, both approaches yield comparable contact-pressure convergence.
Box-localized refinement reproduces the uniformly refined contact response
with substantially fewer global degrees of freedom, while increasing the
approximation degree in the coarse region improves agreement with the
uniformly refined displacement field. These results distinguish the effects
of immersed contact geometry and localized approximation on contact
accuracy and computational efficiency.
\end{abstract}

\begin{keyword}
Shifted Boundary Method \sep Gap--Shifted Boundary Method \sep Isogeometric Analysis \sep Frictionless Contact \sep Local multipatch refinement
\end{keyword}

\end{frontmatter}

\section{Introduction}
\label{sec:introduction}

The numerical simulation of contact mechanics remains challenging when
complex geometries, evolving contact regions, and strongly localized
stress fields must be resolved simultaneously
\cite{johnson1985contact}.
In conventional finite element and isogeometric formulations, contact
is typically enforced on body-fitted discretizations, so that the
computational boundaries coincide with the physical surfaces of the
interacting bodies
\cite{temizer2011contact,antolin2019apriori}.
Although this provides a natural setting for the evaluation of contact
kinematics and tractions, it also ties the computational discretization
to the geometry. Consequently, geometrical modifications or the need
for increased resolution in a small contact region may require
mesh regeneration or nontrivial local refinement procedures.

Isogeometric Analysis (IGA) is particularly attractive for contact
mechanics because spline-based approximation spaces provide
high-order accuracy, enhanced smoothness, and an exact representation
of many CAD geometries
\cite{hughes2005isogeometric,cottrell2009isogeometric}.
These properties are especially advantageous in contact problems,
where the accurate evaluation of surface normals, gaps, and tractions
plays a central role
\cite{temizer2011contact,hu2018skew,seitz2016isogeometric}.
At the same time, the construction of analysis-suitable body-fitted
spline parametrizations for complex geometries remains a significant
practical limitation. This has motivated the development of trimmed,
immersed, and embedded isogeometric approaches, in which the physical
geometry is partially or fully decoupled from the underlying
approximation space
\cite{kim2009isogeometric,schmidt2012isogeometric,
schillinger2012isogeometric,villeda2026embedded}.

Among immersed approaches, the Shifted Boundary Method (SBM) avoids
direct integration over arbitrarily small cut elements by replacing
the physical domain with a surrogate domain whose boundary
conforms to the background discretization.
Boundary conditions are transferred between the physical and
surrogate boundaries through suitable projection maps and
Taylor-based shifted operators
\cite{main2018shifted,main2018shifted2}.
The method was subsequently analyzed and extended to higher-order
approximations and solid mechanics
\cite{atallah2020second,atallah2021analysis,atallah2021shifted,
atallah2022high,atallah2024nonlinear}.
Its extension to IGA showed that the smoothness and high-order
derivatives available in spline spaces can be naturally exploited
within the shifted formulation
\cite{antonelli2024shifted}.
More recently, the SBM has also been extended to contact mechanics,
including Signorini-type and internal contact problems
\cite{li2025shiftedcontact}.

Contact between independently immersed bodies combines the
geometrical challenges of immersed contact with those associated
with non-matching contact discretizations. In an immersed setting,
the computational contact boundary does not in general coincide
with the physical contact surface, and contact quantities must
therefore be consistently related across distinct geometrical
representations \cite{li2025shiftedcontact}. When the two bodies are
discretized independently, their computational contact boundaries
are additionally non-matching, so that no unique discrete interface
is naturally available for the evaluation of the contact interaction.

More generally, contact between non-matching surface discretizations
has motivated the development of mortar methods, which provide a
variational framework for transferring contact quantities between
independent meshes
\cite{popp2014dual,seitz2016isogeometric}.
Accurate numerical integration is a central aspect of such
formulations because the element boundaries on the two interacting
surfaces generally do not coincide
\cite{farah2015segment}.
For independently immersed bodies, these difficulties are compounded
by the fact that the computational and physical contact surfaces
are themselves geometrically distinct.

Nitsche-type formulations provide an attractive framework for the
weak enforcement of unilateral contact constraints without
introducing independent Lagrange-multiplier unknowns
\cite{chouly2013nitsche,chouly2015symmetric}.
Nitsche formulations have been applied to frictionless contact in
standard finite element and isogeometric settings
\cite{chouly2013nitsche,chouly2015symmetric,hu2018skew},
as well as to contact along embedded interfaces
\cite{annavarapu2014nitsche}.
For independently immersed bodies, however, their application must
also account for the absence of a common computational contact
interface and for the distinct geometrical representations associated
with the two contacting sides. Addressing this issue within an
isogeometric SBM framework constitutes one of the main objectives
of the present work.

A complementary treatment of the geometrical discrepancy between
surrogate and physical boundaries is provided by the
Gap-Shifted Boundary Method (Gap--SBM) \cite{collins2026gap}.
In contrast to the standard SBM, where the geometrical discrepancy
is accounted for through shifted boundary operators, the Gap--SBM
reconstructs the region separating the surrogate and physical
boundaries through integration-only cells.
No additional approximation degrees of freedom are introduced,
while weak-form contributions can be evaluated on the reconstructed
physical geometry.
The method was introduced to recover optimal accuracy for
boundary-value problems particularly sensitive to the
surrogate-boundary approximation
and was subsequently extended to an isogeometric setting
\cite{gorgi2026isogeometric}.
Recent developments have further demonstrated its applicability
to solid-mechanics problems, including linear elasticity,
hyperelasticity, and elastoplasticity
\cite{li2026gap}.

The Gap--SBM reconstruction also provides a mechanism for coupling
independently discretized spline patches. Classical isogeometric
mortar formulations provide an established approach to the coupling
of non-matching patches
\cite{brivadis2015isogeometric}.
Within the Gap--SBM framework, patches characterized by different
mesh sizes, polynomial degrees, parametrizations, and interface
locations can instead be coupled without requiring matching knot
vectors or watertight spline parametrizations
\cite{antonelli2026isogeometric}.
This capability is particularly attractive for contact mechanics,
where large stress and traction gradients are typically confined
to relatively small regions surrounding the active contact zone.
Local refinement has therefore received increasing attention in
isogeometric contact formulations, including hierarchical NURBS
and embedded boundary-layer approaches
\cite{temizer2016hierarchical,villeda2026embedded}.

Building on the existing SBM formulation for contact mechanics~\cite{li2025shiftedcontact}
and on the extension of the SBM to Isogeometric Analysis~\cite{antonelli2024shifted},
the present work addresses frictionless two-body contact in an immersed
isogeometric setting. Each interacting body is represented by its own spline
background discretization and retains an independent active domain, surrogate
boundary, parametrization, mesh resolution, and polynomial degree. No matching
condition is imposed between the two discrete contact representations and, in
general, no common computational contact interface is available.

The contact interaction is treated through a biased one-pass master--slave
construction. The slave surrogate boundary, the physical slave interface, the
physical master interface, and the master surrogate boundary are connected
through the corresponding projection maps, while segmentation-based mortar
integration resolves the discretization breakpoints of both contacting sides.
This construction is used as a common enforcement framework rather than as the
main novelty of the present work. Within it, standard SBM and Gap--SBM
treatments of the immersed contact geometry are formulated and compared. The
SBM evaluates contact through shifted quantities associated with the surrogate
geometry, whereas the Gap--SBM reconstructs the omitted region and evaluates
the corresponding terms on the reconstructed physical interface. Keeping the
one-pass Nitsche and mortar structures common to both formulations provides a
controlled setting in which the consequences of these two geometrical
treatments can be assessed.

A second focus of this work is the spatial localization of the spline
discretization around the contact region. Local and varying-order refinement
strategies are already established in isogeometric contact
analysis~\cite{temizer2016hierarchical,agrawal2025varyingorder}, and the
Gap--SBM multipatch formulation already permits independent spline patches with
different mesh sizes and polynomial degrees~\cite{antonelli2026isogeometric}.
Here, this latter construction is extended to a box-localized strategy in which
the fine background discretization itself is restricted to prescribed regions
of interest. The resulting configuration permits $h$ and $p$ to be selected
independently in the contact region and in the surrounding bulk without
propagating the fine discretization throughout the complete immersed body.

The numerical investigation is restricted to two-dimensional,
small-deformation frictionless contact between linearly elastic bodies. This
setting is used to separate the effects of the immersed contact geometry,
spline approximation order, and localized multipatch refinement. Extension to
three-dimensional contact would additionally require robust Gap--SBM and mortar
segmentation over non-matching surfaces and is left for future work.

The main contributions of the present work are threefold:
\begin{itemize}

    \item the extension of immersed SBM two-body contact to an isogeometric
    setting with independent, non-matching spline discretizations, together
    with the formulation and numerical assessment of a corresponding
    Gap--SBM contact treatment within the same one-pass Nitsche and
    segmentation-based mortar framework;

    \item the extension of Gap--SBM multipatch coupling to a box-localized
    refinement construction, enabling fine spline discretizations to be
    confined to prescribed contact regions and allowing mesh size and
    polynomial degree to be selected independently in the refined and
    surrounding patches;

    \item a systematic numerical assessment of the roles of immersed contact
    geometry, local resolution, and spline degree, including the comparison
    between SBM and Gap--SBM contact, the effect of contact-edge
    non-smoothness on higher-order approximation, and the accuracy--cost
    trade-off obtained through localized refinement.

\end{itemize}

The rotated patch test further highlights the sensitivity of SBM contact to the surrogate-to-physical boundary mapping near immersed corners. While the standard closest-point projection leads to a loss of patch-test exactness, an alternative boundary-projection strategy recovers the analytical solution in this particular uniform-stress configuration. In contrast, the Gap--SBM achieves the same numerical accuracy using its standard geometric reconstruction procedure.

The remainder of the paper is organized as follows.
Section~2 introduces the governing equations, the frictionless
contact conditions, and the main concepts underlying the SBM,
Gap--SBM, and multipatch coupling.
Section~3 presents the geometrical construction for independently
immersed bodies, the SBM and Gap--SBM contact formulations, and the
localized multipatch refinement strategy.
Section~4 reports the numerical investigations, including the
contact patch tests, the Hertzian benchmark, the refinement studies,
and the gear--pinion application.
Finally, Section~5 summarizes the main conclusions.

\section{Preliminaries} \label{sec:preliminaries}
\newcommand{\uTilde}{\Tilde{\mathbf{u}}}
\newcommand{\Bu}{\mathbf{u}}
\newcommand{\xTilde}{\Tilde{\mathbf{x}}}
\newcommand{\Bx}{\mathbf{x}}
\newcommand{\Bn}{\mathbf{n}}
\newcommand{\Bsigma}{\boldsymbol{\sigma}}

\subsection{Governing Equations of Linear Elasticity} \label{Linear Elasticity Problem}

Let $\Omega \subset \mathbb{R}^{d}$ be an open, bounded domain representing the elastic body, with boundary $\partial \Omega = \Gamma = \Gamma_D \cup \Gamma_N$, where $\Gamma_D$ and $\Gamma_N$ denote the Dirichlet and Neumann parts of the boundary, respectively, and $\Gamma_D \cap \Gamma_N = \emptyset$. The strong form of the linear elasticity problem is defined as:
\begin{equation}
\begin{aligned} \label{strong form elastic problem}
- \nabla \cdot \boldsymbol{\sigma}(\mathbf{u}) &= \mathbf{f} \quad &&\text{in } \Omega, \\
\mathbf{u} &= \mathbf{u}_D \quad &&\text{on } \Gamma_D, \\
\boldsymbol{\sigma}(\mathbf{u}) \cdot \mathbf{n} &= \mathbf{t}_N \quad &&\text{on } \Gamma_N,
\end{aligned}
\end{equation}
where $\mathbf{u} : \Omega \rightarrow \mathbb{R}^d$ is the displacement field, $\mathbf{f}$ is the body force per unit volume, and $\mathbf{n}$ is the outward unit normal to the boundary.

The Cauchy stress tensor $\boldsymbol{\sigma}(\mathbf{u})$ is related to the linearized strain tensor via the constitutive relation:
\begin{equation}
\boldsymbol{\sigma}(\mathbf{u}) = \mathbb{D} : \boldsymbol{\varepsilon}(\mathbf{u}),
\end{equation}
where the strain tensor under small strains is defined as
\begin{equation}
\boldsymbol{\varepsilon}(\mathbf{u}) := \frac{1}{2} \left( \nabla \mathbf{u} + (\nabla \mathbf{u})^{T} \right),
\end{equation}
and $\mathbb{D}$ is the fourth-order elasticity tensor. In the case of linear isotropic elasticity, $\mathbb{D}$ is constant and the stress is given by:
\begin{equation}
\boldsymbol{\sigma}(\mathbf{u}) = 2\mu \boldsymbol{\varepsilon}(\mathbf{u}) + \lambda \, \text{tr}(\boldsymbol{\varepsilon}(\mathbf{u})) \mathbf{I},
\end{equation}
where $\lambda$ and $\mu$ are the Lamé parameters, $\text{tr}(\cdot)$ denotes the trace operator, and $\mathbf{I}$ is the identity tensor.

In this work, we restrict the analysis to the small-deformation regime and consider homogeneous, isotropic, linear elastic materials. In the presence of contact, the boundary decomposition introduced above is complemented by a candidate contact portion $\Gamma_C$. The equilibrium equations and the Dirichlet and Neumann conditions remain unchanged on the corresponding parts of the boundary, whereas additional unilateral conditions must be imposed on $\Gamma_C$. The contact kinematics and the associated Hertz--Signorini--Moreau conditions are introduced in Sec.~\ref{subsec:contact_notation}.


\subsection{Contact notation and Signorini conditions}
\label{subsec:contact_notation}

Let $\Omega \subset \mathbb{R}^{d}$, with $d=2$ in this work, denote an elastic
body with boundary $\Gamma=\partial\Omega$, partitioned as
\begin{equation}
    \Gamma = \Gamma_D \cup \Gamma_N \cup \Gamma_C ,
    \qquad
    \Gamma_D \cap \Gamma_N =
    \Gamma_D \cap \Gamma_C =
    \Gamma_N \cap \Gamma_C = \emptyset ,
\end{equation}
where $\Gamma_D$, $\Gamma_N$, and $\Gamma_C$ denote the Dirichlet, Neumann,
and candidate contact boundaries, respectively.

We first introduce the notation through the Signorini problem, namely
frictionless contact between an elastic body and a rigid obstacle
$\Gamma_0$.
For $\mathbf{x}\in\Gamma_C$, let
$\mathbf{x}_0=\Pi_{\Gamma_0}(\mathbf{x})$ denote its closest-point projection
onto the obstacle, and let $\mathbf{n}$ be the outward unit normal to
$\Gamma_C$.
Under the small-displacement assumption adopted throughout this work,
$\mathbf{n}$ and $\Pi_{\Gamma_0}$ are evaluated in the reference configuration
and kept fixed within each linearization step.
The initial normal gap is
\begin{equation}
    g_{N,0}(\mathbf{x})
    =
    \left(\mathbf{x}_0-\mathbf{x}\right)\cdot\mathbf{n},
\end{equation}
and the corresponding displaced gap is approximated as
\begin{equation}
    g_N(\mathbf{u})
    =
    g_{N,0}-\mathbf{u}\cdot\mathbf{n}.
    \label{eq:normal_gap_signorini}
\end{equation}
The sign convention is such that $g_N>0$ denotes separation, $g_N=0$ closed
contact, and $g_N<0$ penetration.

For frictionless contact, the normal contact pressure is defined as
\begin{equation}
    p_N(\mathbf{u})
    =
    -\mathbf{n}\cdot
    \boldsymbol{\sigma}(\mathbf{u})\mathbf{n},
    \label{eq:contact_pressure}
\end{equation}
so that $p_N>0$ corresponds to compression.
The contact traction is therefore
\begin{equation}
    \mathbf{t}_C
    =
    \boldsymbol{\sigma}(\mathbf{u})\mathbf{n}
    =
    -p_N\mathbf{n},
\end{equation}
while its tangential component vanishes,
\begin{equation}
    \left(\mathbf{I}-\mathbf{n}\otimes\mathbf{n}\right)
    \boldsymbol{\sigma}(\mathbf{u})\mathbf{n}
    =
    \mathbf{0}.
\end{equation}

The unilateral contact constraint is expressed through the
Hertz--Signorini--Moreau conditions
\begin{equation}
    g_N(\mathbf{u}) \geq 0,
    \qquad
    p_N(\mathbf{u}) \geq 0,
    \qquad
    p_N(\mathbf{u})\,g_N(\mathbf{u}) = 0
    \quad \text{on } \Gamma_C .
    \label{eq:hsm_conditions}
\end{equation}
Accordingly, the candidate contact boundary can be decomposed as
\begin{equation}
    \Gamma_C = \Gamma_C^{\mathrm a} \cup \Gamma_C^{\mathrm i},
    \qquad
    \Gamma_C^{\mathrm a} \cap \Gamma_C^{\mathrm i}=\emptyset ,
\end{equation}
with
\begin{equation}
    \Gamma_C^{\mathrm a}
    =
    \left\{
    \mathbf{x}\in\Gamma_C :
    g_N(\mathbf{u}) = 0
    \right\},
    \qquad
    \Gamma_C^{\mathrm i}
    =
    \left\{
    \mathbf{x}\in\Gamma_C :
    g_N(\mathbf{u}) > 0
    \right\}.
\end{equation}
On $\Gamma_C^{\mathrm a}$ a compressive contact pressure may develop, whereas
$p_N=0$ on $\Gamma_C^{\mathrm i}$.

\begin{figure}[t]
    \centering

    \begin{subfigure}[t]{0.4\textwidth}
        \centering
        \includegraphics[]{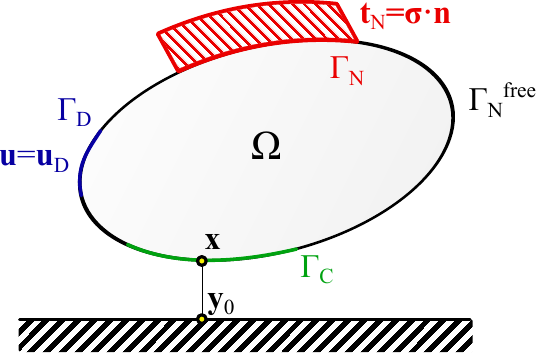}
        \caption{Signorini contact problem.}
        \label{fig:contact_notation_signorini}
    \end{subfigure}
    \hfill
    \begin{subfigure}[t]{0.4\textwidth}
        \centering
        \includegraphics[]{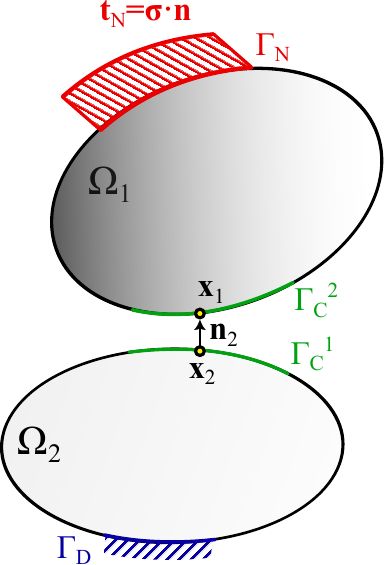}
        \caption{Two-body contact problem.}
        \label{fig:contact_notation_twobody}
    \end{subfigure}

    \caption{%
        Contact configurations considered in this work.
        \subref{fig:contact_notation_signorini}
        Signorini contact between a deformable body $\Omega$ and a rigid
        obstacle $\Gamma_0$.
        \subref{fig:contact_notation_twobody}
        Contact between two deformable bodies $\Omega^1$ and $\Omega^2$,
        initially separated by the normal gap $g_N$.
        Dirichlet, Neumann, free, and potential contact boundaries are
        indicated by $\Gamma_D$, $\Gamma_N$,
        $\Gamma_N^{\mathrm{free}}$, and $\Gamma_C$, respectively.
    }
    \label{fig:contact_notation}
\end{figure}

For later use, the same notation is extended to two deformable bodies.
Let $\mathbf{u}^+$ and $\mathbf{u}^-$ denote the displacement fields on the
two sides of a candidate contact interface, and define
\begin{equation}
    \llbracket \mathbf{u} \rrbracket
    =
    \mathbf{u}^+ - \mathbf{u}^- .
\end{equation}
The small-displacement normal gap is then written as
\begin{equation}
    g_N(\mathbf{u})
    =
    g_{N,0}
    +
    \llbracket \mathbf{u} \rrbracket\cdot\mathbf{n},
    \label{eq:normal_gap_twobody}
\end{equation}
so that the same complementarity conditions
\eqref{eq:hsm_conditions} apply to the two-body problem.
Figure~\ref{fig:contact_notation} summarizes the notation adopted for the
Signorini and two-body configurations.
Throughout the following two-body contact formulation, the superscripts \((+)\) and \((-)\) identify quantities associated with the master and slave bodies, respectively, i.e., \((\cdot)^+ \equiv (\cdot)^{\mathrm{m}}\) and \((\cdot)^- \equiv (\cdot)^{\mathrm{s}}\). This convention is adopted consistently in the subsequent SBM and Gap–SBM formulations.

\newlength{\ContactFigureHeight}
\setlength{\ContactFigureHeight}{5.0cm}

\definecolor{contactBlue}{RGB}{45,105,170}
\definecolor{contactGreen}{RGB}{0,150,115}
\definecolor{contactOrange}{RGB}{220,100,40}
\definecolor{contactGrey}{RGB}{80,105,115}
\tikzset{
    contactlabel/.style={
        font=\footnotesize,
        inner sep=0.8pt,
        fill opacity=0.90,
        text opacity=1
    },
    domainlabel/.style={
        font=\small,
        inner sep=0pt
    },
    pointlabel/.style={
        font=\footnotesize,
        inner sep=0.5pt,
        fill opacity=0.90,
        text opacity=1
    }
}

\subsection{The Shifted Boundary Method paradigm}
\label{subsec:sbm_preliminaries}
For completeness, we briefly recall the geometrical construction underlying
the SBM \cite{main2018shifted,atallah2020second,atallah2021shifted,
antonelli2024shifted}.
The physical domain $\Omega$ is replaced by a nearby surrogate domain
$\widetilde{\Omega}$, composed of elements of the background discretization,
whose boundary $\widetilde{\Gamma}$ is aligned with the computational mesh.
This construction avoids arbitrarily small cut elements, while the geometrical
discrepancy between the surrogate and physical boundaries is accounted for
through suitable mappings and shifted boundary operators.

\begin{figure}[htb]
    \centering
    \vspace{0.5em}
\begin{minipage}{0.8\textwidth}
  \centering
  \footnotesize
  \begin{tikzpicture}[scale=1]

    \newcommand{\legarrow}[1]{\tikz[baseline=-0.5ex]\draw[->, thick, draw=#1] (0,0.15) -- +(0.5,0);}

    \definecolor{legRed}{RGB}{128,0,0}
    \definecolor{legBlue}{RGB}{0,0,255}
    \definecolor{legGreen}{RGB}{0,128,0}
    \definecolor{legGray}{gray}{0.6}
    \definecolor{legLightBlue}{RGB}{51,153,255}
    \definecolor{legRedDot}{RGB}{204,0,0}

    \matrix[
  matrix of nodes,
  nodes={anchor=west},
  column sep=6mm,
  row sep=1.5mm
]{
  \legrect{legboxA} & Active elements &
  \tikz[baseline=-0.5ex]\fill[legLightBlue] (0,0) circle[radius=2pt]; & Elemental Gauss Points &
  \legline{ultra thick, draw=legRed} & Surrogate boundary \\
  
  \legarrow{legGreen} & Projections &
  \tikz[baseline=-0.5ex]\fill[legRedDot] (0,0) circle[radius=2pt]; & Boundary Gauss Points &
  \legline{ultra thick, draw=legBlue} & True boundary & & \\
};
  \end{tikzpicture}
\end{minipage}

    \begin{subfigure}[b]{0.45\textwidth}
        \centering
        \includegraphics[width=\textwidth, trim={0.5cm, 0.5cm, 0.5cm, 0.5cm}, clip]
        {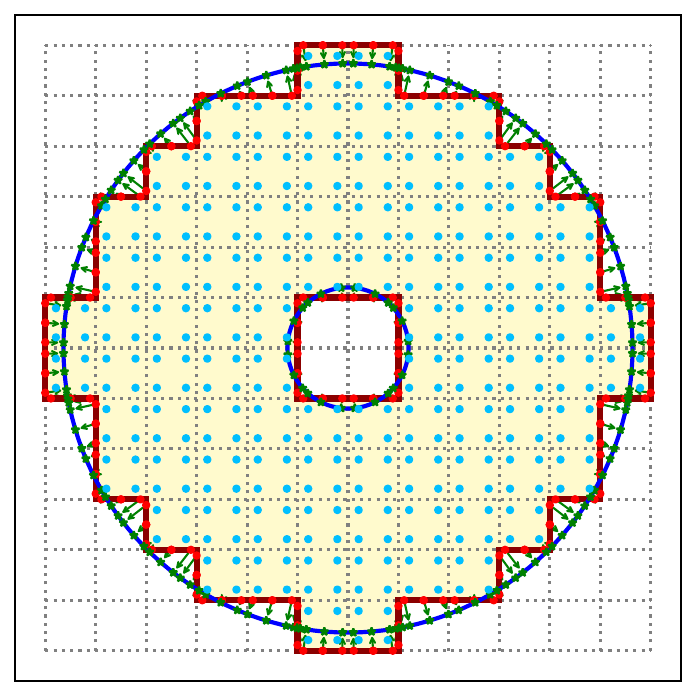}
        \caption{Surrogate and true boundaries with active elements and Gauss points.}
        \label{fig:sbm-full}
    \end{subfigure}
    \hspace{0.05\textwidth}
    \begin{subfigure}[b]{0.45\textwidth}
        \centering
        \includegraphics[width=\textwidth]{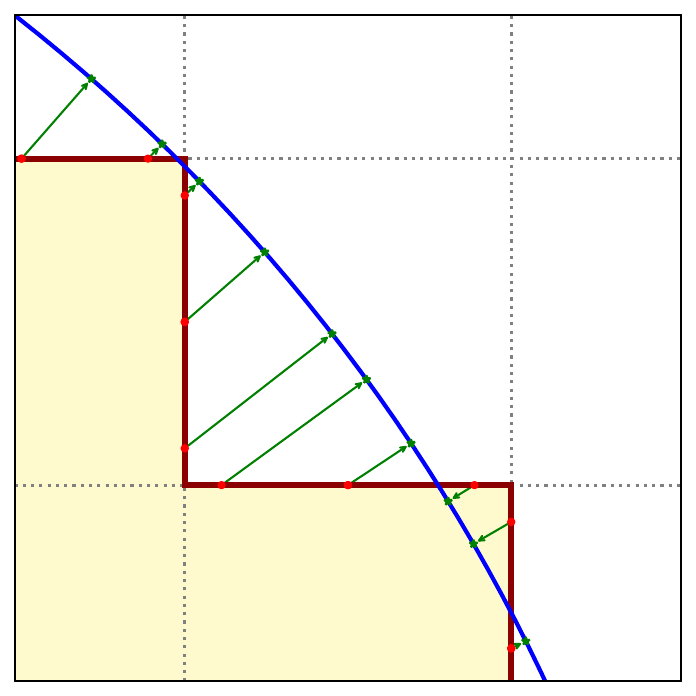}
        \caption{Zoomed view of projections from surrogate to true boundary.\newline}
        \label{fig:sbm-zoom}
    \end{subfigure}
    \caption{Visualization of the SBM for B-splines of order $p=1$. (a) Full domain with active elements and boundary geometry. (b) Detail showing projection of boundary Gauss points onto the true geometry. Adapted from~\cite{gorgi2026isogeometric}.}
    \label{fig:sbm-overview}
\end{figure}

The standard SBM construction is illustrated in
Fig.~\ref{fig:sbm-overview}.
Starting from a background discretization containing the physical domain,
a set of active elements is selected to define the surrogate domain
$\widetilde{\Omega}$.
Different selection strategies can be adopted, including inner, outer, and
optimized surrogate-domain constructions \cite{yang2024optimal}.
The boundary $\widetilde{\Gamma}=\partial\widetilde{\Omega}$ then constitutes
the computational boundary on which the corresponding weak boundary terms
are evaluated.

Each point $\widetilde{\mathbf{x}}\in\widetilde{\Gamma}$ is associated with
a point $\mathbf{x}\in\Gamma$ on the physical boundary through a suitable
projection map.
The corresponding shift vector is defined as
\begin{equation}
    \mathbf{d}(\widetilde{\mathbf{x}})
    =
    \mathbf{x}-\widetilde{\mathbf{x}}.
\end{equation}

The geometrical discrepancy is accounted for by extending discrete fields
from the surrogate boundary to the corresponding physical boundary through
Taylor expansions.
For the two-body contact setting considered in this work, the extension is
performed independently for each body $\alpha\in\{s,m\}$.
Given a discrete spline field $\mathbf{w}_h^\alpha$, its shifted evaluation
at $\mathbf{x}^\alpha
=\widetilde{\mathbf{x}}^\alpha+\mathbf{d}^\alpha$
is defined as
\begin{equation}
    S_h^\alpha(\mathbf{w}_h^\alpha)(\mathbf{x}^\alpha)
    =
    \sum_{k=0}^{p_\alpha}
    \frac{1}{k!}
    \left[
        (\mathbf{d}^\alpha\cdot\nabla)^k
        \mathbf{w}_h^\alpha
    \right](\widetilde{\mathbf{x}}^\alpha),
    \label{eq:sbm_taylor_extension}
\end{equation}
where $p_\alpha$ denotes the spline degree of body $\alpha$ and
$\mathbf{d}^\alpha$ is the corresponding shift vector, held fixed
when evaluating the directional derivatives.

This operator provides the shifted displacement traces employed in the
contact formulation developed in Sec.~3.2.
The discrete problem can therefore be assembled on the surrogate domain,
with the physical boundary conditions accounted for through the
corresponding shifted quantities.

For a detailed derivation of the SBM, the reader is referred to~\cite{main2018shifted}. Its extension to Isogeometric Analysis was investigated in~\cite{antonelli2024shifted}. In this setting, the high regularity and high-order approximation properties of spline basis functions are particularly well suited to the construction of the shifted operators, allowing higher-order extensions from the surrogate to the physical boundary.

\subsection{The Gap-Shifted Boundary Method (Gap-SBM) Paradigm}
\label{subsec:gap_sbm_paradigm}

The Gap--SBM provides a
reconstruction-based extension of the SBM paradigm
\cite{collins2026gap,gorgi2026isogeometric,li2026gap}.
While the standard SBM solves the problem on the surrogate domain
$\widetilde{\Omega}$ and accounts for the physical boundary through shifted
operators on $\widetilde{\Gamma}$, the Gap--SBM explicitly reconstructs the
geometrical region separating the surrogate and physical boundaries.
This geometrical reconstruction also restores optimal $L^2$ convergence for
Neumann problems, for which the standard SBM may exhibit an $O(h^p)$ rate
rather than the optimal $O(h^{p+1})$
\cite{collins2026gap,gorgi2026isogeometric}.

Starting from an internal surrogate domain $\widetilde{\Omega}$, the endpoints
of each surrogate-boundary edge are projected onto the corresponding physical
boundary $\Gamma$.
The surrogate edge, its projected counterpart, and the associated lateral
projection segments define a curvilinear gap element.
The reconstructed computational domain is therefore
\begin{equation}
    \Omega_h
    =
    \widetilde{\Omega}
    \cup
    \widetilde{\Omega}^{\mathrm{gap}},
\end{equation}
where $\widetilde{\Omega}^{\mathrm{gap}}$ denotes the union of the reconstructed
gap elements.
These elements can be parametrized using curvilinear mappings, such as Coons
patches, to define the corresponding quadrature rules.

\begin{figure}[htb!]
    \centering

    \begin{minipage}{0.82\textwidth}
        \centering
        \begin{tikzpicture}[legtxt]
            \matrix[
                matrix of nodes,
                nodes={anchor=west},
                column sep=4mm,
                row sep=0.3mm
            ]{
                \legrect{legboxA} & Active elements &
                \legrect{legboxG} & Gap elements &
                \legline{leglineB} & True boundary \\
                
                \legline{leglineDarkR} & Surrogate boundary &
                \legline{leglineP} & Background mesh &
                \legline{leglineK} & Gap interfaces \\
            };
        \end{tikzpicture}
    \end{minipage}

    \vspace{0.5em}

    \begin{subfigure}[t]{0.43\textwidth}
        \centering
        \includegraphics[
            width=\linewidth,
            trim={0.5cm 0.5cm 0.5cm 0.5cm},
            clip
        ]{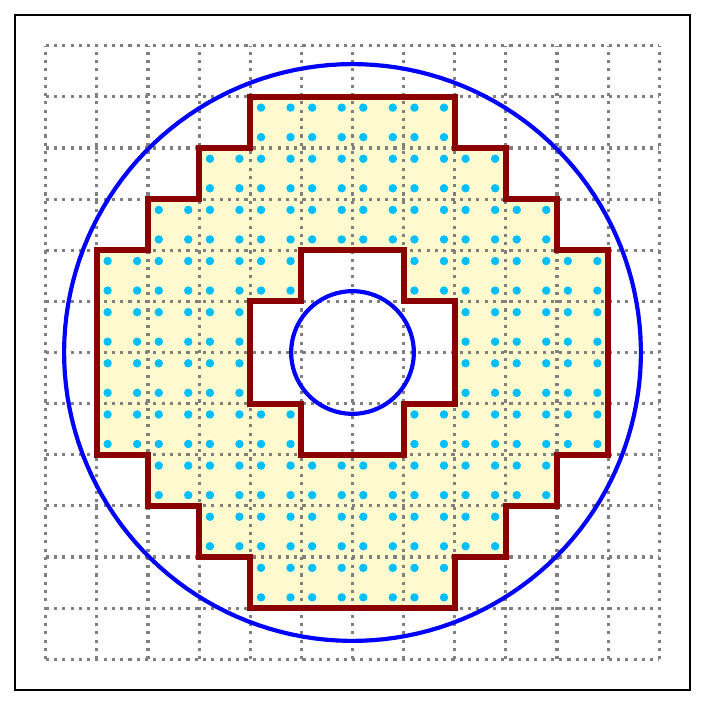}
        \caption{Surrogate domain and boundary.}
        \label{fig:gap_sbm_surrogate}
    \end{subfigure}
    \hfill
    \begin{subfigure}[t]{0.43\textwidth}
        \centering
        \includegraphics[
            width=\linewidth,
            trim={0.5cm 0.5cm 0.5cm 0.5cm},
            clip
        ]{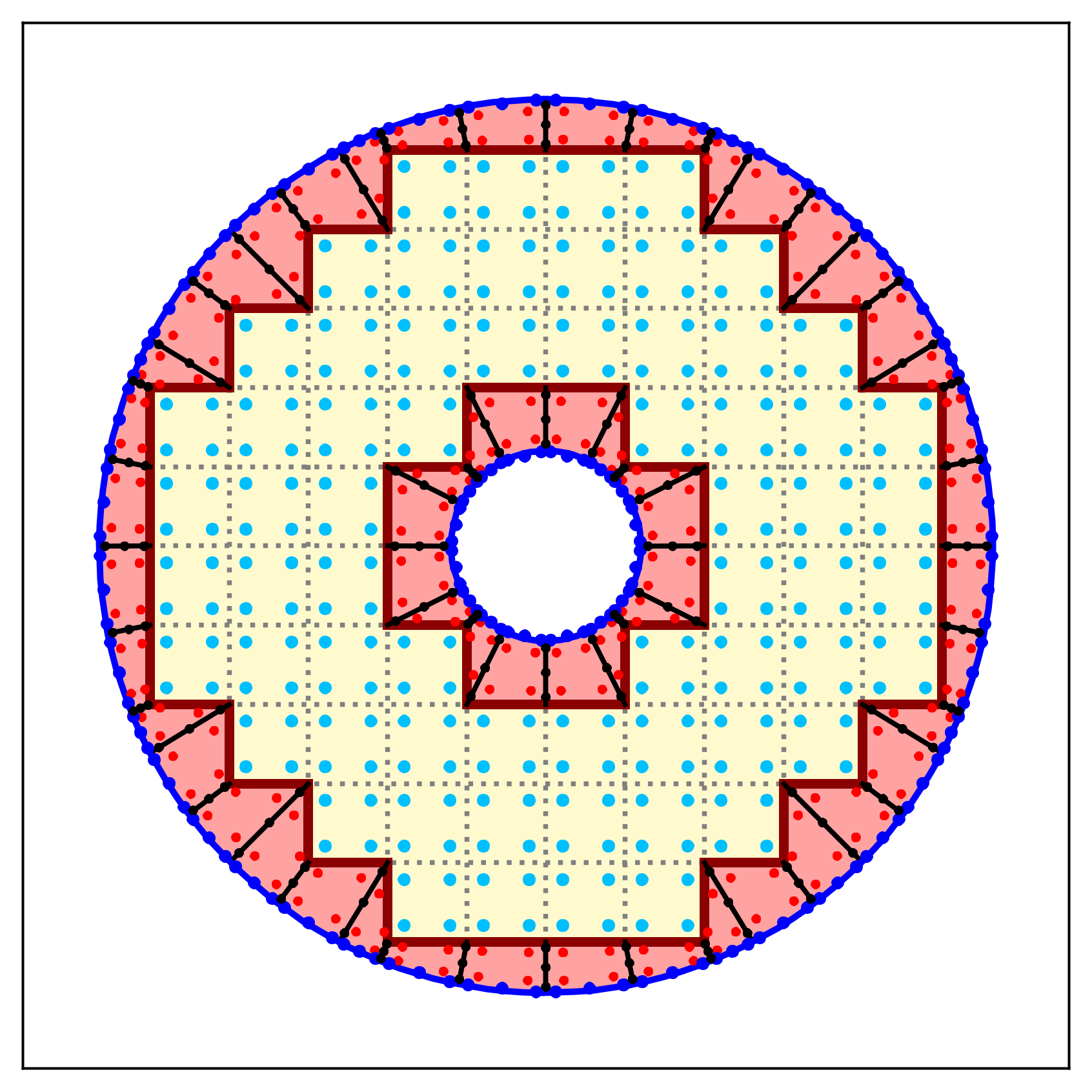}
        \caption{Reconstructed Gap--SBM domain.}
        \label{fig:gap_sbm_reconstructed}
    \end{subfigure}

    \caption{
        Schematic representation of the Gap--SBM construction.
        Starting from the internal surrogate domain
        $\widetilde{\Omega}$ and its boundary
        $\widetilde{\Gamma}$,
        panel~\subref{fig:gap_sbm_surrogate} shows the geometrical
        discrepancy with the physical boundary $\Gamma$.
        In panel~\subref{fig:gap_sbm_reconstructed}, this region is filled
        with integration-only gap elements, allowing quadrature to be
        performed over the reconstructed physical domain without introducing
        additional degrees of freedom.
        Adapted from~\cite{gorgi2026isogeometric}.
    }
    \label{fig:gap_sbm_workflow}
\end{figure}
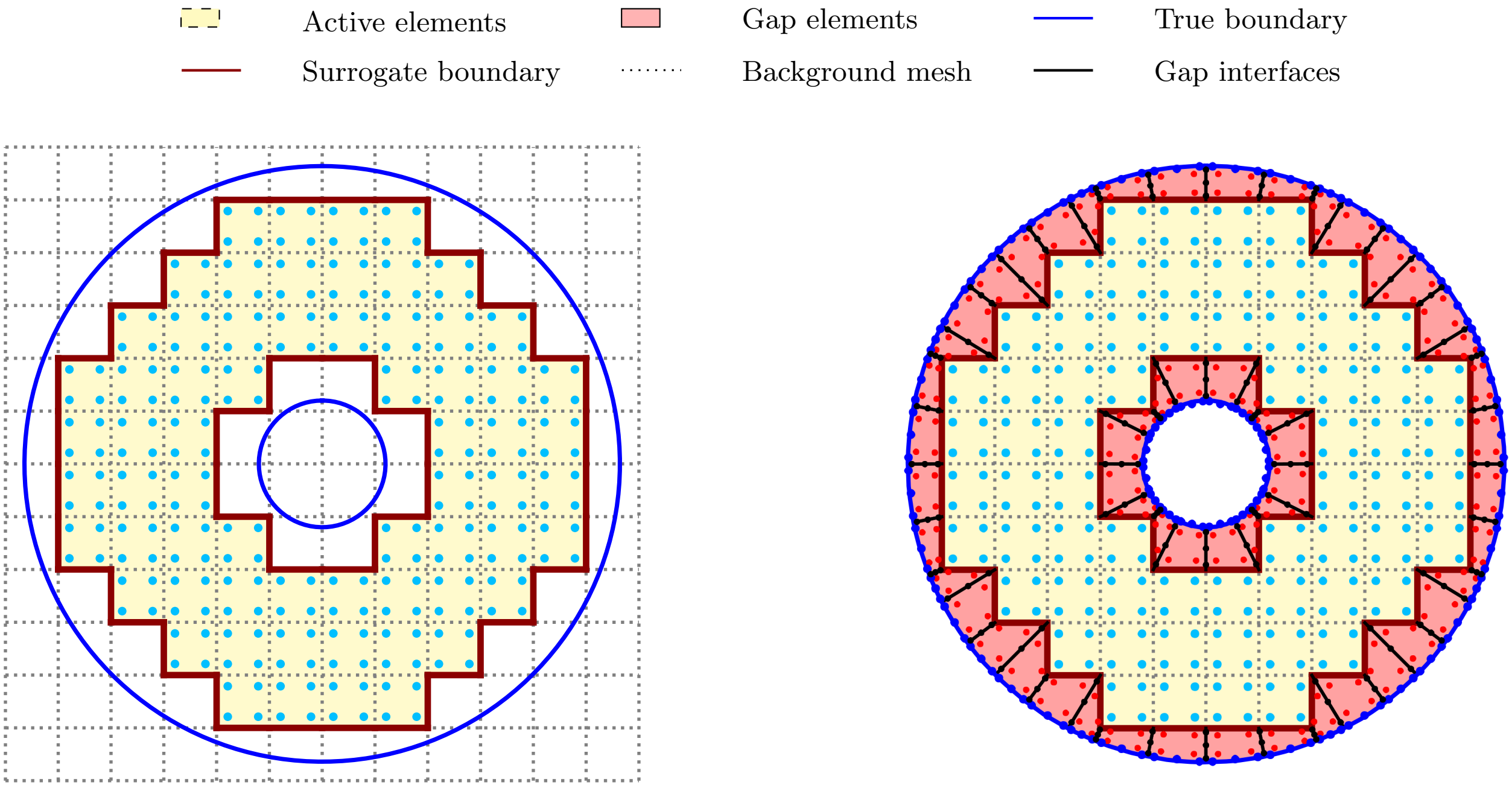
A key feature of the Gap--SBM is that the reconstructed gap elements are
introduced only for numerical integration.
No additional approximation degrees of freedom are added, and the discrete
fields defined on the surrogate discretization are extended into the gap
region through suitable high-order extensions.
Weak-form contributions can consequently be evaluated on the reconstructed
physical geometry while retaining the approximation space of the original
surrogate discretization.

The construction is illustrated in Fig.~\ref{fig:gap_sbm_workflow}.
In contrast to the standard SBM, which retains the surrogate geometry and
accounts for the boundary discrepancy through shifted operators, the Gap--SBM
recovers the omitted geometrical region explicitly in the numerical
integration.
This distinction has been shown to improve the treatment of boundary
conditions whose accuracy is particularly sensitive to the geometrical
representation of the physical boundary
\cite{gorgi2026isogeometric}.
The same reconstruction concept has also been extended to solid-mechanics
problems \cite{li2026gap} and provides the basis for the multipatch coupling
strategy briefly recalled in the following subsection.

\subsection{Gap--SBM coupling of independent spline patches}
\label{subsec:gap_sbm_multipatch}

The Gap--SBM reconstruction has also been extended to the coupling of
independently discretized spline patches whose interfaces do not coincide
geometrically or parametrically \cite{antonelli2026isogeometric}.
Let $\Omega^{(1)}$ and $\Omega^{(2)}$ denote two neighboring patches equipped
with independent spline discretizations.
No matching of knot vectors, control points, polynomial degrees, or interface
discretizations is required.
Each patch retains its own approximation space, while the geometrical region
separating the corresponding computational boundaries is reconstructed through
the Gap--SBM procedure.

The reconstructed region provides the geometrical support required to evaluate
the coupling terms between the independent discretizations.
As in the single-domain Gap--SBM construction, the gap elements are introduced
only for numerical integration and do not carry additional degrees of freedom.
The discrete fields associated with the neighboring patches are extended into
the reconstructed region, and continuity between them is weakly enforced
through the corresponding interface formulation.
This allows non-matching patches with different mesh sizes and polynomial
degrees to coexist within the same computational model.

The original multipatch Gap--SBM formulation was introduced for the coupling of
independent patches across non-matching internal interfaces
\cite{antonelli2026isogeometric}.
In the present work, the same coupling principle is exploited in a different
setting, where local refinement patches are introduced in the vicinity of
exterior physical boundaries and, in particular, near candidate contact
regions.
The Gap--SBM reconstruction therefore provides not only the coupling between
the independently discretized patches, but also a convenient mechanism for
constructing locally refined immersed models without requiring the fine
discretization to extend throughout the complete body.

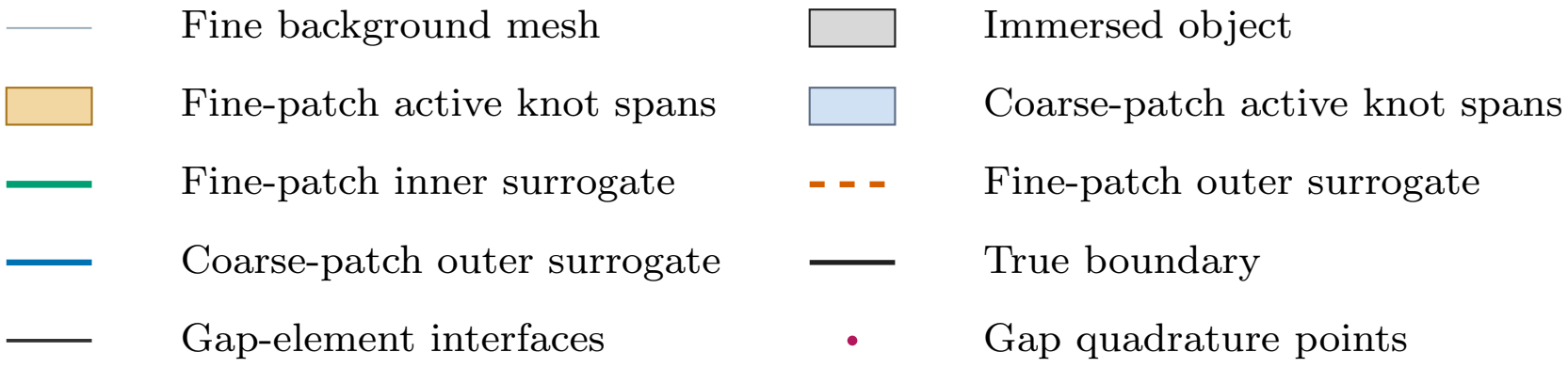
\begin{figure*}[htb!]
    \centering

    \begin{subfigure}[t]{0.235\textwidth}
        \centering
        \includegraphics[
            width=\linewidth,
            height=0.33\textheight,
            keepaspectratio
        ]{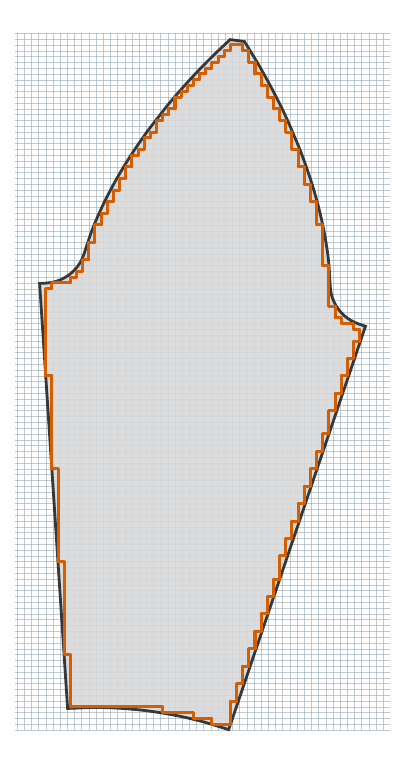}
        \caption{
            Fine background discretization and identification of the outer
            surrogate boundary.
        }
        \label{fig:multipatch_refinement_a}
    \end{subfigure}
    \hfill
    \begin{subfigure}[t]{0.235\textwidth}
        \centering
        \includegraphics[
            width=\linewidth,
            height=0.33\textheight,
            keepaspectratio
        ]{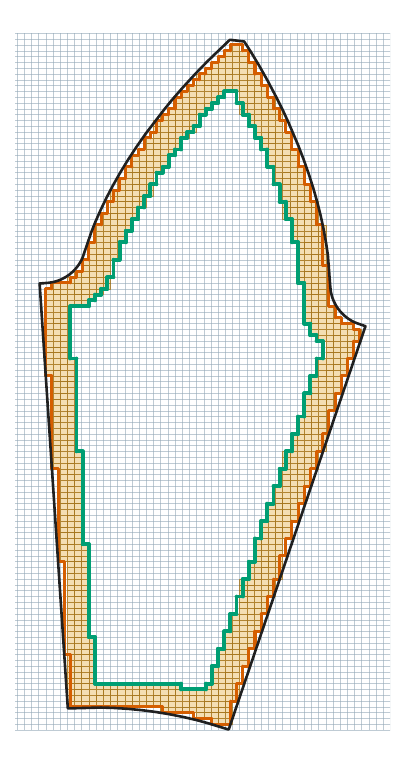}
        \caption{
            Definition of the fine boundary patch and its inner surrogate
            interface.
        }
        \label{fig:multipatch_refinement_b}
    \end{subfigure}
    \hfill
    \begin{subfigure}[t]{0.235\textwidth}
        \centering
        \includegraphics[
            width=\linewidth,
            height=0.33\textheight,
            keepaspectratio
        ]{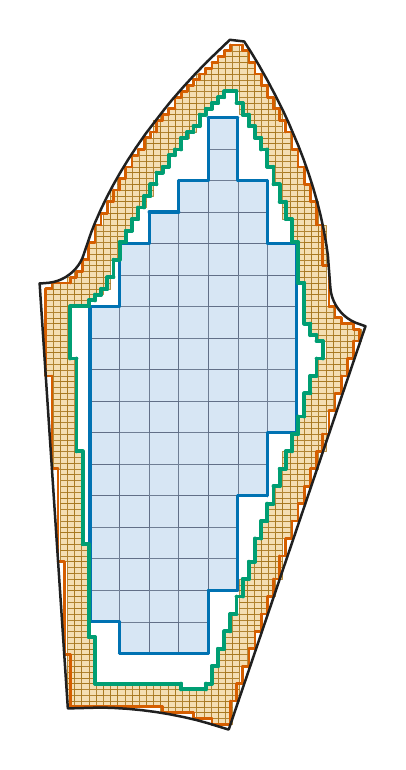}
        \caption{
            Construction of the coarser interior patch from the artificial
            interface.
        }
        \label{fig:multipatch_refinement_c}
    \end{subfigure}
    \hfill
    \begin{subfigure}[t]{0.235\textwidth}
        \centering
        \includegraphics[
            width=\linewidth,
            height=0.33\textheight,
            keepaspectratio
        ]{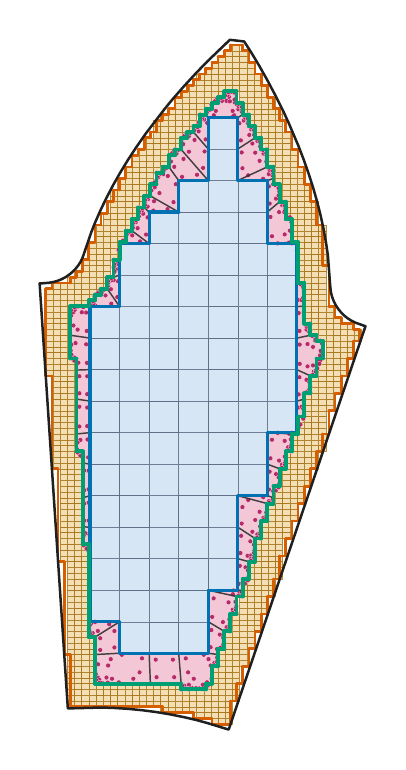}
        \caption{
            Final configuration and Gap--SBM coupling between the independent
            patches.
        }
        \label{fig:multipatch_refinement_d}
    \end{subfigure}

    \vspace{1.5mm}

    {\scriptsize
    \centering
    \begin{tikzpicture}[baseline]
    \matrix[
        column sep=5mm,
        row sep=1.0mm,
        nodes={anchor=west}
    ]{
        \draw[
            draw={rgb,255:red,145;green,167;blue,181},
            line width=0.35pt
        ] (0,0) -- (6mm,0); &
        \node{Fine background mesh}; &
        \draw[
            draw={rgb,255:red,32;green,32;blue,32},
            fill={rgb,255:red,216;green,216;blue,216}
        ] (0,-1.3mm) rectangle (6mm,1.3mm); &
        \node{Immersed object}; \\

        \draw[
            draw={rgb,255:red,166;green,118;blue,29},
            fill={rgb,255:red,242;green,215;blue,163}
        ] (0,-1.3mm) rectangle (6mm,1.3mm); &
        \node{Fine-patch active knot spans}; &
        \draw[
            draw={rgb,255:red,94;green,108;blue,132},
            fill={rgb,255:red,207;green,225;blue,242}
        ] (0,-1.3mm) rectangle (6mm,1.3mm); &
        \node{Coarse-patch active knot spans}; \\

        \draw[
            draw={rgb,255:red,0;green,158;blue,115},
            line width=1.4pt
        ] (0,0) -- (6mm,0); &
        \node{Fine-patch inner surrogate}; &
        \draw[
            draw={rgb,255:red,213;green,94;blue,0},
            line width=1.2pt,
            dashed
        ] (0,0) -- (6mm,0); &
        \node{Fine-patch outer surrogate}; \\

        \draw[
            draw={rgb,255:red,0;green,114;blue,178},
            line width=1.2pt
        ] (0,0) -- (6mm,0); &
        \node{Coarse-patch outer surrogate}; &
        \draw[
            draw={rgb,255:red,32;green,32;blue,32},
            line width=1.0pt
        ] (0,0) -- (6mm,0); &
        \node{True boundary}; \\

        \draw[
            draw={rgb,255:red,48;green,48;blue,48},
            line width=0.7pt
        ] (0,0) -- (6mm,0); &
        \node{Gap-element interfaces}; &
        \fill[
            fill={rgb,255:red,178;green,24;blue,91}
        ] (3mm,0) circle (1.0pt); &
        \node{Gap quadrature points}; \\
    };
    \end{tikzpicture}
    }

    \caption{
        Boundary-oriented multipatch construction for localized refinement.
        Starting from a fine background discretization of the immersed
        geometry, the outer surrogate boundary is first identified in
        panel~\subref{fig:multipatch_refinement_a}.
        An artificial inner interface is then introduced to delimit the fine
        boundary patch in panel~\subref{fig:multipatch_refinement_b}.
        This interface is subsequently used to construct a coarser interior
        patch in panel~\subref{fig:multipatch_refinement_c}.
        The final independently discretized patches are coupled through the
        Gap--SBM reconstruction and the corresponding interface quadrature,
        as shown in panel~\subref{fig:multipatch_refinement_d}.
    }
    \label{fig:multipatch_refinement_construction}
\end{figure*}

A boundary-oriented construction of this type is illustrated in
Fig.~\ref{fig:multipatch_refinement_construction}.
Starting from a fine background discretization, the active cells adjacent to
the immersed physical boundary are retained to form a fine boundary patch.
An artificial inner interface is then introduced to delimit this region, and a
second, coarser patch is constructed in the remaining part of the domain.
The two independently discretized patches are subsequently coupled through the
Gap--SBM reconstruction.

This capability is particularly relevant to contact mechanics, where the
contact pressure and the associated stress gradients are typically localized
within a small portion of the interacting bodies.
The multipatch Gap--SBM framework is therefore used in this work to introduce
finer spline discretizations near candidate contact regions while retaining a
coarser approximation elsewhere.
The boundary-oriented construction recalled above provides one possible
strategy, whereas a more localized box-based construction is introduced in
Sec.~\ref{subsec:box_localized_refinement}.


\section{Methodology} \label{sec:methodology}
\newcommand{\Eudiff}{[[\mathbb{E}(\uTilde)]]}
\newcommand{\GammaTilde}{\Tilde{\Gamma}}
\newcommand{\gammaTilde}{\Tilde{\gamma}}
\newcommand{\sigmaTilde}{\Tilde{\sigma}}
\newcommand{\nTilde}{\Tilde{n}}
\newcommand{\JTilde}{\Tilde{J}}

\newcommand{\GammaBar}{\overline{\Gamma}}
\newcommand{\gammaBar}{\overline{\gamma}}
\newcommand{\sigmaBar}{\overline{\sigma}}
\newcommand{\nBar}{\overline{n}}
\newcommand{\JBar}{\overline{J}}
\newcommand{\uBar}{\overline{u}}


\subsection{Geometrical setting and projection maps}
\label{subsec:geometrical_setting}

We consider two deformable bodies, denoted by the superscripts
$\alpha\in\{s,m\}$, where $s$ and $m$ identify the slave and master bodies,
respectively.
Following the standard mortar contact convention, the slave side is taken as
the reference and integration side, whereas the master side provides the
target surface for the contact projection
\cite{popp2009mortar,temizer2012mortar}.

Each body occupies a physical domain
$\Omega^\alpha\subset\mathbb{R}^d$, with boundary
$\Gamma^\alpha=\partial\Omega^\alpha$, partitioned as
\begin{equation}
    \Gamma^\alpha
    =
    \Gamma_D^\alpha
    \cup
    \Gamma_N^\alpha
    \cup
    \Gamma_C^\alpha,
    \qquad
    \alpha\in\{s,m\},
    \label{eq:true_boundary_partition}
\end{equation}
where the different portions are mutually disjoint up to their common
endpoints.

\begin{figure}[t]
    \centering

    \begin{subfigure}[t]{0.485\textwidth}
        \centering
        \includegraphics[
            width=\linewidth
        ]{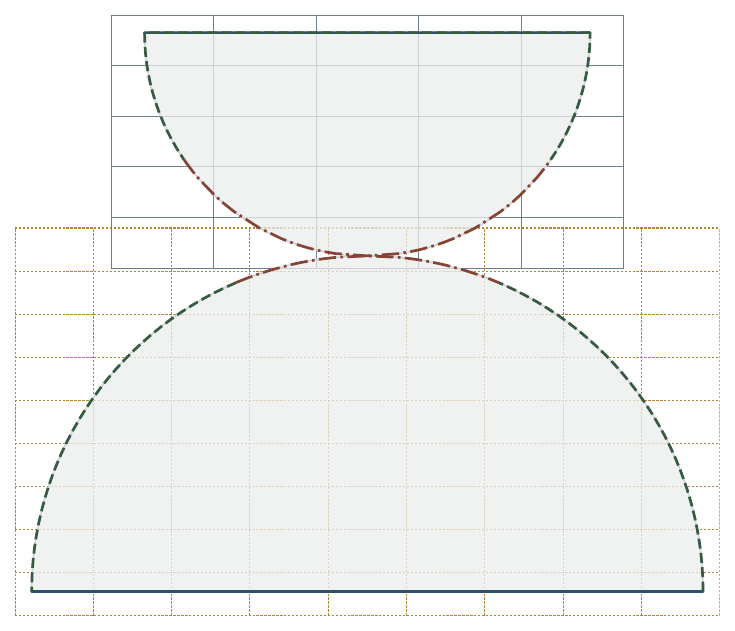}
        \caption{
            True geometries immersed in two independent background
            discretizations.
        }
        \label{fig:contact_geometry_background}
    \end{subfigure}
    \hfill
    \begin{subfigure}[t]{0.485\textwidth}
        \centering
        \includegraphics[
            width=\linewidth
        ]{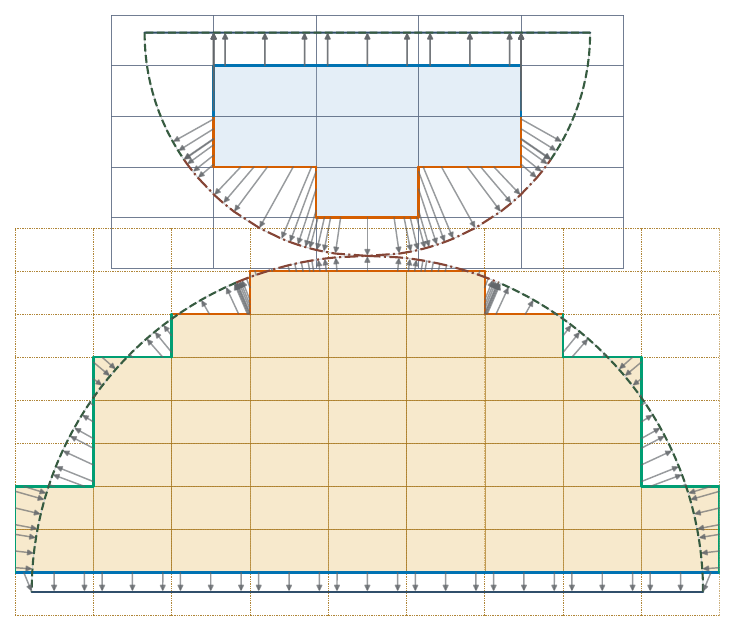}
        \caption{
            Independently constructed active domains and partitioned
            surrogate boundaries.
        }
        \label{fig:contact_geometry_surrogate}
    \end{subfigure}

    \vspace{0.5em}

    {\scriptsize
    \renewcommand{\arraystretch}{1.35}
    \setlength{\tabcolsep}{3pt}

    \begin{tabular*}{\linewidth}{@{\extracolsep{\fill}}llllll@{}}

        \LegendLine{meshOne}{1.0pt}{solid}
        \(\mathcal{T}_h^{m}\)
        &
        \LegendLine{meshTwo}{1.0pt}{dashed}
        \(\mathcal{T}_h^{s}\)
        &
        \LegendPatch{trueDomain}{trueBoundary}{0.75}
        \(\Omega^s \cup \Omega^m\)
        &
        \LegendPatch{activeOne}{meshOne}{0.55}
        \(\mathcal{A}_h^{m}\)
        &
        \LegendPatch{activeTwo}{meshTwo}{0.55}
        \(\mathcal{A}_h^{s}\)
        &
        \LegendLine{projectionGray}{0.7pt}{solid,opacity=0.65}
        \(\widetilde{\Gamma}^{\alpha}\rightarrow\Gamma^{\alpha}\)
        \\

        \LegendLine{surrogateD}{1.2pt}{solid}
        \(\widetilde{\Gamma}_D^\alpha\)
        &
        \LegendLine{surrogateN}{1.2pt}{solid}
        \(\widetilde{\Gamma}_N^\alpha\)
        &
        \LegendLine{surrogateC}{1.2pt}{solid}
        \(\widetilde{\Gamma}_C^\alpha\)
        &
        \LegendLine{physicalD}{1.3pt}{solid}
        \(\Gamma_D^\alpha\)
        &
        \LegendLine{physicalN}{1.3pt}{dashed}
        \(\Gamma_N^\alpha\)
        &
        \LegendLine{physicalC}{1.3pt}{dash dot}
        \(\Gamma_C^\alpha\)

    \end{tabular*}
}

    \caption{
        Geometrical construction for two independently immersed bodies.
        Each physical domain is embedded in its own background discretization,
        from which the corresponding active domain and surrogate boundary are
        constructed independently.
        The surrogate boundaries are partitioned into Dirichlet, Neumann, and
        candidate contact portions according to the corresponding
        surrogate-to-true projections.
    }
    \label{fig:immersed_contact_geometrical_setting}
\end{figure}

The two bodies are embedded independently in separate background
discretizations.
For each body, a surrogate domain
$\widetilde{\Omega}^\alpha$ is constructed according to the SBM procedure
recalled in Sec.~\ref{subsec:sbm_preliminaries}, with boundary
\begin{equation}
    \widetilde{\Gamma}^\alpha
    =
    \partial\widetilde{\Omega}^\alpha.
    \label{eq:surrogate_boundary_definition}
\end{equation}
No matching condition is imposed between the background discretizations,
active domains, or surrogate boundaries of the two bodies.
The resulting geometrical setting is illustrated in
Fig.~\ref{fig:immersed_contact_geometrical_setting}.

For each body, the surrogate and physical boundaries are related through the
standard SBM projection
\begin{equation}
    \mathcal{P}_h^\alpha:
    \widetilde{\Gamma}^\alpha
    \rightarrow
    \Gamma^\alpha,
    \qquad
    \mathbf{x}^\alpha
    =
    \mathcal{P}_h^\alpha
    \left(
        \widetilde{\mathbf{x}}^\alpha
    \right),
    \label{eq:surrogate_to_true_projection}
\end{equation}
which is taken as a closest-point projection onto the skin representation of
the physical geometry in the present implementation.
The corresponding shift vector is
\begin{equation}
    \mathbf{d}^\alpha
    \left(
        \widetilde{\mathbf{x}}^\alpha
    \right)
    =
    \mathcal{P}_h^\alpha
    \left(
        \widetilde{\mathbf{x}}^\alpha
    \right)
    -
    \widetilde{\mathbf{x}}^\alpha.
    \label{eq:surrogate_to_true_distance}
\end{equation}
These maps are constructed independently for the two bodies and provide the
geometrical information required to evaluate the shifted boundary quantities.

The physical-boundary partition induces a corresponding classification of
the surrogate boundary.
For $B\in\{D,N,C\}$, we formally denote
\begin{equation}
    \widetilde{\Gamma}_B^\alpha
    =
    \left\{
        \widetilde{\mathbf{x}}^\alpha
        \in
        \widetilde{\Gamma}^\alpha
        :
        \mathcal{P}_h^\alpha
        \left(
            \widetilde{\mathbf{x}}^\alpha
        \right)
        \in
        \Gamma_B^\alpha
    \right\}.
    \label{eq:surrogate_boundary_partition}
\end{equation}
Particular care is required near transitions between different boundary
conditions, where quadrature points belonging to the same surrogate facet may
project onto different portions of the physical boundary.
Following the facet-wise treatment adopted in
\cite{atallah2021shifted}, a unique boundary type is therefore assigned to
each surrogate facet according to the majority of its unconstrained
quadrature-point projections.
The quadrature points are subsequently reprojected by restricting the
closest-point search to the selected physical-boundary portion.
This avoids the simultaneous application of different boundary conditions
within a single surrogate facet.


\subsubsection{One-pass contact projection}
\label{subsubsec:contact_projection}

Once the candidate surrogate contact boundaries
$\widetilde{\Gamma}_C^s$ and $\widetilde{\Gamma}_C^m$ have been identified,
a geometrical association between the two independently immersed bodies must
be established.

Following the standard mortar convention, a biased one-pass strategy is
adopted in which the slave side acts as the reference and integration side,
while the master body provides the target surface for the contact search
\cite{popp2009mortar,temizer2012mortar}.
Accordingly, contact quadrature is performed on
$\widetilde{\Gamma}_C^s$ and the contact association is constructed from the
slave towards the master body.

For each quadrature point
$\widetilde{\mathbf{x}}^s\in\widetilde{\Gamma}_C^s$, the corresponding point
on the physical slave contact boundary is first obtained through
\begin{equation}
    \mathbf{x}^s
    =
    \mathcal{P}_{h,C}^s
    \left(
        \widetilde{\mathbf{x}}^s
    \right),
    \label{eq:contact_slave_surrogate_to_true}
\end{equation}
where $\mathcal{P}_{h,C}^s$ denotes the restriction of the
surrogate-to-true map to the slave candidate contact boundary.

The corresponding point on the physical master boundary is then determined
through a ray-tracing projection along the outward slave normal
$\mathbf{n}^s$ evaluated at $\mathbf{x}^s$.
More precisely, the contact map
\begin{equation}
    \mathcal{C}^{s\rightarrow m}:
    \Gamma_C^s
    \rightarrow
    \Gamma_C^m
\end{equation}
associates $\mathbf{x}^s$ with the first admissible intersection of the ray
originating at $\mathbf{x}^s$ and directed along $\mathbf{n}^s$ with the
master candidate contact boundary.
Hence,
\begin{equation}
    \mathbf{x}^m
    =
    \mathcal{C}^{s\rightarrow m}
    \left(
        \mathbf{x}^s
    \right)
    =
    \mathbf{x}^s
    +
    g_{N,0}(\mathbf{x}^s)\,\mathbf{n}^s,
    \label{eq:true_contact_projection}
\end{equation}
where
\begin{equation}
    g_{N,0}(\mathbf{x}^s)
    =
    \left(
        \mathbf{x}^m-\mathbf{x}^s
    \right)\cdot\mathbf{n}^s
    \label{eq:initial_gap_slave_normal}
\end{equation}
denotes the initial normal gap associated with the physical contact pair.
Thus, the geometrical contact search and the normal-gap measure used in the
contact formulation are defined consistently with respect to the same slave
normal direction.

To evaluate the master discrete field, the physical master point
$\mathbf{x}^m$ is finally associated with a point on the master surrogate
boundary through the local pull-back
\begin{equation}
    \mathcal{Q}_{h,C}^m:
    \Gamma_C^m
    \rightarrow
    \widetilde{\Gamma}_C^m,
    \qquad
    \widetilde{\mathbf{x}}^m
    =
    \mathcal{Q}_{h,C}^m
    \left(
        \mathbf{x}^m
    \right).
    \label{eq:true_to_master_surrogate}
\end{equation}
Whenever the surrogate-to-true map is locally one-to-one,
$\mathcal{Q}_{h,C}^m$ coincides with the local inverse of
$\mathcal{P}_{h,C}^m$.

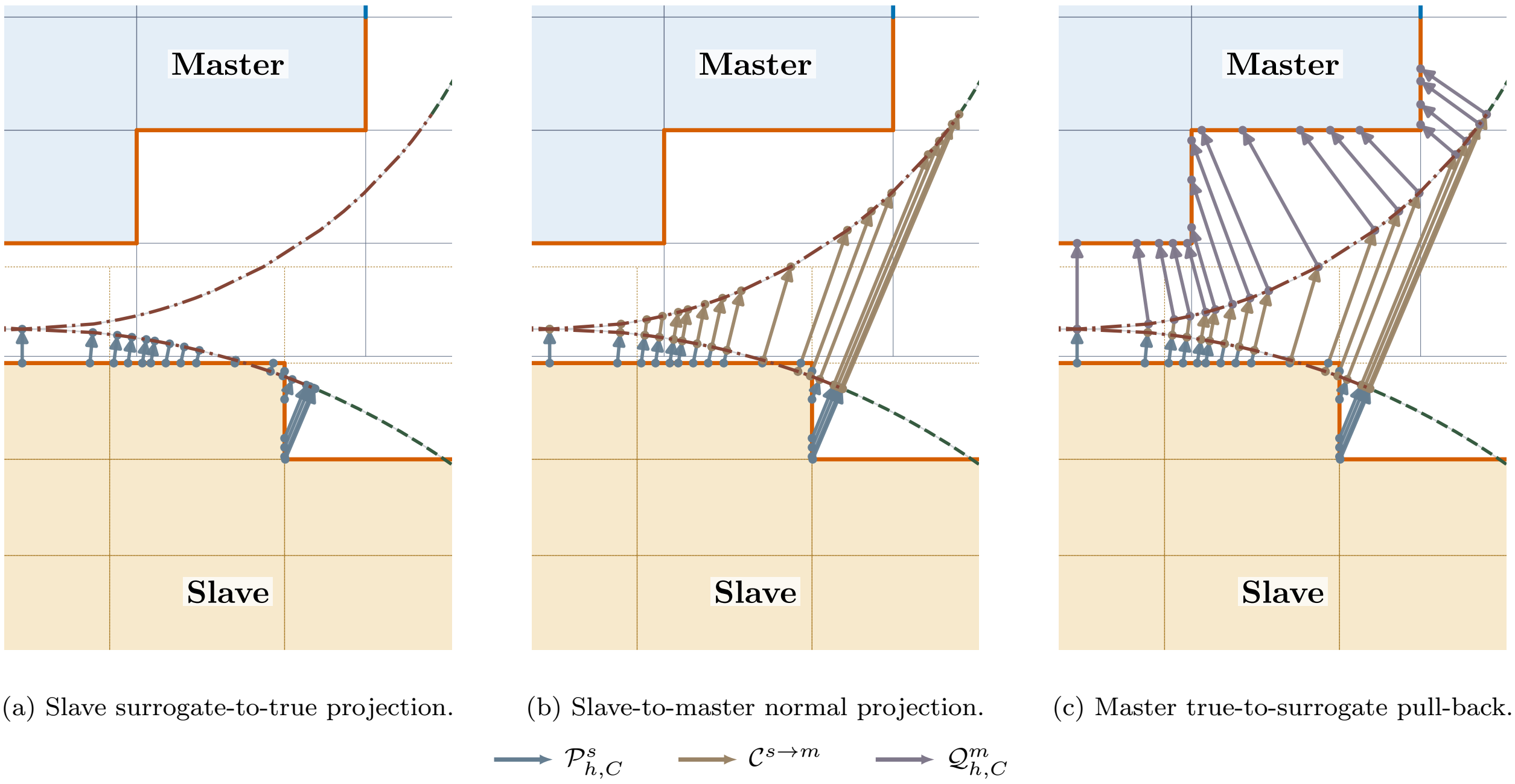
\begin{figure}[t]
    \centering

    \begin{subfigure}[t]{0.32\textwidth}
        \centering

        \begin{tikzpicture}
            \node[
                anchor=south west,
                inner sep=0pt
            ] (img) at (0,0) {
                \includegraphics[
                    width=\linewidth
                ]{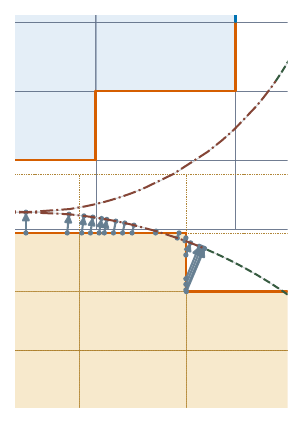}
            };

            \begin{scope}[
                x={(img.south east)},
                y={(img.north west)}
            ]

                \node[
                    font=\small\bfseries,
                    fill=white,
                    fill opacity=0.75,
                    text opacity=1,
                    inner sep=1pt
                ] at (0.50,0.88)
                {Master};

                \node[
                    font=\small\bfseries,
                    fill=white,
                    fill opacity=0.75,
                    text opacity=1,
                    inner sep=1pt
                ] at (0.50,0.12)
                {Slave};

            \end{scope}
        \end{tikzpicture}

        \caption{
            Slave surrogate-to-true projection.
        }
        \label{fig:projection_surrogate_slave}
    \end{subfigure}
    \hfill
    \begin{subfigure}[t]{0.32\textwidth}
        \centering

        \begin{tikzpicture}
            \node[
                anchor=south west,
                inner sep=0pt
            ] (img) at (0,0) {
                \includegraphics[
                    width=\linewidth
                ]{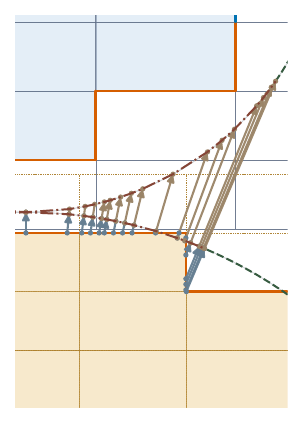}
            };

            \begin{scope}[
                x={(img.south east)},
                y={(img.north west)}
            ]

                \node[
                    font=\small\bfseries,
                    fill=white,
                    fill opacity=0.75,
                    text opacity=1,
                    inner sep=1pt
                ] at (0.50,0.88)
                {Master};

                \node[
                    font=\small\bfseries,
                    fill=white,
                    fill opacity=0.75,
                    text opacity=1,
                    inner sep=1pt
                ] at (0.50,0.12)
                {Slave};

            \end{scope}
        \end{tikzpicture}

        \caption{
            Slave-to-master normal projection.
        }
        \label{fig:projection_true_contact}
    \end{subfigure}
    \hfill
    \begin{subfigure}[t]{0.32\textwidth}
        \centering

        \begin{tikzpicture}
            \node[
                anchor=south west,
                inner sep=0pt
            ] (img) at (0,0) {
                \includegraphics[
                    width=\linewidth
                ]{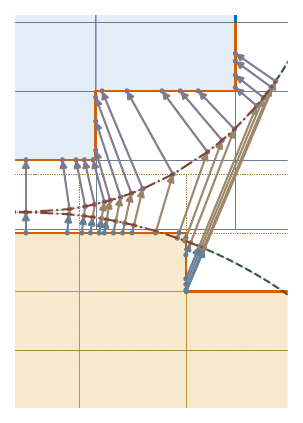}
            };

            \begin{scope}[
                x={(img.south east)},
                y={(img.north west)}
            ]

                \node[
                    font=\small\bfseries,
                    fill=white,
                    fill opacity=0.75,
                    text opacity=1,
                    inner sep=1pt
                ] at (0.50,0.88)
                {Master};

                \node[
                    font=\small\bfseries,
                    fill=white,
                    fill opacity=0.75,
                    text opacity=1,
                    inner sep=1pt
                ] at (0.50,0.12)
                {Slave};

            \end{scope}
        \end{tikzpicture}

        \caption{
            Master true-to-surrogate pull-back.
        }
        \label{fig:projection_surrogate_master}
    \end{subfigure}

    \vspace{0.5em}

    {\scriptsize
    \setlength{\tabcolsep}{8pt}
    \begin{tabular}{ccc}

        \LegendArrow{projectionSlave}{1.35pt}
        \(\mathcal{P}_{h,C}^{s}\)

        &

        \LegendArrow{projectionContact}{1.35pt}
        \(\mathcal{C}^{s\rightarrow m}\)

        &

        \LegendArrow{projectionMaster}{1.35pt}
        \(\mathcal{Q}_{h,C}^{m}\)

    \end{tabular}
    }

    \caption{
        Construction of the one-pass surrogate contact association.
        Starting from
        $\widetilde{\mathbf{x}}^s\in\widetilde{\Gamma}_C^s$,
        the point is mapped to the physical slave boundary through
        $\mathcal{P}_{h,C}^{s}$.
        The associated physical master point is then obtained through the
        slave-normal projection $\mathcal{C}^{s\rightarrow m}$ and is finally
        related to the master surrogate boundary through
        $\mathcal{Q}_{h,C}^{m}$.
        Their composition defines
        $\widetilde{\mathcal{C}}^{s\rightarrow m}$.
    }
    \label{fig:surrogate_contact_projection_chain}
\end{figure}

The resulting surrogate-to-surrogate contact association is therefore
\begin{equation}
    \widetilde{\mathcal{C}}^{s\rightarrow m}
    =
    \mathcal{Q}_{h,C}^m
    \circ
    \mathcal{C}^{s\rightarrow m}
    \circ
    \mathcal{P}_{h,C}^s,
    \label{eq:surrogate_contact_projection}
\end{equation}
or, equivalently,
\begin{equation}
    \widetilde{\mathbf{x}}^s
    \xrightarrow{\ \mathcal{P}_{h,C}^{s}\ }
    \mathbf{x}^s
    \xrightarrow[\mathbf{n}^s]{\ \mathcal{C}^{s\rightarrow m}\ }
    \mathbf{x}^m
    \xrightarrow{\ \mathcal{Q}_{h,C}^{m}\ }
    \widetilde{\mathbf{x}}^m.
    \label{eq:projection_chain}
\end{equation}
The construction is illustrated in
Fig.~\ref{fig:surrogate_contact_projection_chain}.
The physical contact pair is therefore defined on the true boundaries through
a slave-to-master projection along the slave normal, while the discrete fields
remain associated with the independently constructed surrogate
discretizations.

In addition to defining the pointwise slave-to-master association, the same
contact mapping is used to construct a segmentation-based mortar integration
on the slave side.
Before quadrature, the endpoints of the master contact segments are pulled
back onto the slave integration boundary and combined with the native slave
segment boundaries.
The resulting partition defines mortar integration subsegments over which the
corresponding slave and master element pair remains unchanged.
All contact integrals introduced in the following are evaluated independently
over these subsegments.
This construction resolves the discretization breakpoints of both contacting
sides within the slave integration mesh and avoids quadrature cells spanning
multiple master segments.
It therefore enables a consistent segment-wise quadrature of the non-matching
interface and, for the patch tests considered in this work, allows the
constant contact state to be reproduced up to numerical precision.
Here, the term mortar refers to the segment-to-segment integration strategy;
the contact constraint itself is enforced through the Nitsche formulation
introduced below.
The construction is illustrated in
Fig.~\ref{fig:surrogate_contact_projection_chain}.


\subsection{SBM contact formulation}
\label{subsec:sbm_contact}

The SBM contact formulation follows the biased one-pass strategy introduced in
Sec.~\ref{subsubsec:contact_projection}.
Contact integration is performed on the slave surrogate boundary
$\widetilde{\Gamma}_C^s$ using the mortar segmentation introduced in
Sec.~\ref{subsubsec:contact_projection}, whereas the master contribution is
evaluated through the associated slave-to-master contact mapping.

\subsubsection{Shifted contact quantities}
\label{subsubsec:sbm_contact_kinematics}

Let
$\mathbf{n}^s=\mathbf{n}^s(\mathbf{x}^s)$ denote the outward unit normal to
the physical slave contact boundary at $\mathbf{x}^s$, and let
$\widetilde{\mathbf{n}}^s$ denote the outward unit normal to the corresponding
slave surrogate facet.
For each body $\alpha\in\{s,m\}$, the SBM projection factor
on the candidate contact boundary is defined as
\begin{equation}
    \omega^\alpha
    =
    \mathbf{n}^\alpha\cdot
    \widetilde{\mathbf{n}}^\alpha.
\end{equation}
In particular, the projected measure associated with
the slave-side contact integration reads
\begin{equation}
    \mathrm{d}\Gamma_C^{\mathrm{proj}}
    :=
    \omega^s\,\mathrm{d}\widetilde{\Gamma}^s.
\end{equation}

The contact constraint is evaluated at the physical contact pair
$(\mathbf{x}^s,\mathbf{x}^m)$ introduced in
Sec.~\ref{subsubsec:contact_projection}.
Let $\mathcal{S}_h^\alpha$ denote the SBM extension operator from the
surrogate discretization of body $\alpha$ to the corresponding physical
boundary point.
The discrete normal gap is then defined as
\begin{align}
    g_{N,h}(\mathbf{u}_h)
    &=
    g_{N,0}
    +
    \left(
        \mathcal{S}_h^m\mathbf{u}^m_{h}
        -
        \mathcal{S}_h^s\mathbf{u}^s_{h}
    \right)
    \cdot\mathbf{n}^s,
    \label{eq:sbm_nitsche_normal_gap_sbm}
    \\
    g_{N,0}
    &=
    \left(
        \mathbf{x}^m-\mathbf{x}^s
    \right)\cdot\mathbf{n}^s .
\end{align}
Accordingly, $g_{N,h}>0$ denotes separation and $g_{N,h}<0$ penetration.

While the gap is evaluated at the physical contact pair through the shifted
fields, the contact residual is assembled on the surrogate slave boundary.
The corresponding normal virtual displacement jump is therefore defined from
the surrogate traces as
\begin{equation}
    J_h(\mathbf{v}_h)
    =
    \left[
        \mathbf{v}^s_{h}(\widetilde{\mathbf{x}}^s)
        -
        \mathbf{v}^m_{h}(\widetilde{\mathbf{x}}^m)
    \right]
    \cdot\mathbf{n}^s.
    \label{eq:sbm_nitsche_virtual_jump}
\end{equation}

The numerical contact flux is evaluated from the slave side.
Let
$\boldsymbol{\sigma}_{h}^{s,\mathrm{true}}
(\mathbf{u}^s_{h})$
denote the slave stress extended to the physical point $\mathbf{x}^s$.
The corresponding signed normal traction is
\begin{equation}
    t_{N,h}^s(\mathbf{u}^s_{h})
    =
    (\mathbf{n}^{s})^{T}
    \boldsymbol{\sigma}_{h}^{s,\mathrm{true}}
    (\mathbf{u}^s_{h})
    \mathbf{n}^s,
    \label{eq:sbm_slave_normal_traction}
\end{equation}
with $t_{N,h}^s<0$ in compression.
For linear elasticity, the associated traction operator acting on a virtual
displacement is
\begin{equation}
    T^s_{h}(\mathbf{v}^s_{h})
    =
    (\mathbf{n}^{s})^{T}
    \boldsymbol{\sigma}_{h}^{s,\mathrm{true}}
    (\mathbf{v}^s_{h})
    \mathbf{n}^s.
    \label{eq:sbm_slave_traction_variation}
\end{equation}

\subsubsection{Biased one-pass Nitsche enforcement}
\label{subsubsec:sbm_one_pass_nitsche}

The unilateral contact conditions are enforced through the projected Nitsche
operator
\begin{equation}
    P_{\gamma,h}(\mathbf{u}_h)
    =
    t_{N,h}^s(\mathbf{u}^s_{h})
    +
    \gamma_N g_{N,h}(\mathbf{u}_h),
    \label{eq:sbm_nitsche_operator}
\end{equation}
together with the negative-part operator
\begin{equation}
    [z]_-
    =
    \min(z,0).
    \label{eq:negative_part_operator}
\end{equation}
With the sign conventions introduced above, an active contact state is
associated with $P_{\gamma,h}<0$, whereas the projected contact traction
vanishes when $P_{\gamma,h}\geq0$.

The stabilization parameter is scaled with the local slave discretization as
\begin{equation}
    \gamma_N
    =
    \gamma_0\,\frac{p^2}{h_C},
    \label{eq:sbm_nitsche_parameter}
\end{equation}
where $h_C$ denotes a characteristic size of the element carrying the slave
surrogate facet, $p$ is the spline degree, and $\gamma_0$ is a
dimensionally consistent material-scaled coefficient.

The resulting biased one-pass Nitsche contribution is
\begin{align}
    \mathcal{N}_{C,h}
    (\mathbf{u}_h,\mathbf{v}_h)
    =
    -\int_{\widetilde{\Gamma}_C^s}
        \omega^s
        \Bigg[
        &
        \left[
            P_{\gamma,h}(\mathbf{u}_h)
        \right]_-
        J_h(\mathbf{v}_h)
        \nonumber\\
        &+
        \frac{\theta}{\gamma_N}
        \left(
            t_{N,h}^{s}(\mathbf{u}^s_{h})
            -
            \left[
                P_{\gamma,h}(\mathbf{u}_h)
            \right]_-
        \right)
        T^s_{h}(\mathbf{v}^s_{h})
        \Bigg]
        \,
        \mathrm{d}\widetilde{\Gamma}^s,
    \label{eq:sbm_projected_nitsche_contact}
\end{align}
where $\theta$ controls the complementary Nitsche contribution.
In all numerical examples, $\theta=-1$ is adopted,
corresponding to the skew-symmetric Nitsche variant
employed by Li et al.~\cite{li2025shiftedcontact}.

The first term in
Eq.~\eqref{eq:sbm_projected_nitsche_contact} represents the unilateral
contact traction acting on the normal virtual displacement jump, whereas the
second term provides the complementary Nitsche contribution associated with
the slave-side traction operator.
The negative-part projection automatically accounts for the transition
between active and inactive contact states.

For reference, in the active regime
$[P_{\gamma,h}]_-=P_{\gamma,h}$, and the integrand reduces to
\begin{equation}
    \mathcal{N}_{C,h}^{\mathrm{active}}
    (\boldsymbol{u}_h,\boldsymbol{v}_h)
    = -\int_{\widetilde{\Gamma}_C^s} \omega^s\left[
    \left(t^s_{N,h}+\gamma_N g_{N,h}\right)J_h(\mathbf v_h)
    + g_{N,h}T^s_{h}(\mathbf v^s_{h})
    \right] \,\mathrm{d}\widetilde{\Gamma}^s.
    \label{eq:sbm_active_nitsche_integrand}
\end{equation}
This expression makes explicit the traction consistency, gap stabilization,
and complementary Nitsche contributions.
Conversely, when contact is inactive,
$[P_{\gamma,h}]_-=0$, and the Nitsche contribution
reduces to
\begin{equation}
    \mathcal{N}_{C,h}^{\mathrm{inactive}}
    (\boldsymbol{u}_h,\boldsymbol{v}_h)
    =
    \frac{1}{\gamma_N}
    \int_{\widetilde{\Gamma}_C^s}
    \omega^s\,
    t_{N,h}^s(\boldsymbol{u}_h^s)
    T_h^s(\boldsymbol{v}_h^s)
    \,\mathrm{d}\widetilde{\Gamma}^s.
\end{equation}
The SBM flux corrections remain active in both contact
states, ensuring a consistent treatment of the
traction-free condition on inactive portions of the
candidate contact boundary.
No separate active-set formulation is required. The nonlinear contact problem is solved using a semismooth Newton procedure,
with the contact projections and normal directions kept fixed within each
linearization step.

\subsubsection{Complete discrete problem}
\label{subsubsec:sbm_complete_problem}
Let
$\mathcal{A}_{\mathrm{SBM}}^\alpha
(\mathbf{u}_h^\alpha,\mathbf{v}_h^\alpha)$
and
$\mathcal{L}_{\mathrm{SBM}}^\alpha
(\mathbf{v}_h^\alpha)$
denote the body-wise SBM bilinear form and loading functional,
respectively, for $\alpha\in\{s,m\}$.
The former can be decomposed as
\begin{align}
    \mathcal{A}_{\mathrm{SBM}}^\alpha
    (\boldsymbol{u}_h^\alpha,\boldsymbol{v}_h^\alpha)
    ={}&
    \int_{\widetilde{\Omega}^\alpha}
    \boldsymbol{\sigma}^\alpha(\boldsymbol{u}_h^\alpha)
    :
    \boldsymbol{\varepsilon}(\boldsymbol{v}_h^\alpha)
    \,\mathrm{d}\Omega
    \nonumber\\
    &+
    \mathcal{A}_{\mathrm{ext,SBM}}^\alpha
    (\boldsymbol{u}_h^\alpha,\boldsymbol{v}_h^\alpha)
    +
    \mathcal{B}_{C,\mathrm{SBM}}^\alpha
    (\boldsymbol{u}_h^\alpha,\boldsymbol{v}_h^\alpha),
    \label{eq:sbm_contact_body_formulation}
\end{align}
\begin{align}
    \mathcal{B}_{C,\mathrm{SBM}}^\alpha
    (\boldsymbol{u}_h^\alpha,\boldsymbol{v}_h^\alpha)
    ={}&
    -\int_{\widetilde{\Gamma}_C^\alpha}
    \boldsymbol{v}_h^\alpha\cdot
    \boldsymbol{\sigma}^\alpha(\boldsymbol{u}_h^\alpha)
    \widetilde{\boldsymbol{n}}^\alpha
    \,\mathrm{d}\widetilde{\Gamma}^\alpha
    \nonumber\\
    &+
    \int_{\widetilde{\Gamma}_C^\alpha}
    \omega^\alpha
    \boldsymbol{v}_h^\alpha\cdot
    \boldsymbol{\sigma}_h^{\alpha,\mathrm{true}}
    (\boldsymbol{u}_h^\alpha)
    \boldsymbol{n}^\alpha
    \,\mathrm{d}\widetilde{\Gamma}^\alpha.
    \label{eq:sbm_candidate_contact_flux}
\end{align}
Here, $\mathcal{A}_{\mathrm{ext,SBM}}^\alpha$ collects the contributions associated with the external Dirichlet and Neumann boundary conditions, excluding the candidate contact boundary. Moreover, $\boldsymbol{\sigma}_h^{\alpha,\mathrm{true}}$ denotes the stress reconstructed at the corresponding physical boundary point through the SBM shifted operators, for $\alpha\in\{s,m\}$. The term
$\mathcal{B}_{C,\mathrm{SBM}}^\alpha$ accounts for the
SBM flux correction on the candidate contact boundary,
consistently transferring the traction conditions from
the physical to the surrogate geometry.

These flux contributions are assembled independently
of the contact state, whereas the unilateral contact
constraint is enforced separately through
$\mathcal{N}_{C,h}$.
These contributions follow the standard isogeometric SBM
formulation detailed in \cite{antonelli2024shifted, gorgi2026isogeometric}. Frictionless contact is enforced only in the normal direction, while the vanishing tangential traction
is treated as a natural boundary condition.

The discrete contact problem consists in finding
\begin{equation}
    \mathbf{u}_h
    =
    \left(
        \mathbf{u}_h^s,
        \mathbf{u}_h^m
    \right)
    \in
    \mathbf{V}_h^s
    \times
    \mathbf{V}_h^m
\end{equation}
such that
\begin{equation}
    \sum_{\alpha\in\{s,m\}}
        \mathcal{A}_{\mathrm{SBM}}^\alpha
        \left(
            \mathbf{u}_h^\alpha,
            \mathbf{v}_h^\alpha
        \right)
    +
    \mathcal{N}_{C,h}
    \left(
        \mathbf{u}_h,
        \mathbf{v}_h
    \right)
    =
    \sum_{\alpha\in\{s,m\}}
        \mathcal{L}_{\mathrm{SBM}}^\alpha
        \left(
            \mathbf{v}_h^\alpha
        \right),
    \qquad
    \forall\,
    \mathbf{v}_h
    \in
    \mathbf{V}_h^s
    \times
    \mathbf{V}_h^m.
    \label{eq:complete_sbm_nitsche_contact_formulation}
\end{equation}

\subsection{Gap--SBM contact formulation}
\label{subsec:gap_sbm_contact}

The same slave-side mortar segmentation strategy is adopted
for the Gap--SBM contact formulation. The master segment
endpoints are pulled back onto the reconstructed slave
contact boundary, defining integration subsegments on which
the contact contributions are evaluated directly.
Within the common Nitsche contact structure, the primary distinction is geometrical: the SBM integrates on the surrogate boundary using shifted quantities, whereas the Gap–SBM evaluates the corresponding quantities on the reconstructed physical interface.

As recalled in Sec.~\ref{subsec:gap_sbm_paradigm}, the Gap--SBM reconstructs
the regions between the surrogate and physical boundaries by means of
integration-only gap cells, which introduce no additional degrees of freedom
\cite{collins2026gap, gorgi2026isogeometric}.
The discrete spline fields are extended from the neighboring active
discretizations into these reconstructed regions.

Let
$\Gamma_{\mathrm{gap},C}^s$ and
$\Gamma_{\mathrm{gap},C}^m$
denote the reconstructed slave and master contact boundaries, respectively.
Consistently with the one-pass convention adopted throughout this work,
contact integration is performed on
$\Gamma_{\mathrm{gap},C}^s$.
For a point
$\mathbf{x}_{\mathrm{c}}\in\Gamma_{\mathrm{gap},C}^s$,
the associated point on the master contact boundary is obtained through the
slave-normal contact projection
\begin{equation}
    \mathcal{C}_{\mathrm{gap}}^{s\rightarrow m}:
    \Gamma_{\mathrm{gap},C}^s
    \rightarrow
    \Gamma_{\mathrm{gap},C}^m,
    \qquad
    \mathbf{x}_{\Pi}
    =
    \mathcal{C}_{\mathrm{gap}}^{s\rightarrow m}
    (\mathbf{x}_{\mathrm{c}}).
    \label{eq:gap_contact_projection}
\end{equation}
More precisely,
\begin{equation}
    \mathbf{x}_{\Pi}
    =
    \mathbf{x}_{\mathrm{c}}
    +
    g_{N,0}^{\mathrm{gap}}\,
    \mathbf{n}^s,
    \label{eq:gap_projected_contact_point}
\end{equation}
where $\mathbf{n}^s$ is the outward unit normal to the reconstructed slave
contact boundary at $\mathbf{x}_{\mathrm{c}}$ and
\begin{equation}
    g_{N,0}^{\mathrm{gap}}
    =
    \left(
        \mathbf{x}_{\Pi}
        -
        \mathbf{x}_{\mathrm{c}}
    \right)
    \cdot\mathbf{n}^s
    \label{eq:gap_sbm_initial_gap}
\end{equation}
is the initial normal gap, with
$g_{N,0}^{\mathrm{gap}}>0$ denoting separation.

Let $\mathcal{E}_h^\alpha$, $\alpha\in\{s,m\}$, denote the Gap--SBM
extension operator associated with each body.
The discrete normal gap is evaluated directly at the reconstructed contact
pair as
\begin{equation}
    g_{N,h}^{\mathrm{gap}}(\mathbf{u}_h)
    =
    g_{N,0}^{\mathrm{gap}}
    +
    \left[
        \mathcal{E}_h^m(\mathbf{u}^m_{h})(\mathbf{x}_{\Pi})
        -
        \mathcal{E}_h^s(\mathbf{u}^s_{h})(\mathbf{x}_{\mathrm{c}})
    \right]
    \cdot\mathbf{n}^s .
    \label{eq:gap_sbm_normal_gap}
\end{equation}
The corresponding normal virtual displacement jump is
\begin{equation}
    J_h^{\mathrm{gap}}(\mathbf{v}_h)
    =
    \left[
        \mathcal{E}_h^s(\mathbf{v}^s_{h})(\mathbf{x}_{\mathrm{c}})
        -
        \mathcal{E}_h^m(\mathbf{v}^m_{h})(\mathbf{x}_{\Pi})
    \right]
    \cdot\mathbf{n}^s .
    \label{eq:gap_sbm_virtual_jump}
\end{equation}
The numerical traction flux is evaluated from the slave side.
We define
\begin{equation}
    \mathcal{T}_{h}^{s, \, \mathrm{gap}}
    (\mathbf{w}^s_{h})
    =
    (\mathbf{n}^s)^{\mathsf T}
    \boldsymbol{\sigma}^s
    \left(
        \mathcal{E}_h^s(\mathbf{w}^s_{h})
    \right)
    \mathbf{n}^s ,
    \label{eq:gap_sbm_slave_traction_operator}
\end{equation}
evaluated at $\mathbf{x}_{\mathrm{c}}$, and
\begin{equation}
    t_{N,h}^{s,\,\mathrm{gap}}
    (\mathbf{u}^s_{h})
    =
    \mathcal{T}_{h}^{\mathrm{s, \,gap}}
    (\mathbf{u}^s_{h}),
    \label{eq:gap_sbm_slave_normal_traction}
\end{equation}
with negative values corresponding to compression.

Using the same negative-part operator and stabilization parameter introduced
for the SBM formulation, the projected contact operator becomes
\begin{equation}
    P_{\gamma,h}^{\mathrm{gap}}
    (\mathbf{u}_h)
    =
    t_{N,h}^{s,\mathrm{gap}}
    (\mathbf{u}^s_{h})
    +
    \gamma_N
    g_{N,h}^{\mathrm{gap}}
    (\mathbf{u}_h).
    \label{eq:gap_sbm_nitsche_operator}
\end{equation}
The resulting one-pass Nitsche contribution is
\begin{align}
    \mathcal{N}_{C,h}^{\mathrm{gap}}
    (\mathbf{u}_h,\mathbf{v}_h)
    =
    -\int_{\Gamma_{\mathrm{gap},C}^s}
    \Bigg[
        &
        \left[
            P_{\gamma,h}^{\mathrm{gap}}
            (\mathbf{u}_h)
        \right]_-
        J_h^{\mathrm{gap}}
        (\mathbf{v}_h)
        \nonumber\\
        &+
        \frac{\theta}{\gamma_N}
        \left(
            t_{N,h}^{s,\mathrm{gap}}
            (\mathbf{u}^s_{h})
            -
            \left[
                P_{\gamma,h}^{\mathrm{gap}}
                (\mathbf{u}_h)
            \right]_-
        \right)
        \mathcal{T}_{h}^{s, \,\mathrm{gap}}
        (\mathbf{v}^s_{h})
    \Bigg]
    \,\mathrm{d}\Gamma .
    \label{eq:gap_sbm_projected_nitsche_contact}
\end{align}

Equation~\eqref{eq:gap_sbm_projected_nitsche_contact} has the same variational
structure as its SBM counterpart and the same skew-symmetric choice $\theta=-1$ is adopted for both contact formulations.
The difference lies in the evaluation of its ingredients.
In the SBM formulation, contact work is integrated on the slave surrogate
boundary and the physical quantities are recovered through shifted operators,
together with the projected measure
$\omega^s\,\mathrm{d}\widetilde{\Gamma}^s$.
In the Gap--SBM formulation, the extension operators provide the displacement
and stress fields directly on the reconstructed physical contact geometry,
and the contact contribution is therefore integrated with the physical
measure $\mathrm{d}\Gamma$.
This common Nitsche enforcement allows the comparison between SBM and
Gap--SBM to isolate the effect of the geometric treatment of the immersed
contact interface.

Finally, let
$\mathcal{A}_{\mathrm{Gap}}^\alpha
(\mathbf{u}_h^\alpha,\mathbf{v}_h^\alpha)$
and
$\mathcal{L}_{\mathrm{Gap}}^\alpha
(\mathbf{v}_h^\alpha)$
denote the body-wise Gap--SBM bilinear form and loading functional,
respectively, for $\alpha\in\{s,m\}$.
Following \cite{gorgi2026isogeometric}, the bilinear form reads
\begin{align}
    \mathcal{A}_{\mathrm{Gap}}^\alpha
    (\mathbf{u}_h^\alpha,\mathbf{v}_h^\alpha)
    ={}&
    \left(
        \boldsymbol{\varepsilon}(\mathbf{v}_h^\alpha),
        \boldsymbol{\sigma}^\alpha(\mathbf{u}_h^\alpha)
    \right)_{\widetilde{\Omega}^\alpha}
    +
    \left(
        \boldsymbol{\varepsilon}(\mathbf{v}_h^\alpha),
        \boldsymbol{\sigma}^\alpha(\mathbf{u}_h^\alpha)
    \right)_{\mathcal{T}_h^{\mathrm{ext},\alpha}}
    \nonumber\\
    &+
    \mathcal{A}_{\mathrm{int,Gap}}^\alpha
    (\mathbf{u}_h^\alpha,\mathbf{v}_h^\alpha)
    +
    \mathcal{A}_{\mathrm{ext,Gap}}^\alpha
    (\mathbf{u}_h^\alpha,\mathbf{v}_h^\alpha).
    \label{eq:gap_sbm_body_operator}
\end{align}
Here, $\mathcal{T}_h^{\mathrm{ext},\alpha}$ denotes the
collection of reconstructed gap elements, where the discrete
fields are evaluated through their Gap--SBM extensions. The notation $(\cdot,\cdot)_{\mathcal{T}_h^{\mathrm{ext},\alpha}}$
denotes the sum of the corresponding volume integrals
over all reconstructed gap elements.
The term $\mathcal{A}_{\mathrm{int,Gap}}^\alpha$
collects the DG contributions on internal interfaces
between adjacent gap elements, whereas
$\mathcal{A}_{\mathrm{ext,Gap}}^\alpha$
accounts for the external Dirichlet and Neumann boundary
conditions, excluding the candidate contact boundary.
The corresponding loading terms are included in
$\mathcal{L}_{\mathrm{Gap}}^\alpha$.
Unlike the SBM formulation, no surrogate-boundary flux
correction is required on the candidate contact boundary,
since the Gap--SBM reconstructs the integration domain
up to the physical interface.
The unilateral contact contribution is introduced
separately through $\mathcal{N}_{C,h}^{\mathrm{gap}}$.
The complete discrete problem reads: find
\begin{equation}
    \mathbf{u}_h
    =
    (\mathbf{u}_h^s,\mathbf{u}_h^m)
    \in
    \mathbf{V}_h^s\times\mathbf{V}_h^m
\end{equation}
such that
\begin{equation}
    \sum_{\alpha\in\{s,m\}}
        \mathcal{A}_{\mathrm{Gap}}^\alpha
        (\mathbf{u}_h^\alpha,\mathbf{v}_h^\alpha)
    +
    \mathcal{N}_{C,h}^{\mathrm{gap}}
        (\mathbf{u}_h,\mathbf{v}_h)
    =
    \sum_{\alpha\in\{s,m\}}
        \mathcal{L}_{\mathrm{Gap}}^\alpha
        (\mathbf{v}_h^\alpha),
    \qquad
    \forall\,
    \mathbf{v}_h
    \in
    \mathbf{V}_h^s\times\mathbf{V}_h^m .
    \label{eq:complete_gap_sbm_contact_formulation}
\end{equation}

\definecolor{gapPink}{HTML}{F4C7D7}
\definecolor{gapPoint}{HTML}{B2185B}
\definecolor{gapInterface}{HTML}{4D4D4D}
\definecolor{contactProjection}{HTML}{D55E00}

\newcommand{\legendpatchgap}{%
  \tikz[baseline=-0.45ex]
  \draw[
    fill=gapPink,
    fill opacity=0.92,
    draw=black,
    line width=0.4pt
  ] (0,0) rectangle (0.38,0.16);
}

\newcommand{\legendgappoint}{%
  \tikz[baseline=-0.45ex]
  \fill[gapPoint] (0.19,0.08) circle[radius=1.5pt];
}

\newcommand{\legendgapline}{%
  \tikz[baseline=-0.45ex]
  \draw[
    gapInterface,
    line width=0.85pt
  ] (0,0.08) -- (0.38,0.08);
}

\newcommand{\legendprojection}{%
  \tikz[baseline=-0.45ex]
  \draw[
    contactProjection,
    line width=1.15pt
  ] (0,0.08) -- (0.38,0.08);
}

\begin{figure*}[htb!]
    \centering

    \begin{subfigure}[t]{0.37\textwidth}
        \centering

        \begin{tikzpicture}
            \node[
                anchor=south west,
                inner sep=0pt
            ] (img) at (0,0) {
                \includegraphics[
                    width=\linewidth
                ]{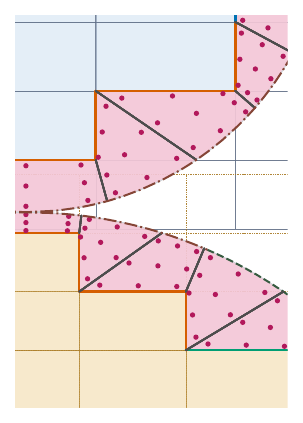}
            };

            \begin{scope}[
                x={(img.south east)},
                y={(img.north west)}
            ]

                \node[
                    font=\small\bfseries,
                    fill=white,
                    fill opacity=0.75,
                    text opacity=1,
                    inner sep=1pt
                ] at (0.50,0.88)
                {Master};

                \node[
                    font=\small\bfseries,
                    fill=white,
                    fill opacity=0.75,
                    text opacity=1,
                    inner sep=1pt
                ] at (0.50,0.12)
                {Slave};

            \end{scope}
        \end{tikzpicture}

        \caption{
            Gap--SBM reconstruction and quadrature support for the extended
            discrete fields.
        }
        \label{fig:gap_sbm_gap_interfaces}
    \end{subfigure}
    \hspace{15mm}
    \begin{subfigure}[t]{0.37\textwidth}
        \centering

        \begin{tikzpicture}
            \node[
                anchor=south west,
                inner sep=0pt
            ] (img) at (0,0) {
                \includegraphics[
                    width=\linewidth
                ]{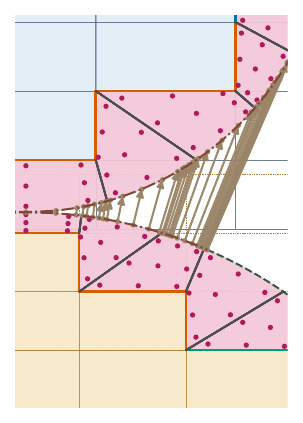}
            };

            \begin{scope}[
                x={(img.south east)},
                y={(img.north west)}
            ]

                \node[
                    font=\small\bfseries,
                    fill=white,
                    fill opacity=0.75,
                    text opacity=1,
                    inner sep=1pt
                ] at (0.50,0.88)
                {Master};

                \node[
                    font=\small\bfseries,
                    fill=white,
                    fill opacity=0.75,
                    text opacity=1,
                    inner sep=1pt
                ] at (0.50,0.12)
                {Slave};

            \end{scope}
        \end{tikzpicture}

        \caption{
            Slave-to-master contact projection on the reconstructed geometry.
        }
        \label{fig:gap_sbm_contact_projections}
    \end{subfigure}
    \hfill

    \vspace{0.8em}

    {\small
    \legendpatchgap\;
    \(\Omega_{\mathrm{gap}}\)
    \qquad
    \legendgappoint\;
    \(x_{\mathrm{gp}}^{\mathrm{gap}}\)
    \qquad
    \LegendLine{physicalN}{1.3pt}{dashed}
        \(\Gamma_N^\alpha\)
    \qquad
    \LegendLine{physicalC}{1.3pt}{dash dot}
    \(\Gamma_C^\alpha\)
    \qquad
    \LegendArrow{projectionContact}{1.35pt}\;
    \(x_{\mathrm{c}}\rightarrow x_{\Pi}\)
    }

    \caption{
        Local geometric construction employed by the Gap--SBM contact
        formulation.
        Left: reconstructed gap regions and associated quadrature.
        Right: one-pass slave-to-master contact pairing along the slave normal,
        defined directly on the reconstructed contact geometry.
    }
    \label{fig:gap_sbm_local_contact_geometry}
\end{figure*}
\subsection{Box-localized multipatch refinement}
\label{subsec:box_localized_refinement}

The multipatch Gap--SBM formulation introduced in
\cite{antonelli2026isogeometric} enables independently discretized spline
patches to be coupled across non-matching interfaces and can therefore be
exploited to introduce local refinement near immersed boundaries.
In the original boundary-oriented construction, however, the fine background
discretization is generated over the region containing the immersed geometry
before the active refined patch is extracted.
Consequently, fine background entities may be created over a substantially
larger region than the one ultimately retained in the discrete problem.

To localize both the refined discretization and its construction, we introduce
a \emph{box-localized multipatch refinement} strategy.
A user-defined refinement box $\mathcal{B}_r$ restricts the fine background
discretization to the region in which increased resolution is required,
whereas the remainder of the body is represented by a coarser base patch.
The two patches retain independent spline discretizations and are coupled
through the Gap--SBM multipatch formulation.

The construction is illustrated in
Fig.~\ref{fig:box_localized_refinement}.
Let $\Omega$ denote the physical domain and let $\mathcal{B}_r$ be a
refinement box aligned with the fine Cartesian discretization.
For a single refinement region, the physical domain is partitioned as
\begin{equation}
    \Omega^f
    =
    \Omega\cap\mathcal{B}_r,
    \qquad
    \Omega^b
    =
    \Omega\setminus\overline{\Omega^f},
    \label{eq:box_domain_partition}
\end{equation}
where the superscripts $f$ and $b$ denote the fine and base patches,
respectively.
The artificial interface separating the two patches is
\begin{equation}
    \Gamma_I
    =
    \partial\Omega^f
    \cap
    \partial\Omega^b
    =
    \partial\mathcal{B}_r\cap\Omega.
    \label{eq:box_coupling_interface}
\end{equation}
The same construction extends directly to multiple disjoint refinement boxes.

The fine-patch boundary consists of the portion of the physical boundary
contained in $\mathcal{B}_r$ and the artificial interface $\Gamma_I$.
Since the refinement box is aligned with the fine discretization,
$\Gamma_I$ is body-fitted on the fine side, whereas the external physical
boundary remains immersed.

For the base patch, the corresponding reference boundary is
\begin{equation}
    \Gamma_{\mathrm{ref}}^b
    =
    \Gamma_{\mathrm{phys}}^b
    \cup
    \Gamma_I,
    \qquad
    \Gamma_{\mathrm{phys}}^b
    =
    \Gamma
    \setminus
    \left(
        \Gamma\cap\overline{\mathcal{B}_r}
    \right).
    \label{eq:base_reference_boundary}
\end{equation}
This boundary is generally immersed with respect to the coarse background
discretization.
A base surrogate boundary $\widetilde{\Gamma}^b$ is therefore constructed
independently, and the region separating
$\widetilde{\Gamma}^b$ from $\Gamma_{\mathrm{ref}}^b$
is reconstructed through the Gap--SBM
\cite{antonelli2026isogeometric,gorgi2026isogeometric}.
As in the standard Gap--SBM construction, the reconstructed elements are used
only for numerical integration and introduce no additional degrees of freedom.


\definecolor{boxBaseGrid}{HTML}{91A7B5}
\definecolor{boxRefinement}{HTML}{D55E00}
\definecolor{boxTrueBoundary}{HTML}{202020}
\definecolor{boxFineGrid}{HTML}{A6761D}
\definecolor{boxFineFill}{HTML}{F2D7A3}
\definecolor{boxBaseFill}{HTML}{CFDFF0}
\definecolor{boxBaseReference}{HTML}{245B88}
\definecolor{boxBaseSurrogate}{HTML}{0072B2}
\definecolor{boxFineSurrogate}{HTML}{D62728}
\definecolor{boxInterface}{HTML}{009E73}
\definecolor{boxGapFill}{HTML}{F4C7D7}
\definecolor{boxGapPoint}{HTML}{B2185B}

\newcommand{\legendboxbasegrid}{%
  \tikz[baseline=-0.45ex]
  \draw[boxBaseGrid,line width=0.6pt] (0,0.08) -- (0.42,0.08);
}
\newcommand{\legendboxrefinement}{%
  \tikz[baseline=-0.45ex]
  \draw[boxRefinement,line width=1.0pt,dashed] (0,0.08) -- (0.42,0.08);
}
\newcommand{\legendboxtrue}{%
  \tikz[baseline=-0.45ex]
  \draw[boxTrueBoundary,line width=1.2pt] (0,0.08) -- (0.42,0.08);
}
\newcommand{\legendboxfinegrid}{%
  \tikz[baseline=-0.45ex]
  \draw[boxFineGrid,line width=0.55pt] (0,0.08) -- (0.42,0.08);
}
\newcommand{\legendboxbaseactive}{%
  \tikz[baseline=-0.45ex]
  \draw[fill=boxBaseFill,draw=boxBaseGrid,line width=0.45pt]
  (0,0) rectangle (0.42,0.16);
}
\newcommand{\legendboxfineactive}{%
  \tikz[baseline=-0.45ex]
  \draw[fill=boxFineFill,draw=boxFineGrid,line width=0.45pt]
  (0,0) rectangle (0.42,0.16);
}
\newcommand{\legendboxbaseref}{%
  \tikz[baseline=-0.45ex]
  \draw[boxBaseReference,line width=1.1pt,dashed] (0,0.08) -- (0.42,0.08);
}
\newcommand{\legendboxbasesurrogate}{%
  \tikz[baseline=-0.45ex]
  \draw[boxBaseSurrogate,line width=1.2pt] (0,0.08) -- (0.42,0.08);
}
\newcommand{\legendboxfinesurrogate}{%
  \tikz[baseline=-0.45ex]
  \draw[boxFineSurrogate,line width=1.2pt] (0,0.08) -- (0.42,0.08);
}
\newcommand{\legendboxinterface}{%
  \tikz[baseline=-0.45ex]
  \draw[boxInterface,line width=1.3pt] (0,0.08) -- (0.42,0.08);
}
\newcommand{\legendboxgap}{%
  \tikz[baseline=-0.45ex]
  \draw[fill=boxGapFill,draw=boxTrueBoundary,line width=0.35pt]
  (0,0) rectangle (0.42,0.16);
}
\newcommand{\legendboxgappoint}{%
  \tikz[baseline=-0.45ex]
  \fill[boxGapPoint] (0.21,0.08) circle[radius=1.5pt];
}

\begin{figure*}[t]
    \centering

    \begin{subfigure}[t]{0.315\textwidth}
        \centering
        \includegraphics[
            width=\linewidth,
            height=0.38\textheight,
            keepaspectratio
        ]{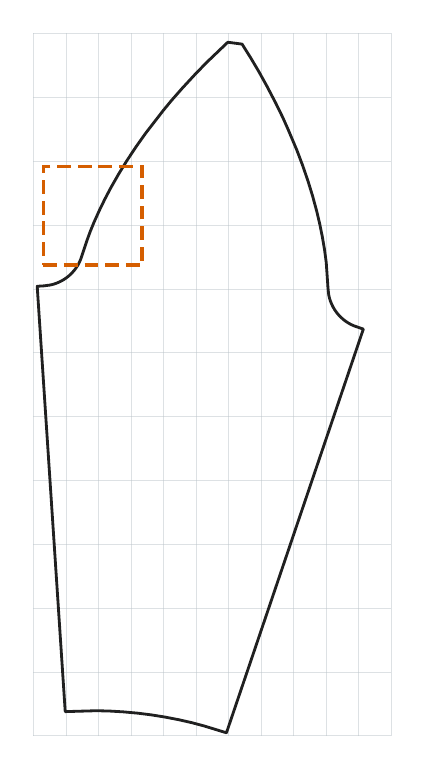}
        \caption{
            Base discretization and local refinement box.
        }
        \label{fig:box_refinement_background}
    \end{subfigure}
    \hfill
    \begin{subfigure}[t]{0.315\textwidth}
        \centering
        \includegraphics[
            width=\linewidth,
            height=0.38\textheight,
            keepaspectratio
        ]{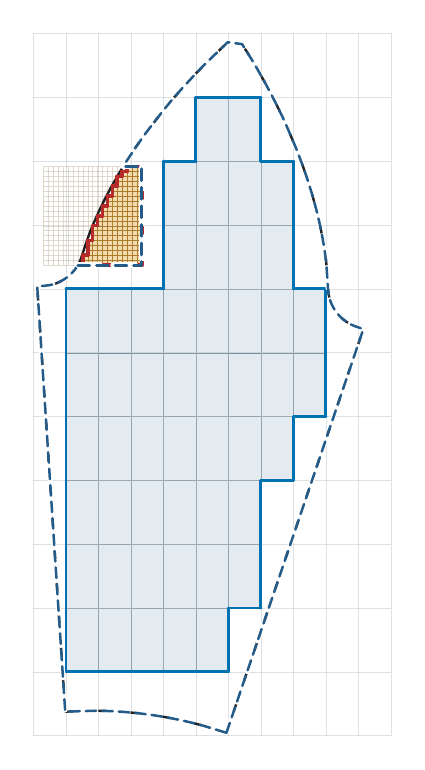}
        \caption{
            Geometric partition and construction of the fine patch.
        }
        \label{fig:box_refinement_surrogate}
    \end{subfigure}
    \hfill
    \begin{subfigure}[t]{0.315\textwidth}
        \centering
        \includegraphics[
            width=\linewidth,
            height=0.38\textheight,
            keepaspectratio
        ]{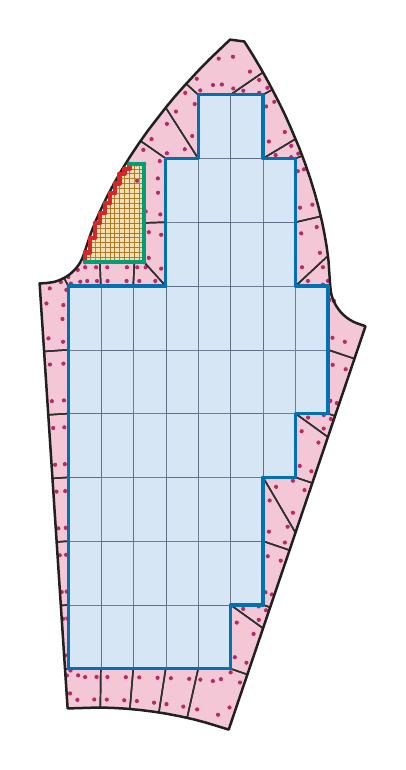}
        \caption{
            Final discretization and Gap--SBM coupling geometry.
        }
        \label{fig:box_refinement_active}
    \end{subfigure}

    \vspace{0.65em}

    {\scriptsize
    \begin{tabular}{@{}p{0.31\textwidth}p{0.31\textwidth}p{0.31\textwidth}@{}}
        \legendboxtrue\;
        Imported physical boundary $\Gamma$
        &
        \legendboxbasegrid\;
        Base background mesh $\mathcal{T}_h^b$
        &
        \legendboxrefinement\;
        Refinement box $\mathcal{B}_r$
        \\[0.45em]

        \legendboxfinegrid\;
        Fine background mesh $\mathcal{T}_h^f$
        &
        \legendboxbaseref\;
        Base reference boundary $\Gamma_{\mathrm{ref}}^b$
        &
        \legendboxinterface\;
        Coupling interface $\Gamma_I$
        \\[0.45em]

        \legendboxbaseactive\;
        Base active knot spans $\mathcal{A}_h^b$
        &
        \legendboxfineactive\;
        Fine active knot spans $\mathcal{A}_h^f$
        &
        \legendboxbasesurrogate\;
        Base surrogate boundary $\widetilde{\Gamma}^b$
        \\[0.45em]

        \legendboxfinesurrogate\;
        Fine outer surrogate boundary
        &
        \legendboxgap\;
        Base Gap--SBM region $\Omega_{\mathrm{gap}}^b$
        &
        \legendboxgappoint\;
        Gap quadrature points
    \end{tabular}
    }

    \caption{
        Box-localized multipatch construction.
        A refinement box restricts the fine background discretization to the
        region requiring increased resolution~(a).
        The box partitions the physical domain into independent base and fine
        patches and defines the artificial interface $\Gamma_I$~(b).
        The corresponding active discretizations are constructed
        independently, while the base patch is reconstructed up to
        $\Gamma_{\mathrm{ref}}^b$ through the Gap--SBM.
        Along the effective coupling interface \(\Gamma_I^{\mathrm{cpl}}\), the fine patch is body-fitted and is coupled to the reconstructed base-patch solution through Eq.~\eqref{eq:box_skew_nitsche_coupling}.
    }
    \label{fig:box_localized_refinement}
\end{figure*}

\subsubsection{Gap--SBM coupling across the local refinement interface}
\label{subsubsec:box_gap_coupling}

The coupling across $\Gamma_I$ follows the multipatch Gap--SBM formulation introduced in \cite{antonelli2026isogeometric}. The base-patch displacement and stress traces are reconstructed from $\widetilde{\Gamma}^b$ through the Gap--SBM extension, whereas the fine-patch quantities are evaluated directly on its computational boundary.

The geometrical interface $\Gamma_I$, defined by the refinement box, does not necessarily coincide with the interface effectively shared by the two computational domains. When the fine patch employs Gap--SBM, its reconstruction extends to the reference boundary, and the complete interface is available for coupling. Conversely, when the standard SBM is employed, the fine-patch computational domain terminates at its surrogate boundary, which may depart from $\Gamma_I$ before reaching the original physical boundary.

We therefore distinguish the effective coupling interface $\Gamma_I^{\mathrm{cpl}}$, where both patches provide corresponding discrete traces, from the remaining portion $\Gamma_I^{\mathrm{rem}}$:
\begin{equation}
    \Gamma_I =
    \Gamma_I^{\mathrm{cpl}} \cup \Gamma_I^{\mathrm{rem}},
    \qquad
    \Gamma_I^{\mathrm{cpl}} \cap \Gamma_I^{\mathrm{rem}} = \emptyset,
    \label{eq:box_interface_partition}
\end{equation}
up to common endpoints. For the Gap--SBM treatment of the fine patch, $\Gamma_I^{\mathrm{cpl}}=\Gamma_I$ and $\Gamma_I^{\mathrm{rem}}=\emptyset$. In the SBM case, the reconstructed boundary of the base patch may extend beyond the effective coupling interface, leaving a portion $\Gamma_I^{\mathrm{rem}}$ without a corresponding fine-patch trace.

The displacement and traction continuity conditions are therefore weakly enforced only along $\Gamma_I^{\mathrm{cpl}}$.

Let $\mathcal{E}_h^b(\mathbf{w}_{b,h})$ denote the extension of a discrete
base-patch field to the reconstructed region.
The displacement and stress traces on $\Gamma_I$ are therefore
\begin{equation}
    \mathbf{u}_{b,h}^{\mathrm{ext}}
    =
    \mathcal{E}_h^b(\mathbf{u}_{b,h}),
    \qquad
    \boldsymbol{\sigma}_{b,h}^{\mathrm{ext}}
    =
    \boldsymbol{\sigma}
    \left(
        \mathcal{E}_h^b(\mathbf{u}_{b,h})
    \right),
    \qquad
    \text{on }\Gamma_I^{\mathrm{cpl}},
    \label{eq:base_extended_interface_fields}
\end{equation}
whereas the fine-patch quantities are evaluated directly on the interface.

Let $\mathbf{n}_I$ denote a common interface normal directed from the fine
patch towards the base patch.
For a discrete field
$\mathbf{w}_h=(\mathbf{w}_{f,h},\mathbf{w}_{b,h})$, we define
\begin{equation}
    \llbracket \mathbf{w}_h \rrbracket
    =
    \mathbf{w}_{f,h}
    -
    \mathcal{E}_h^b(\mathbf{w}_{b,h}),
    \label{eq:box_displacement_jump}
\end{equation}
and the corresponding average traction as
\begin{equation}
    \left\{\!\left\{
        \mathbf{t}_h(\mathbf{w}_h)
    \right\}\!\right\}
    =
    \frac{1}{2}
    \left[
        \boldsymbol{\sigma}_f(\mathbf{w}_{f,h})\mathbf{n}_I
        +
        \boldsymbol{\sigma}_{b,h}^{\mathrm{ext}}
        (\mathbf{w}_{b,h})\mathbf{n}_I
    \right].
    \label{eq:box_average_traction}
\end{equation}

Displacement and traction continuity across $\Gamma_I$ are weakly enforced
using the penalty-free skew-symmetric Nitsche formulation adopted in
\cite{antonelli2026isogeometric}.
The interface contribution reads
\begin{align}
    \mathcal{A}_{I,h}
    (\mathbf{u}_h,\mathbf{v}_h)
    =
    &
    -
    \int_{\Gamma_I^{\mathrm{cpl}}}
        \left\{\!\left\{
            \mathbf{t}_h(\mathbf{u}_h)
        \right\}\!\right\}
        \cdot
        \llbracket\mathbf{v}_h\rrbracket
        \,
        \mathrm{d}\Gamma
    \nonumber\\
    &
    +
    \int_{\Gamma_I^{\mathrm{cpl}}}
        \left\{\!\left\{
            \mathbf{t}_h(\mathbf{v}_h)
        \right\}\!\right\}
        \cdot
        \llbracket\mathbf{u}_h\rrbracket
        \,
        \mathrm{d}\Gamma .
    \label{eq:box_skew_nitsche_coupling}
\end{align}
All quantities entering Eq.~\eqref{eq:box_skew_nitsche_coupling}
are evaluated on the effective coupling interface
$\Gamma_I^{\mathrm{cpl}}$, where both patches provide corresponding
discrete traces.
No additional coupling degrees of freedom or Lagrange multipliers
are introduced.
The remaining interface portion $\Gamma_I^{\mathrm{rem}}$ requires a different treatment. Although this segment belongs to the reconstructed boundary of the base patch, it is not shared by the fine-patch computational domain and therefore cannot contribute to the multipatch coupling terms. Furthermore, since $\Gamma_I^{\mathrm{rem}}$ is an artificial boundary introduced by the geometrical partition, no independently prescribed physical boundary conditions are available on it.

To address this situation, the corresponding boundary contributions are evaluated using the Gap--SBM reconstruction combined with the enhanced SBM projection introduced in \cite{gorgi2026isogeometric}. Specifically, the quadrature points on $\Gamma_I^{\mathrm{rem}}$ are projected onto the closest points of the original physical boundary $\Gamma$. The resulting shift vectors are employed in the enhanced shifted-boundary representation to transfer the relevant physical boundary information to the integration points on the artificial segment.

This treatment allows the reconstructed base-patch boundary to extend beyond the effective coupling interface without introducing additional prescribed data on the artificial boundary. Consequently, the standard multipatch coupling terms are assembled exclusively along $\Gamma_I^{\mathrm{cpl}}$, whereas the remaining portion is handled through the projected boundary contributions.

The complete locally refined problem combines the bulk
contributions of the two patches with the corresponding
interface, external-boundary, and contact terms.

\begin{rem}
The proposed construction allows the surrogate representation
of a single immersed boundary to be split between independently
discretized patches. The contact region and the remaining
boundary can therefore be represented using different mesh
sizes and spline degrees, without propagating refinement
throughout the background discretization.

In the numerical examples, the base patch is reconstructed
through Gap--SBM, whereas the immersed contact boundary
of the fine patch can be treated using either SBM or Gap--SBM.
In the SBM case, the coupling is restricted to
$\Gamma_I^{\mathrm{cpl}}$, where both patches provide
corresponding traces, while the remaining portion
$\Gamma_I^{\mathrm{rem}}$ is treated using the enhanced SBM projection.
\end{rem}

\section{Numerical examples}
\label{sec:numerical_examples}

This section assesses the accuracy and computational efficiency of the proposed
immersed isogeometric contact formulations through numerical examples of
increasing complexity.

Two-body patch tests are first considered to verify the consistency of the
contact discretization.
A body-fitted configuration is used to assess the mortar-based one-pass
contact formulation independently of geometrical errors, whereas a fully
immersed rotated configuration is employed to investigate the effect of the
different geometrical treatments provided by the SBM and Gap--SBM in the
presence of mixed boundary-condition transitions.

The Hertzian contact problem is then used as the main quantitative benchmark.
The numerical contact-pressure distribution is compared with the analytical
Hertz solution, and mesh-convergence studies are performed for both the SBM
and Gap--SBM formulations.
The same benchmark is subsequently employed to evaluate the computational
efficiency of the proposed local multipatch refinement strategies, comparing
uniform refinement, boundary-oriented refinement, and the box-localized
construction introduced in Sec.~\ref{subsec:box_localized_refinement}.

Finally, a gear--pinion problem is considered to demonstrate the application
of the methodology to a more complex immersed geometry and to assess the
ability of the locally refined formulation to resolve strongly localized
contact fields.


For the patch tests, the displacement error is measured through the
$L^2$ norm
\begin{equation}
    \left\|
        \mathbf{u}^{\mathrm{ex}}-\mathbf{u}_h
    \right\|_{L^2(\Omega_e)}
    =
    \left[
        \int_{\Omega_e}
        \left\|
            \mathbf{u}^{\mathrm{ex}}-\mathbf{u}_h
        \right\|^2
        \,\mathrm{d}\Omega
    \right]^{1/2},
    \label{eq:numerical_displacement_error}
\end{equation}
where $\mathbf{u}^{\mathrm{ex}}$ denotes the analytical solution and
$\Omega_e$ the domain over which the error is evaluated.

Similarly, the stress error is defined as
\begin{equation}
    \left\|
        \boldsymbol{\sigma}^{\mathrm{ex}}
        -
        \boldsymbol{\sigma}_h
    \right\|_{L^2(\Omega_e)}
    =
    \left[
        \int_{\Omega_e}
        \left\|
            \boldsymbol{\sigma}^{\mathrm{ex}}
            -
            \boldsymbol{\sigma}_h
        \right\|_{\mathrm{F}}^2
        \,\mathrm{d}\Omega
    \right]^{1/2},
    \label{eq:numerical_stress_error}
\end{equation}
where $\|\cdot\|_{\mathrm{F}}$ denotes the Frobenius norm.

For the Hertzian benchmarks, the boundary convergence measure is based on
the normal stress recovered from the discrete displacement field. We denote
\begin{equation}
    \sigma_{nn,h}
    =
    \mathbf{n}^{T}\boldsymbol{\sigma}_{h}\mathbf{n},
    \qquad
    \sigma_{nn}^{\mathrm H}
    =
    -p_{N}^{\mathrm H},
    \label{eq:hertz_normal_stress}
\end{equation}
where $\boldsymbol{\sigma}_{h}$ denotes the stress evaluated on the physical
contact boundary using the shifted field for SBM and the extended field for
Gap--SBM. The corresponding relative $L^2$ normal-stress error is
\begin{equation}
    e_{\sigma_{nn}}
    =
    \frac{
        \left\|
            \sigma_{nn,h}-\sigma_{nn}^{\mathrm H}
        \right\|_{L^2(\Gamma_C)}
    }{
        \left\|
            \sigma_{nn}^{\mathrm H}
        \right\|_{L^2(\Gamma_C)}
    }.
    \label{eq:hertz_normal_stress_error}
\end{equation}
Here, $p_{N}^{\mathrm H}$ is the Hertzian pressure distribution, extended by
zero outside the analytical contact interval. The error is evaluated over
the complete candidate contact boundary $\Gamma_C$, rather than only over
the numerically active contact region.

Unless otherwise stated, the displacement and stress errors reported below
are also presented in relative form, normalized by the corresponding norm of
the analytical solution over the same integration domain.

All error integrals are evaluated using sufficiently accurate Gaussian
quadrature.
For SBM computations, volume errors are evaluated over the portion of the
surrogate domain contained in the physical domain,
\begin{equation}
    \Omega_e
    =
    \widetilde{\Omega}_h\cap\Omega,
\end{equation}
with the analytical solution evaluated at the corresponding quadrature
points.
For the Gap--SBM, the reconstructed physical region is included in the error
integration domain.
Contact quantities are always evaluated on the physical contact boundary,
using the shifted or extended discrete fields associated with the SBM and
Gap--SBM formulations, respectively.

Additional tests were also performed by replacing the
segmentation-based mortar integration with an analogous
node-to-segment contact treatment. For the numerical examples
considered in this work, the two approaches produced essentially
indistinguishable results in terms of contact-pressure distributions
and global displacement fields. A noticeable difference was observed
only in the contact patch test discussed in this section, where the
mortar segmentation is required to recover the uniform stress transfer
across the non-matching interface with the expected accuracy.
For consistency, all results reported in the remainder of the paper
therefore employ the mortar-based integration strategy.
\subsection{Contact patch tests}
\label{subsec:numerical_patch_tests}

The contact formulation is first assessed through the two patch-test
configurations illustrated in
Fig.~\ref{fig:sbm_contact_patch_test_geometries}. All quantities are
dimensionless. In both tests, the characteristic length is set to
$L=0.5$, and the two bodies are modeled as homogeneous isotropic linear
elastic solids with Young's modulus $E=2000$ and Poisson's ratio
$\nu=0$. Frictionless contact is considered, and the Nitsche stabilization
parameter is set to $\gamma_N=\gamma_0 \,p^2/h_C$, with
$\gamma_0=E_s=2000$, where $E_s$ denotes the Young's modulus of the slave body, for both the SBM and Gap--SBM formulations.
A uniform compressive traction of magnitude $t_N=0.3$  is prescribed such
that the analytical solution corresponds to a constant compressive stress
state transmitted across the interface.

The first configuration,
Fig.~\ref{fig:patch_test_equal_geometry}, consists of two equal-sized
rectangles of dimensions $3L\times L$. It is designed to isolate the
consistency of the contact formulation, with only the common contact
interface treated as immersed.

The second configuration,
Fig.~\ref{fig:patch_test_small_geometry}, consists of a lower rectangle of
dimensions $3L\times L$ and an upper square of dimensions $L\times L$.
The complete mechanical problem, including geometry, loading, and boundary
conditions, is rigidly rotated by $15^\circ$ with respect to the Cartesian
background discretizations. This configuration is used to investigate the
effect of a fully immersed, non-smooth boundary and, in particular, the
surrogate-to-true geometrical treatment in the vicinity of contact corners.
In both configurations, the lower rectangle is selected as the slave body.
Comparable results were obtained upon reversing the master--slave assignment.

\begin{figure*}[htb!]
    \centering

    \tikzset{
        body/.style={
            draw=black,
            fill=gray!35,
            line width=0.9pt
        },
        traction/.style={
            -{Latex[length=2mm,width=1.3mm]},
            line width=0.8pt
        },
        dimension/.style={
            <->,
            >=Latex,
            line width=0.6pt
        },
        extension/.style={
            densely dashed,
            line width=0.45pt
        }
    }

    \begin{subfigure}[t]{0.48\textwidth}
        \centering

        \begin{tikzpicture}[x=1cm,y=1cm]
            \def\L{1.25}

            \draw[body]
                (0,0) rectangle ({3*\L},\L);

            \draw[body]
                (0,\L) rectangle ({3*\L},{2*\L});

            \foreach \x in {0.35,0.85,1.35,1.85,2.35,2.85,3.35} {
                \draw[traction]
                    (\x,3.05) -- (\x,{2*\L+0.02});
            }

            \node at ({1.5*\L},3.27) {$t_N$};

            \draw[line width=0.9pt]
                (0,0) -- ({3*\L},0);

            \foreach \x in {0,0.25,...,3.75} {
                \draw[line width=0.55pt]
                    (\x,0) -- ++(-0.16,-0.14);
            }

            \draw[extension]
                (-0.15,0) -- (-0.62,0);
            \draw[extension]
                (-0.15,\L) -- (-0.62,\L);
            \draw[extension]
                (-0.15,{2*\L}) -- (-0.62,{2*\L});

            \draw[dimension]
                (-0.48,0.04) -- (-0.48,{\L-0.04});
            \draw[dimension]
                (-0.48,{\L+0.04}) -- (-0.48,{2*\L-0.04});

            \node[left] at (-0.48,{0.5*\L}) {$L$};
            \node[left] at (-0.48,{1.5*\L}) {$L$};

            \draw[extension]
                (0,-0.15) -- (0,-0.58);
            \draw[extension]
                ({3*\L},-0.15) -- ({3*\L},-0.58);

            \draw[dimension]
                (0.04,-0.45) -- ({3*\L-0.04},-0.45);

            \node[below] at ({1.5*\L},-0.45) {$3L$};
        \end{tikzpicture}

        \caption{
            Equal-sized bodies with traction applied only on the upper body.
        }
        \label{fig:patch_test_equal_geometry}
    \end{subfigure}
    \hfill
\begin{subfigure}[t]{0.48\textwidth}
    \centering

    \begin{tikzpicture}[x=1cm,y=1cm]

        \def\L{1.25}
        \def\angleRot{15}

        \coordinate (rotcenter) at ({1.5*\L},\L);

        \begin{scope}[
            rotate around={\angleRot:(rotcenter)}
        ]


            \draw[body]
                (0,0) rectangle ({3*\L},\L);

            \draw[body]
                (\L,\L) rectangle ({2*\L},{2*\L});

            \coordinate (lowerleft) at (0,0);


            \foreach \x in {1.48,1.88,2.28} {
                \draw[traction]
                    (\x,3.05) -- (\x,{2*\L+0.02});
            }

            \foreach \x in {0.25,0.62,0.99} {
                \draw[traction]
                    (\x,2.02) -- (\x,{\L+0.02});
            }

            \foreach \x in {2.76,3.13,3.50} {
                \draw[traction]
                    (\x,2.02) -- (\x,{\L+0.02});
            }

            \node[fill=white,inner sep=1pt]
                at ({1.5*\L},3.27) {$t_N$};

            \node[fill=white,inner sep=1pt]
                at ({0.5*\L},2.24) {$t_N$};

            \node[fill=white,inner sep=1pt]
                at ({2.5*\L},2.24) {$t_N$};


            \draw[line width=0.9pt]
                (0,0) -- ({3*\L},0);

            \foreach \x in {0,0.25,...,3.75} {
                \draw[line width=0.55pt]
                    (\x,0) -- ++(-0.16,-0.14);
            }


            \def\xDim{-0.62}

            \draw[extension]
                (0,0) -- (\xDim,0);

            \draw[extension]
                (0,\L) -- (\xDim,\L);

            \draw[extension]
                (\L,{2*\L}) -- (\xDim,{2*\L});

            \draw[dimension]
                (\xDim,0.05)
                --
                (\xDim,{\L-0.05});

            \draw[dimension]
                (\xDim,{\L+0.05})
                --
                (\xDim,{2*\L-0.05});

            \node[
                fill=white,
                inner sep=1pt,
                anchor=east
            ]
                at (\xDim,{0.5*\L})
                {$L$};

            \node[
                fill=white,
                inner sep=1pt,
                anchor=east
            ]
                at (\xDim,{1.5*\L})
                {$L$};


            \def\yDim{-0.72}

            \draw[extension]
                (0,-0.08) -- (0,\yDim);

            \draw[extension]
                ({3*\L},-0.08) -- ({3*\L},\yDim);

            \draw[dimension]
                (0.05,\yDim)
                --
                ({3*\L-0.05},\yDim);

            \node[
                fill=white,
                inner sep=1.5pt
            ]
                at ({1.5*\L},\yDim)
                {$3L$};

        \end{scope}

        %
        %

        \draw[
            densely dashed,
            gray,
            line width=0.55pt
        ]
            (lowerleft) -- ++(0.95,0);

        \draw[
            ->,
            >=Latex,
            line width=0.55pt
        ]
            ($(lowerleft)+(0.48,0)$)
            arc[
                start angle=0,
                end angle=\angleRot,
                radius=0.48
            ];

        \node[
            fill=white,
            inner sep=1pt
        ]
            at ($(lowerleft)+(7.5:0.75)$)
            {$15^\circ$};

    \end{tikzpicture}

    \caption{
        Smaller-on-larger fully immersed configuration, rigidly rotated by
        $15^\circ$ with respect to the Cartesian background discretization.
    }
    \label{fig:patch_test_small_geometry}

\end{subfigure}

    \caption{
        Geometries and loading conditions considered for the two-body contact
patch tests.
    }
    \label{fig:sbm_contact_patch_test_geometries}
\end{figure*}

\subsubsection{Equal-size rectangles: contact consistency}
\label{subsubsec:equal_rectangle_patch_test}

In the first patch test, only the common contact interface is immersed,
whereas the remaining external boundaries are aligned with the background
discretization. This deliberately removes the influence of immersed corners
and of transitions between different boundary-condition types, allowing the
contact discretization itself to be assessed independently of these
geometrical effects.

The numerical solutions obtained with the SBM and Gap--SBM are reported in
Fig.~\ref{fig:patch_test_equal_results}. Both formulations reproduce the
analytical compression state up to numerical precision. The horizontal
displacement remains negligible, the analytical vertical displacement field
is recovered, and the deviation of the vertical stress from its exact value,
\begin{equation}
    \Delta\sigma_{yy}
    =
    \sigma_{yy}
    -
    \sigma_{yy}^{\mathrm{ex}},
\end{equation}
is at the level of floating-point accuracy.

Since the SBM and Gap--SBM employ the same segmentation-based mortar
integration and Nitsche enforcement, this result verifies that the proposed
contact treatment passes the two-body patch test when the physical contact
interface is not affected by the geometrical representation of
mixed-boundary corners.

\definecolor{jetA}{HTML}{000080}
\definecolor{jetB}{HTML}{0000FF}
\definecolor{jetC}{HTML}{007FFF}
\definecolor{jetD}{HTML}{00FFFF}
\definecolor{jetE}{HTML}{7DFF7A}
\definecolor{jetF}{HTML}{FFFF00}
\definecolor{jetG}{HTML}{FF7F00}
\definecolor{jetH}{HTML}{FF0000}
\definecolor{jetI}{HTML}{800000}

\pgfdeclarehorizontalshading{matplotlibjet}{100bp}{
  color(0bp)=(jetA);
  color(12.5bp)=(jetB);
  color(25bp)=(jetC);
  color(37.5bp)=(jetD);
  color(50bp)=(jetE);
  color(62.5bp)=(jetF);
  color(75bp)=(jetG);
  color(87.5bp)=(jetH);
  color(100bp)=(jetI)
}

\newcommand{\patchresultpanel}[6]{%
  \begin{subfigure}[t]{0.315\textwidth}
    \centering

    \compactcolorbar%
      {#1}%
      {#2}%
      {#3}

    \vspace{0.2ex}

    \includegraphics[
      width=0.90\linewidth,
      trim=12 12 12 12,
      clip
    ]{#4}

    \caption{#5}
    \label{#6}
  \end{subfigure}%
}



\newcommand{\patchsmallresultpanel}[6]{%
  \begin{subfigure}[t]{0.31\linewidth}
    \centering

    \compactcolorbar%
      {#1}%
      {#2}%
      {#3}

    \vspace{0.5ex}

    \includegraphics[
      height=0.185\textheight,
      width=0.94\linewidth,
      keepaspectratio,
      trim=12 12 12 12,
      clip
    ]{#4}

    \caption{#5}
    \label{#6}
  \end{subfigure}%
}

\newcommand{\compactcolorbar}[4][0.92\linewidth]{%
  \begin{minipage}[t]{#1}
    \centering

    \parbox[c][2.4ex][c]{\linewidth}{%
      \centering
      \scriptsize $#3$
    }

    \vspace{0.15ex}

    \parbox[c][1.8ex][c]{\linewidth}{%
      \tiny
      \makebox[\linewidth]{%
        $#2$%
        \hfill
        $#4$%
      }%
    }

    \vspace{-0.15ex}

    \begin{tikzpicture}
      \path[
        shade,
        shading=matplotlibjet,
        draw=black,
        line width=0.2pt
      ]
      (0,0) rectangle (\linewidth,1.7mm);
    \end{tikzpicture}
  \end{minipage}%
}








\begin{figure*}[htb!]

  \captionsetup[subfigure]{
    font=small,
    justification=centering,
    singlelinecheck=false,
    skip=3pt
  }

  \centering

  \begin{minipage}[t]{0.485\textwidth}
    \centering

    {\small\bfseries SBM}

    \vspace{0.7ex}

    \patchsmallresultpanel
      {-3.38}
      {u_x\;(\times 10^{-19})}
      {6.04}
      {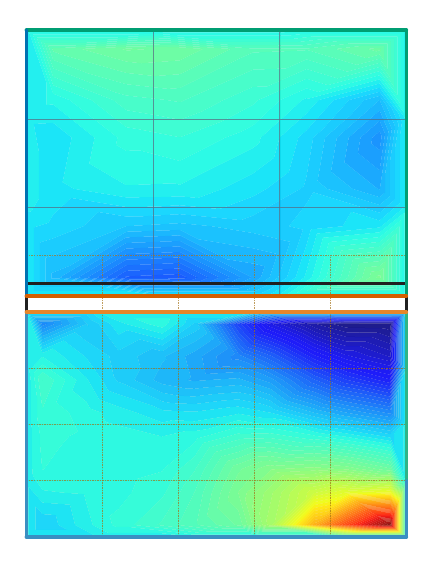}
      {Horizontal\\ displacement.}
      {fig:patch_test_equal_sbm_ux}
    \hfill
    \patchsmallresultpanel
      {-3.0}
      {u_y\;(\times 10^{-3})}
      {0}
      {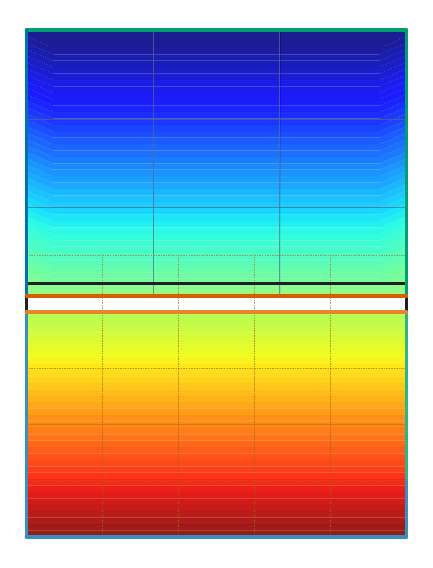}
      {Vertical\\ displacement.}
      {fig:patch_test_equal_sbm_uy}
    \hfill
    \patchsmallresultpanel
      {-2.7}
      {\Delta\sigma_{yy}\;(\times 10^{-16})}
      {6.8}
      {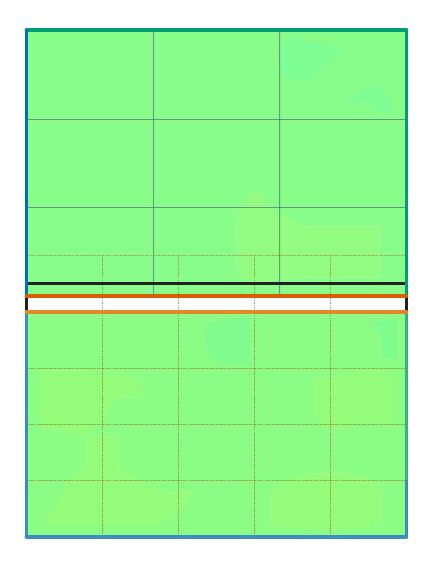}
      {Vertical stress\\ deviation.}
      {fig:patch_test_equal_sbm_syy}

  \end{minipage}
  \hfill
  \begin{minipage}[t]{0.485\textwidth}
    \centering

    {\small\bfseries Gap--SBM}

    \vspace{0.7ex}

    \patchsmallresultpanel
      {-6.55}
      {u_x\;(\times 10^{-10})}
      {6.55}
      {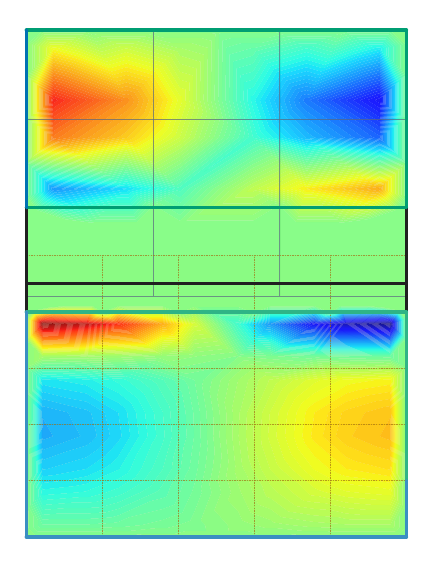}
      {Horizontal\\ displacement.}
      {fig:patch_test_equal_gap_ux}
    \hfill
    \patchsmallresultpanel
      {-3.0}
      {u_y\;(\times 10^{-3})}
      {0}
      {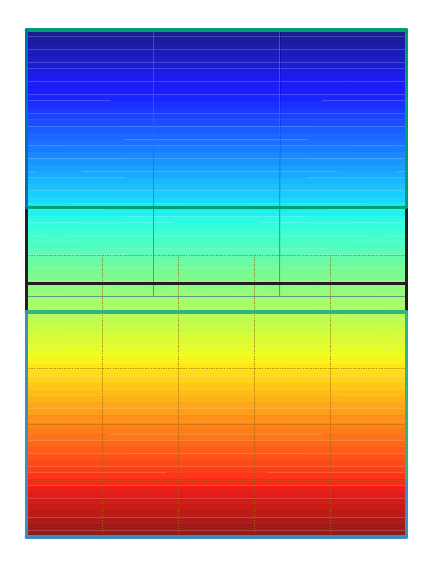}
      {Vertical\\ displacement.}
      {fig:patch_test_equal_gap_uy}
    \hfill
    \patchsmallresultpanel
      {-1.3}
      {\Delta\sigma_{yy}\;(\times 10^{-17})}
      {3.5}
      {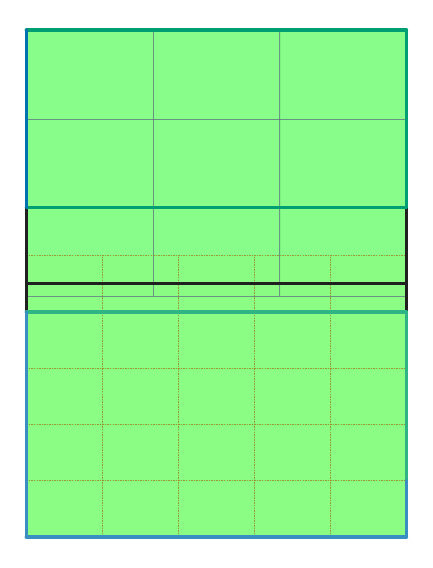}
      {Vertical stress\\ deviation.}
      {fig:patch_test_equal_gap_syy}

  \end{minipage}

  \caption{
    Equal-size rectangular contact patch test. Displacement and
    vertical-stress fields obtained with the SBM (left) and Gap--SBM (right).
    Both formulations reproduce the uniform compression state up to numerical
    precision. The stress deviation is defined as
    $\Delta\sigma_{yy}
    =\sigma_{yy}-\sigma_{yy}^{\mathrm{ex}}
    =\sigma_{yy}+0.3$.
  }
  \label{fig:patch_test_equal_results}

\end{figure*}

\subsubsection{Fully immersed rotated configuration}
\label{subsubsec:rotated_patch_test}

The second patch test considers the smaller-on-larger configuration of
Fig.~\ref{fig:patch_test_small_geometry}. The complete problem, including
the geometry, loading, and boundary conditions, is rigidly rotated with
respect to the Cartesian background meshes. Consequently, all physical
boundaries are immersed, including the corners at which the contact boundary
meets the external Neumann boundary. The analytical solution nevertheless
remains the same uniform stress-transmission state. The test therefore
isolates the influence of the immersed geometrical representation without
introducing additional mechanical complexity.

The corresponding SBM and Gap--SBM constructions are compared in
Fig.~\ref{fig:rotated_patch_comparison}. For the SBM,
Fig.~\ref{fig:rotated_patch_sbm_mapping}, boundary information is transferred
from the surrogate to the physical boundary through closest-point
projections. In the vicinity of the contact corners, however, the image of
the surrogate boundary does not cover the complete physical contact
interface. In particular, under the standard SBM construction adopted here \cite{atallah2021shifted}, portions of the true contact boundary have no corresponding surrogate image. Under the standard closest-point projection strategy adopted here, the resulting contact integration does not cover the complete physical interface, preventing the uniform contact traction from being transmitted exactly up to the contact corners.


\definecolor{bcDirichlet}{HTML}{0072B2}
\definecolor{bcNeumann}{HTML}{009D71}
\definecolor{bcContact}{HTML}{D55C00}

\definecolor{rdBuA}{HTML}{053061}
\definecolor{rdBuB}{HTML}{2166AC}
\definecolor{rdBuC}{HTML}{4393C3}
\definecolor{rdBuD}{HTML}{92C5DE}
\definecolor{rdBuE}{HTML}{D1E5F0}
\definecolor{rdBuF}{HTML}{F7F6F6}
\definecolor{rdBuG}{HTML}{FDDBC7}
\definecolor{rdBuH}{HTML}{F4A582}
\definecolor{rdBuI}{HTML}{D6604D}
\definecolor{rdBuJ}{HTML}{B2182B}
\definecolor{rdBuK}{HTML}{67001F}

\pgfdeclarehorizontalshading{stressErrorRdBu}{100bp}{
    color(0bp)=(rdBuA);
    color(10bp)=(rdBuB);
    color(20bp)=(rdBuC);
    color(30bp)=(rdBuD);
    color(40bp)=(rdBuE);
    color(50bp)=(rdBuF);
    color(60bp)=(rdBuG);
    color(70bp)=(rdBuH);
    color(80bp)=(rdBuI);
    color(90bp)=(rdBuJ);
    color(100bp)=(rdBuK)
}


\newcommand{\legendDirichlet}{%
  \tikz[baseline=-0.45ex]
  \draw[bcDirichlet,line width=1.7pt] (0,0.08) -- (0.45,0.08);
}

\newcommand{\legendNeumann}{%
  \tikz[baseline=-0.45ex]
  \draw[bcNeumann,line width=1.7pt] (0,0.08) -- (0.45,0.08);
}

\newcommand{\legendContact}{%
  \tikz[baseline=-0.45ex]
  \draw[bcContact,line width=1.7pt] (0,0.08) -- (0.45,0.08);
}


\newcommand{\stressErrorColorbar}{%
  \begin{tikzpicture}

    \node[anchor=south,font=\small] at (3.5,0.34)
      {$\Delta\sigma_{nn}$};

    \shade[
      shading=stressErrorRdBu,
      draw=black,
      line width=0.25pt
    ]
      (0,0) rectangle (7.0,0.20);

    \node[anchor=north,font=\scriptsize] at (0,-0.03)
      {$-0.149213$};

    \node[anchor=north,font=\scriptsize] at (3.5,-0.03)
      {$0$};

    \node[anchor=north,font=\scriptsize] at (7.0,-0.03)
      {$0.149213$};

  \end{tikzpicture}%
}

\begin{figure*}[htb!]

  \captionsetup[subfigure]{
    font=small,
    justification=centering,
    singlelinecheck=true,
    skip=3pt
  }

  \centering

  \begin{minipage}[htb!]{0.43\textwidth}
    \centering
    {\small\bfseries SBM}
  \end{minipage}
  \hfill
  \begin{minipage}[htb!]{0.45\textwidth}
    \centering
    {\small\bfseries Gap--SBM}
  \end{minipage}

  \vspace{0.2em}

  \begin{subfigure}[t]{0.45\textwidth}
    \centering
    \includegraphics[
      width=\linewidth,
      height=0.205\textheight,
      keepaspectratio
    ]{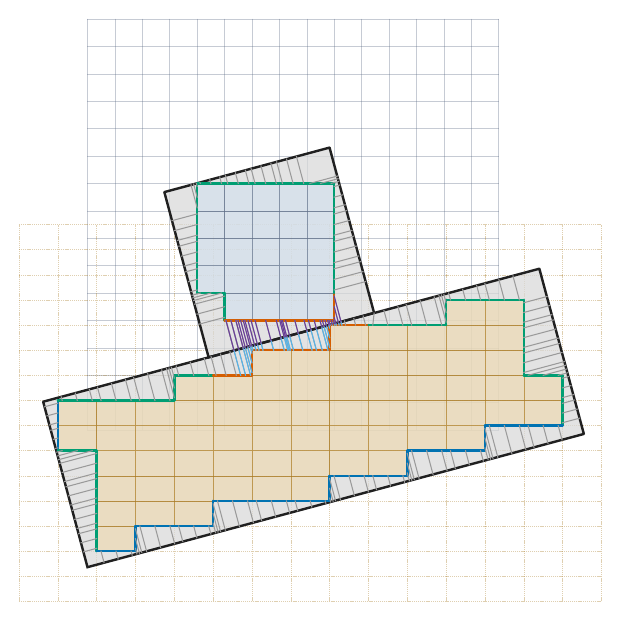}
    \caption{Surrogate-to-true boundary mapping.}
    \label{fig:rotated_patch_sbm_mapping}
  \end{subfigure}
  \hfill
  \begin{subfigure}[t]{0.45\textwidth}
    \centering
    \includegraphics[
      width=\linewidth,
      height=0.205\textheight,
      keepaspectratio
    ]{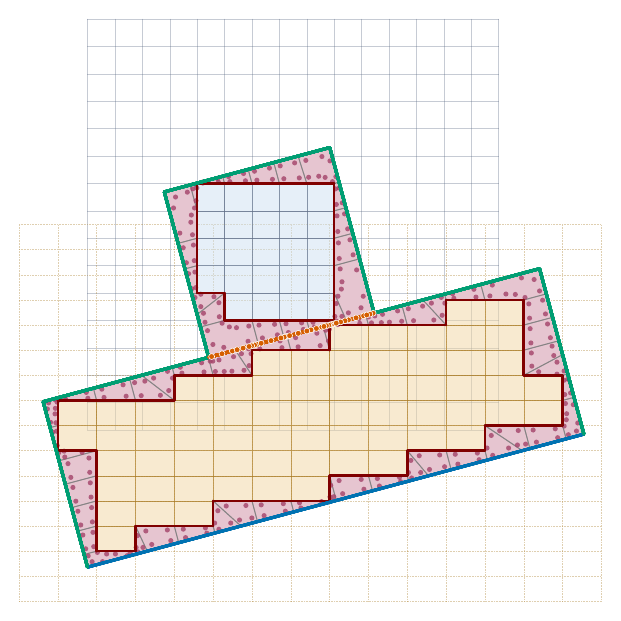}
    \caption{Reconstructed physical geometry.}
    \label{fig:rotated_patch_gap_geometry}
  \end{subfigure}

  \vspace{0.36em}

  \begin{subfigure}[t]{0.45\textwidth}
    \centering
    \includegraphics[
      width=\linewidth,
      height=0.205\textheight,
      keepaspectratio
    ]{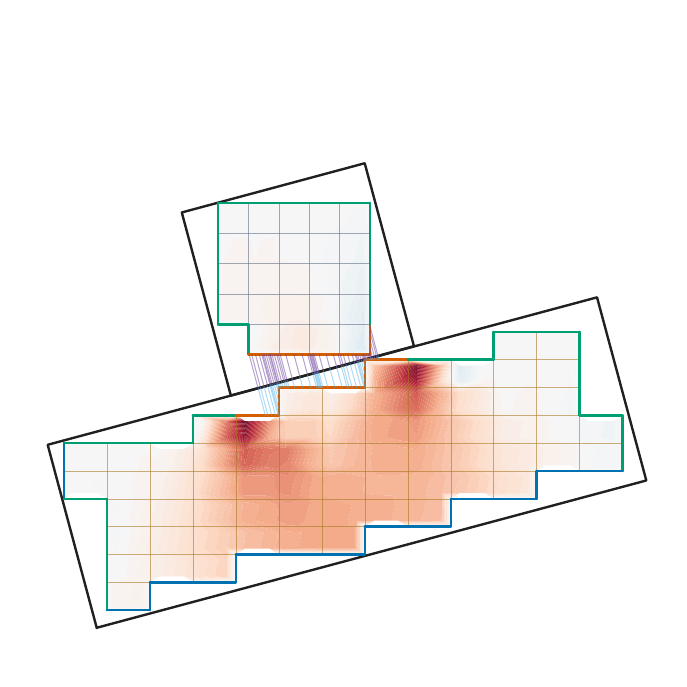}
    \caption{Normal-stress error.}
    \label{fig:rotated_patch_sbm_error}
  \end{subfigure}
  \hfill
  \begin{subfigure}[t]{0.45\textwidth}
    \centering
    \includegraphics[
      width=\linewidth,
      height=0.205\textheight,
      keepaspectratio
    ]{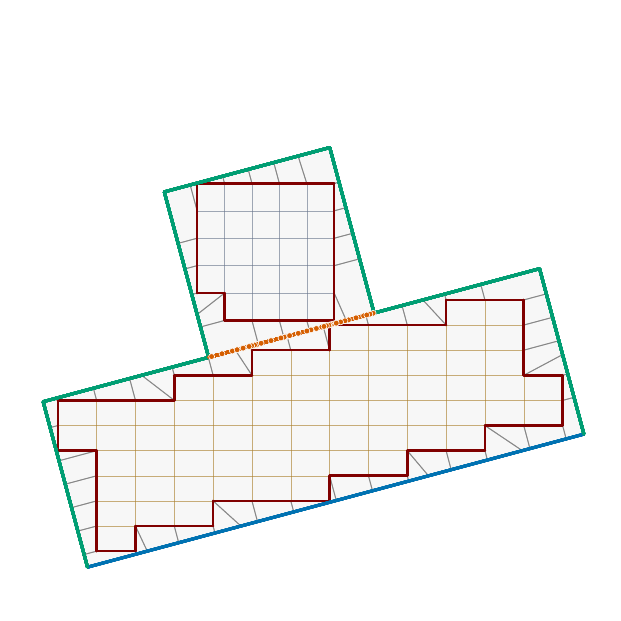}
    \caption{Normal-stress error.}
    \label{fig:rotated_patch_gap_error}
  \end{subfigure}

  \vspace{0.3em}

  \stressErrorColorbar

  \vspace{0.1em}

  \caption{
    Fully immersed rotated contact patch test.
    Left: SBM geometrical treatment and corresponding normal-stress error.
    The surrogate-to-true closest-point mapping does not cover the complete
    physical contact interface in the vicinity of the contact corners,
    resulting in incomplete traction transfer and localized errors.
    Right: Gap--SBM reconstruction and corresponding normal-stress error.
    Panels~\subref{fig:rotated_patch_sbm_error} and
    \subref{fig:rotated_patch_gap_error} use the same color scale.
    Boundary-condition portions are identified as Dirichlet (blue),
    Neumann (green), and contact (orange).
  }
  \label{fig:rotated_patch_comparison}

\end{figure*}

The effect of this incomplete geometrical coverage is visible in
Fig.~\ref{fig:rotated_patch_sbm_error}. The largest normal-stress errors are
localized near the contact corners, where the missing portions of the
surrogate-to-true mapping affect the transfer of the contact traction. The
loss of patch-test exactness is thus not caused by the mortar contact
formulation itself, which passes the previous test, but by the geometrical
representation of the non-smooth immersed boundary and its
boundary-condition transitions.

\begin{figure*}[htb!]
    \centering

    \begin{subfigure}[t]{0.485\textwidth}
        \centering
        \includegraphics[
            width=\linewidth
        ]{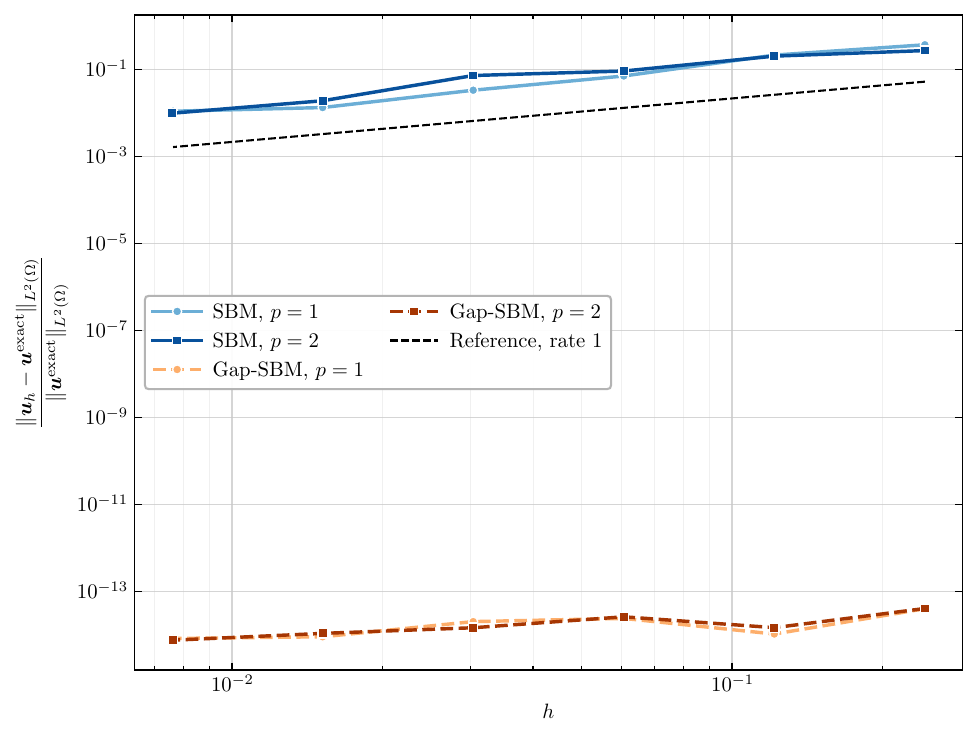}
        \caption{
            Relative $L^2$ displacement error.
        }
        \label{fig:rotated_patch_displacement_convergence}
    \end{subfigure}
    \hfill
    \begin{subfigure}[t]{0.485\textwidth}
        \centering
        \includegraphics[
            width=\linewidth
        ]{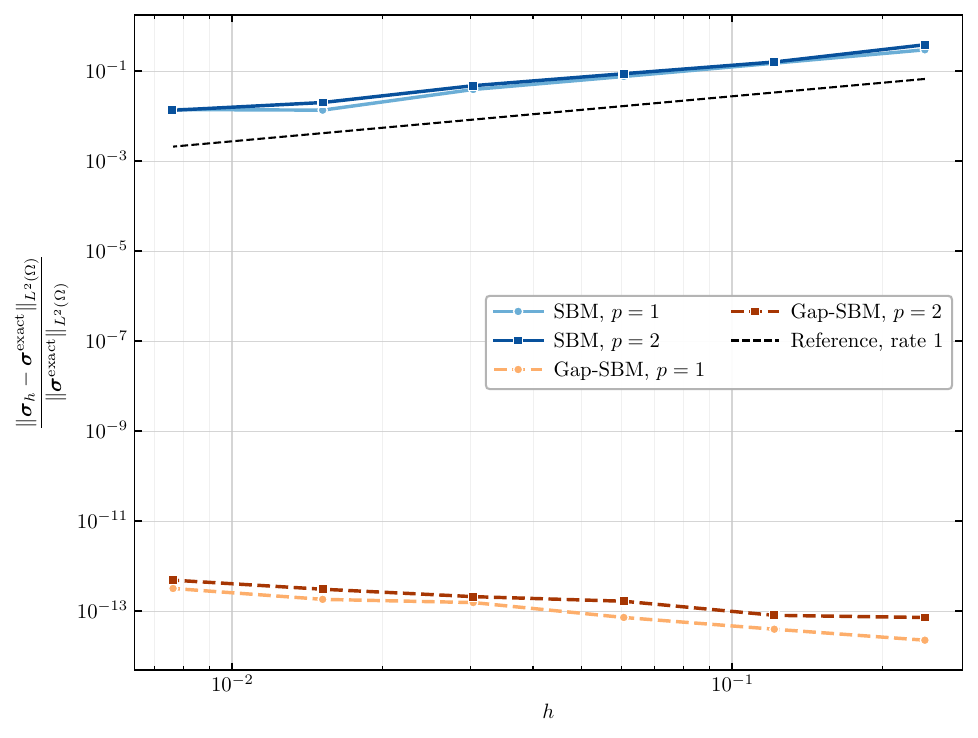}
        \caption{
            Relative $L^2$ stress error.
        }
        \label{fig:rotated_patch_stress_convergence}
    \end{subfigure}

    \caption{
        Convergence of the fully immersed rotated contact patch test. The dashed black line indicates first-order convergence.
    }
    \label{fig:rotated_patch_convergence}
\end{figure*}

The Gap--SBM avoids this limitation by reconstructing the region between the
surrogate and physical boundaries. As shown in
Fig.~\ref{fig:rotated_patch_gap_geometry}, the resulting integration support
extends up to the complete physical boundary, including the contact
interface and its endpoints. The uniform stress state is consequently
recovered up to machine precision,
Fig.~\ref{fig:rotated_patch_gap_error}, with
\begin{equation}
    \max_{\Omega}
    \left|
        \Delta\sigma_{nn}
    \right|
    \simeq
    1.53\times10^{-13}.
\end{equation}
The SBM and Gap--SBM stress-error fields are represented using the same
color scale in Fig.~\ref{fig:rotated_patch_comparison}, making the difference
in patch-test accuracy directly visible.
The convergence results in
Fig.~\ref{fig:rotated_patch_convergence} further support this geometrical
interpretation. Both the relative displacement error,
Fig.~\ref{fig:rotated_patch_displacement_convergence}, and the relative
stress error,
Fig.~\ref{fig:rotated_patch_stress_convergence}, exhibit approximately
first-order convergence for the SBM. The observed rate is essentially
independent of the spline degree, indicating that increasing the approximation
order does not remove the dominant error associated with the incomplete
coverage of the physical interface.

As the background discretization is refined, the uncovered portion of the
physical boundary progressively decreases and the SBM solution approaches
the analytical state. The Gap--SBM results, in contrast, remain at
approximately machine precision for all investigated mesh sizes and spline
degrees, since the complete physical interface is explicitly reconstructed
and integrated.


\begin{figure}[t]
    \centering

    \begin{subfigure}[c]{0.48\textwidth}
        \centering
        \includegraphics[width=\linewidth]{
            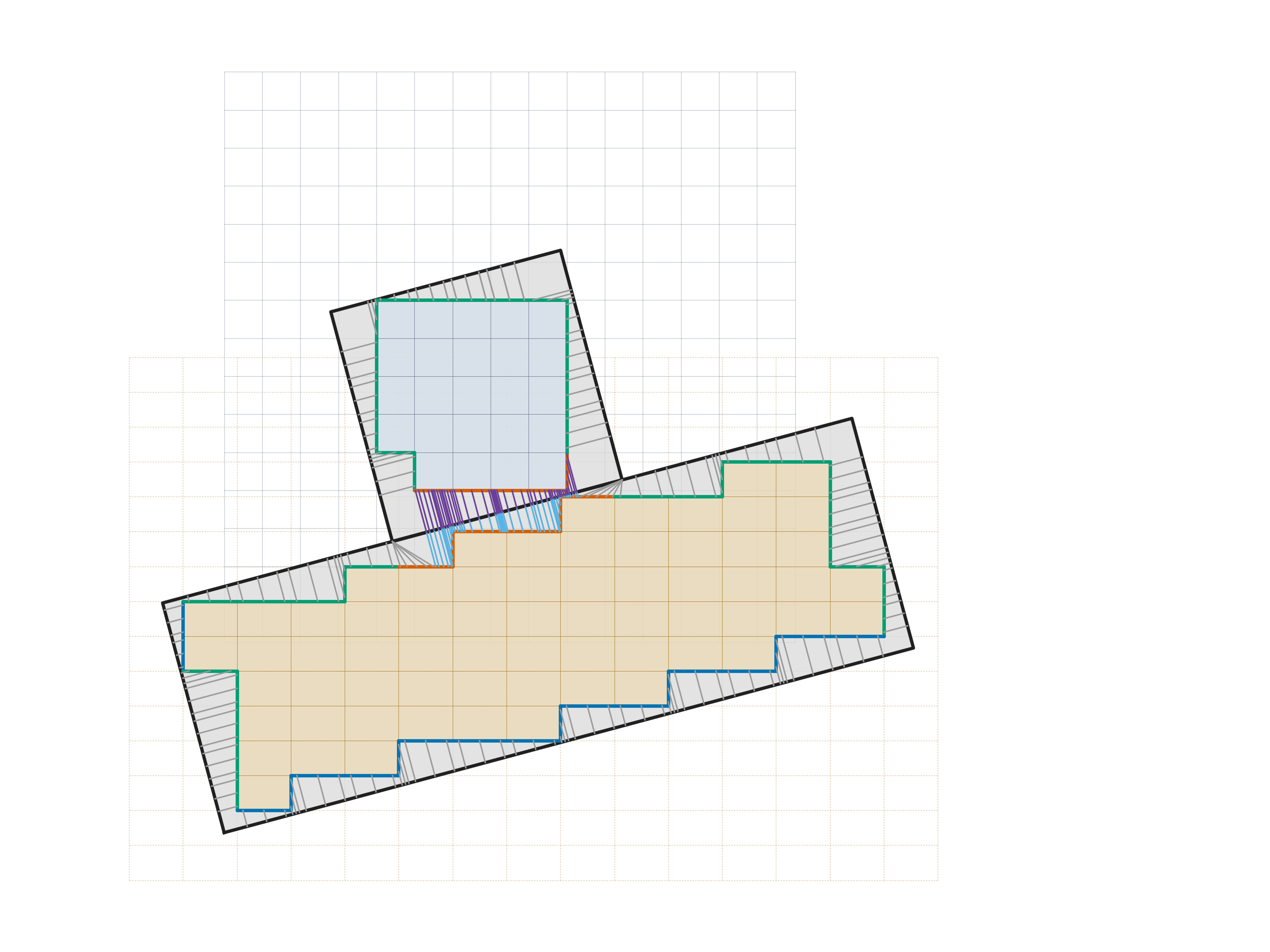
        }
        \caption{Alternative boundary projection.}
        \label{fig:rotated_patch_alternative_mapping_geometry}
    \end{subfigure}
    \hfill
    \begin{subfigure}[c]{0.48\textwidth}
        \centering
        \includegraphics[width=\linewidth]{
            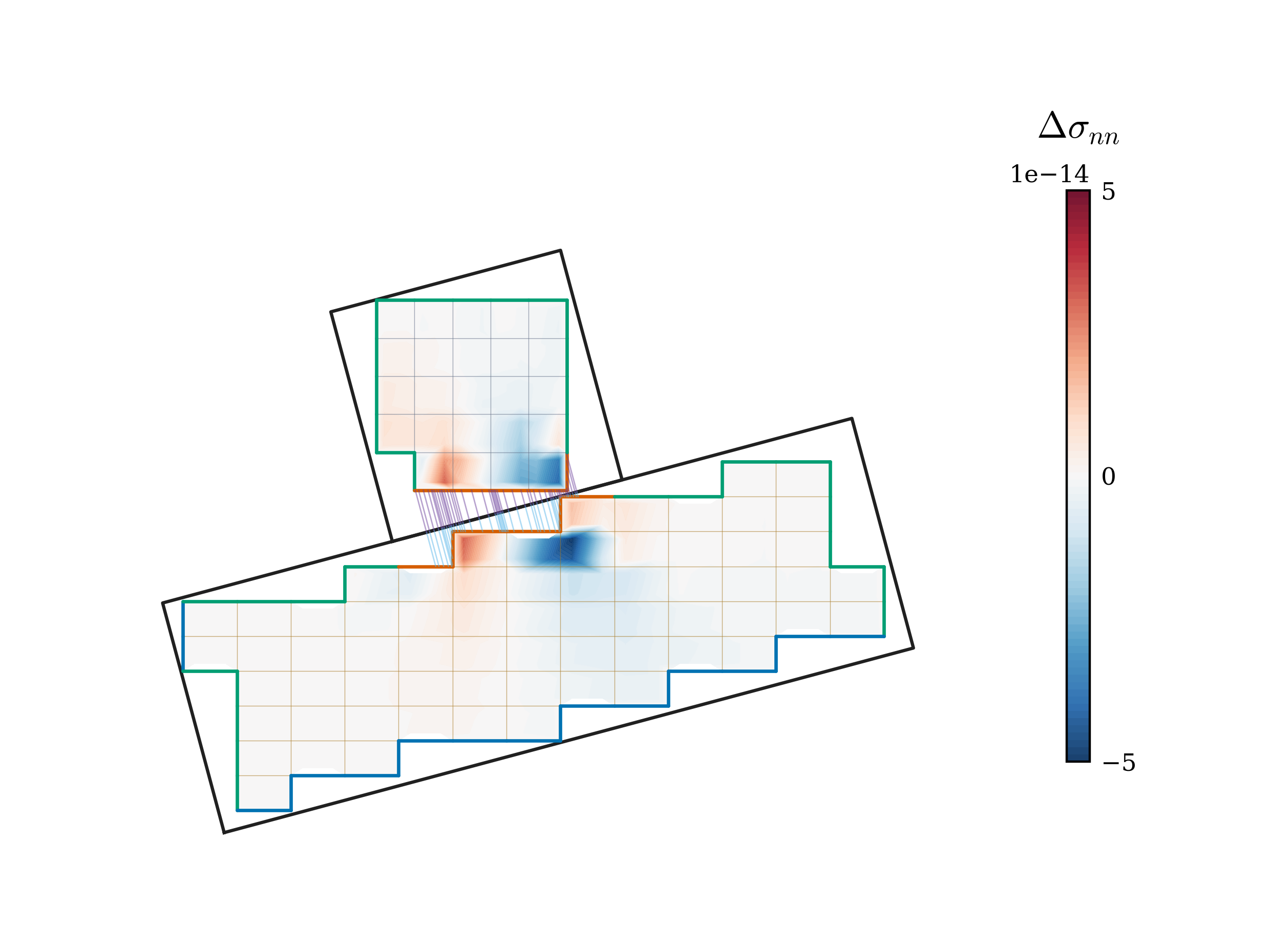
        }
        \caption{Normal-stress deviation.}
        \label{fig:rotated_patch_alternative_mapping_error}
    \end{subfigure}

    \caption{
        Alternative SBM boundary projection for the rotated contact patch test.
    (a) Modified surrogate-to-physical mapping.
    (b) Normal-stress deviation
    $\Delta\sigma_{nn}=\sigma_{nn,h}-\sigma_{nn}^{\mathrm{ex}}$.
    }
    \label{fig:rotated_patch_alternative_mapping}
\end{figure}

\begin{rem}
The loss of patch-test exactness observed with the standard
closest-point projection is associated with the adopted
surrogate-to-physical boundary mapping, rather than with an
intrinsic inconsistency of the SBM contact formulation.
Near the contact corners, some surrogate quadrature points
project onto the potential contact boundary without a valid
contact association from the opposing body. These unmatched
regions are consequently treated as traction-free, although
contact tractions should be transmitted there.

An alternative strategy consists in redirecting these
quadrature points toward the adjacent physical Neumann
boundary. As shown in
Fig.~\ref{fig:rotated_patch_alternative_mapping},
this modified projection recovers the analytical solution
up to numerical precision, with a maximum normal-stress
deviation of order $10^{-14}$.

However, this result relies on the particular nature of
the patch test, for which the exact stress tensor is uniform.
Consequently, the stress reconstructed through the adjacent
Neumann boundary coincides with that obtained from the
contact side, despite the different boundary tractions.
The modified projection therefore restores patch-test
exactness in this specific configuration, but does not
provide a general solution to the mapping ambiguity near
contact corners. In contrast, the Gap--SBM addresses this
geometrical issue by reconstructing the complete physical
contact interface.
\end{rem}

\subsection{Hertzian cylinder--cylinder contact}
\label{subsec:hertz_contact}

The accuracy of the immersed contact formulations is next assessed through
the classical Hertzian cylinder--cylinder contact problem.
This benchmark is used to compare the SBM and Gap--SBM contact responses under
uniform mesh refinement, while the effect of localized refinement is examined
separately in Sec.~\ref{subsec:hertz_local_refinement}.

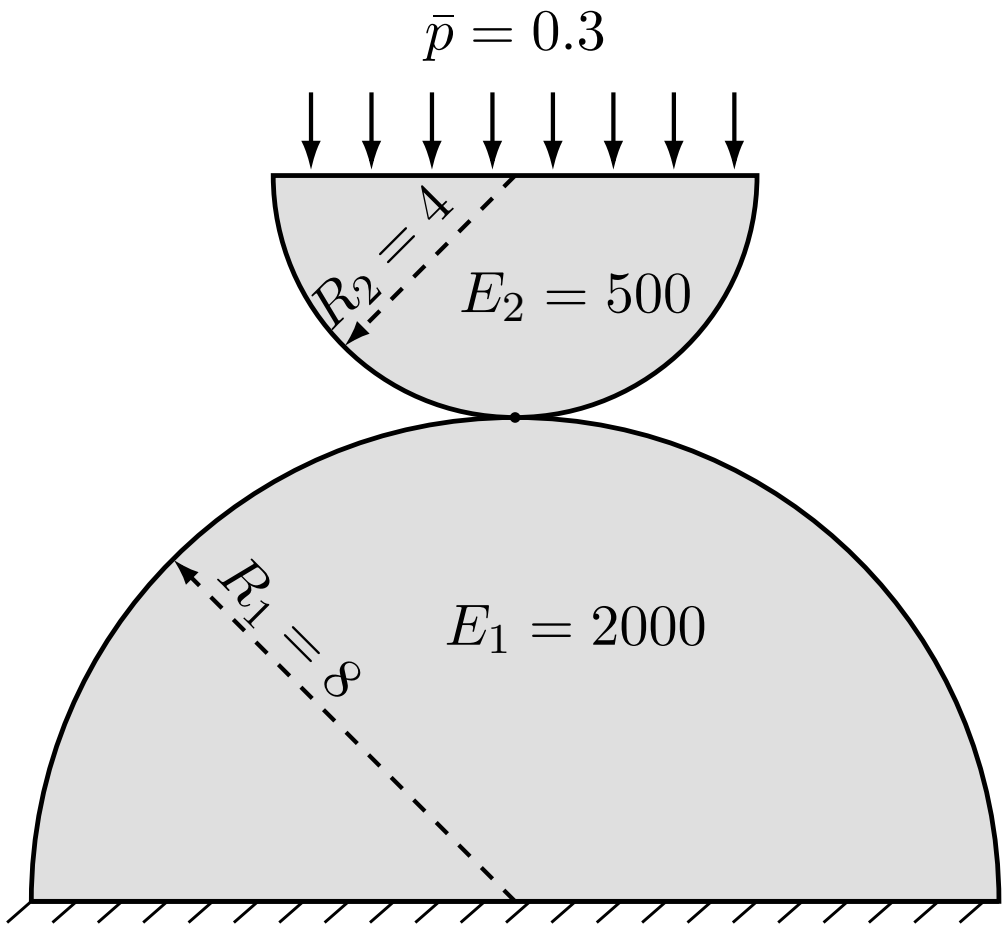
\begin{figure}[htb!]
    \centering
    \begin{tikzpicture}[
        x=1cm,
        y=1cm,
        body/.style={
            draw=black,
            fill=gray!25,
            line width=0.9pt
        },
        traction/.style={
            -{Latex[length=2mm,width=1.3mm]},
            line width=0.8pt
        },
        radiusarrow/.style={
            dashed,
            -{Latex[length=1.8mm,width=1.2mm]},
            line width=0.8pt
        },
        supportline/.style={
            line width=0.9pt
        }
    ]

    \def\Rone{3.2}
    \def\Rtwo{1.6}

    \coordinate (C1) at (0,0);
    \coordinate (C2) at (0,{ \Rone+\Rtwo });

    \path[body]
        (-\Rone,0) -- (\Rone,0)
        arc[start angle=0,end angle=180,radius=\Rone]
        -- cycle;

    \path[body]
        (-\Rtwo,{ \Rone+\Rtwo }) -- (\Rtwo,{ \Rone+\Rtwo })
        arc[start angle=0,end angle=-180,radius=\Rtwo]
        -- cycle;

    \foreach \x in {-1.35,-0.95,-0.55,-0.15,0.25,0.65,1.05,1.45} {
        \draw[traction]
        (\x,{ \Rone+\Rtwo+0.55 })
        --
        (\x,{ \Rone+\Rtwo+0.03 });
    }
    \node at (0,{ \Rone+\Rtwo+0.92 }) {$\bar p = 0.3$};

    \draw[supportline] (-\Rone,0) -- (\Rone,0);
    \foreach \x in {-3.2,-2.9,...,3.2} {
        \draw[line width=0.55pt] (\x,0) -- ++(-0.16,-0.14);
    }

    \node at (0.4,0.2+\Rone/2) {$E_1 = 2000$};
    \node at (0.4,{ \Rone+0.8 }) {$E_2 = 500$};

    \draw[radiusarrow] (C1) -- ++(135:\Rone);
    \node[rotate=-45] at (-1.5,1.8) {$R_1 = 8$};

    \draw[radiusarrow] (C2) -- ++(225:\Rtwo);
    \node[rotate=45] at (-0.88,{ \Rone+1.05 }) {$R_2 = 4$};

    \fill (0,\Rone) circle[radius=1pt];

    \end{tikzpicture}

    \caption{
        Hertzian cylinder--cylinder contact problem.
        The lower body is fixed along its flat boundary, while a uniform
        compressive load $\bar p$ is applied to the upper body.
    }
    \label{fig:hertz_cylinder_cylinder_full}
\end{figure}

The configuration is illustrated in
Fig.~\ref{fig:hertz_cylinder_cylinder_full}.
All quantities considered in this benchmark are dimensionless.
The two deformable elastic cylinders have radii
$R_1=8$ and $R_2=4$, Young's moduli
$E_1=2e3$ and $E_2=5e2$, and Poisson's ratios
$\nu_1=\nu_2=0.29$. The Nitsche stabilization parameter is defined as
$\gamma_N=\gamma_0 p^2/h_C$, with
$\gamma_0=E_m=E_1=2000$, where $E_m$ denotes the Young's modulus
of the master body.
The lower body is fixed along its flat boundary, whereas a uniform
compressive load of magnitude $\bar p=0.3$ is applied along the flat boundary
of the upper body.
Frictionless contact and plane-strain conditions are assumed.

Although the problem is symmetric with respect to the vertical axis, the
complete two-body configuration is considered without imposing symmetry
conditions.
Following the mortar convention adopted in this work, the upper body is
selected as the slave body and therefore acts as the integration side of the
one-pass contact formulation, while the master body provides the master
contact surface.
The same mortar segmentation, Nitsche enforcement, material parameters, and
background discretizations are employed for the SBM and Gap--SBM
formulations.


For two cylinders in frictionless line contact, the classical Hertz solution
provides an analytical reference for the local contact-pressure distribution
\cite{johnson1985contact}.
Introducing the equivalent radius and elastic modulus as
\begin{equation}
    \frac{1}{R^\ast}
    =
    \frac{1}{R_1}
    +
    \frac{1}{R_2},
    \qquad
    \frac{1}{E^\ast}
    =
    \frac{1-\nu_1^2}{E_1}
    +
    \frac{1-\nu_2^2}{E_2},
    \label{eq:hertz_equivalent_parameters}
\end{equation}
the Hertzian contact half-width is
\begin{equation}
    b_{\mathrm H}
    =
    \left(
        \frac{4 P R^\ast}{\pi E^\ast}
    \right)^{1/2},
    \label{eq:hertz_contact_half_width}
\end{equation}
where $P$ denotes the total normal force per unit out-of-plane thickness.
For the present configuration,
\begin{equation}
    P = 2R_2\,\bar p.
\end{equation}

The analytical contact pressure is
\begin{equation}
    p_{\mathrm H}(x)
    =
    \begin{cases}
        p_{\max,\mathrm H}
        \displaystyle
        \sqrt{
            1-\left(\frac{x}{b_{\mathrm H}}\right)^2
        },
        & |x|\leq b_{\mathrm H},
        \\[2mm]
        0,
        & |x|>b_{\mathrm H},
    \end{cases}
    \label{eq:hertz_pressure_distribution}
\end{equation}
where $x$ is the tangential coordinate measured from the center of the
contact region and
\begin{equation}
    p_{\max,\mathrm H}
    =
    \frac{2P}{\pi b_{\mathrm H}}
    =
    \left(
        \frac{PE^\ast}{\pi R^\ast}
    \right)^{1/2}
    \label{eq:hertz_max_pressure}
\end{equation}
is the maximum Hertz pressure.

For the present parameters,
$R^\ast=8/3$, $E^\ast\simeq436.73$, and the applied normal load per unit
out-of-plane thickness is $P=2.4$.
The numerical normal stress is reconstructed along the physical candidate
contact boundary $\Gamma_C$ before performing the quantitative comparison
with the Hertzian solution. The reconstruction procedure differs slightly
between the two immersed formulations.

For the Gap--SBM formulation, $\sigma_{nn,h}$ is directly evaluated at the
quadrature points of the reconstructed physical contact boundary. These
values are interpolated along the interface for the representation of the
pressure profiles, whereas the boundary integrals used in the error
evaluation are computed directly from the quadrature-point values using the
corresponding Gaussian weights.

For the standard SBM formulation, the physical candidate contact boundary is
subdivided into segments of length $b_{\mathrm H}/100$, on which quadrature
points are introduced. At each physical quadrature point,
$\sigma_{nn,h}$ is obtained by extending the stress from the nearest
quadrature point on the corresponding surrogate contact boundary. The
resulting values are therefore defined directly on the same physical
candidate boundary $\Gamma_C$ used for the analytical Hertz solution, and
the corresponding Gaussian quadrature weights are employed in the boundary
integrals.

For the convergence study, the Hertzian normal stress and the corresponding
relative $L^2$ error are defined as
\begin{equation}
    \sigma_{nn}^{\mathrm H}(x)
    =
    -p^{\mathrm H}(x),
    \qquad
    e_{\sigma_{nn}}
    =
    \frac{
        \left\|
            \sigma_{nn,h}-\sigma_{nn}^{\mathrm H}
        \right\|_{L^2(\Gamma_C)}
    }{
        \left\|
            \sigma_{nn}^{\mathrm H}
        \right\|_{L^2(\Gamma_C)}
    },
    \label{eq:hertz_normal_stress_error_cylinders}
\end{equation}
where $p^{\mathrm H}$ is extended by zero outside
$[-b_{\mathrm H},b_{\mathrm H}]$.

The use of $\sigma_{nn,h}$ rather than the projected Nitsche contact
traction is deliberate. The normal stress is evaluated over the complete
candidate boundary $\Gamma_C$, so that the measure includes both the
traction error within the active contact region and any residual normal
stress on the analytically traction-free inactive portion. In contrast,
the projected Nitsche traction vanishes by construction in the inactive
state through the negative-part operator. Hence,
$e_{\sigma_{nn}}$ provides a more stringent convergence indicator over the
whole candidate contact boundary. Within the active region,
$-\sigma_{nn,h}$ is interpreted as the stress-derived numerical contact
pressure.

The Hertzian pressure is non-smooth at the boundaries of the active
contact region, where it exhibits the characteristic square-root
decay. This limits the benefit of increasing the approximation order
and makes the observed convergence rates sensitive to the contact
formulation, error measure, integration domain, stabilization, and
choice of reference solution.
For example, Antolin et al.~\cite{antolin2019apriori} evaluate the
$L^2$ error of the contact Lagrange multiplier over the prescribed
potential contact boundary. For a three-dimensional Hertz problem discretized with quadratic NURBS
for the displacement and piecewise-constant B-splines for the contact
multiplier ($N^2/S^0$), Antolin et al.~\cite{antolin2019apriori}
report rates of approximately $0.65$ and $0.81$ when the multiplier
is compared with the analytical Hertz pressure and with a refined
numerical solution, respectively. At a higher load, the corresponding
rates increase to approximately $0.94$ and $1.03$. This difference illustrates the
sensitivity of the measured rate to both the loading regime and the
adopted reference solution.

Agrawal~\cite{agrawal2025varyingorder} instead considers the $L^2$
error of the normalized contact-pressure distribution with respect to
a highly refined numerical NURBS solution, obtaining a rate slightly
below $O(h^{3/2})$ for quadratic NURBS discretizations.
Nitsche-based studies
\cite{chouly2013nitsche,chouly2015symmetric} further show that
contact-related convergence rates may depend strongly on the
formulation and stabilization parameters. However, the quantities considered in those studies are residual measures
of the Nitsche contact condition rather than the direct $L^2$ normal-stress measure adopted here, and are therefore not directly comparable.

Accordingly, the convergence slopes reported below are interpreted
as observed numerical rates for the present formulation and error
measure, rather than as prescribed theoretical convergence orders.

\begin{figure*}[t]

    \captionsetup[subfigure]{
        font=small,
        justification=centering,
        singlelinecheck=true,
        skip=3pt
    }

    \centering

    \begin{subfigure}[t]{0.47\textwidth}
        \centering
        \includegraphics[
            width=\linewidth
        ]{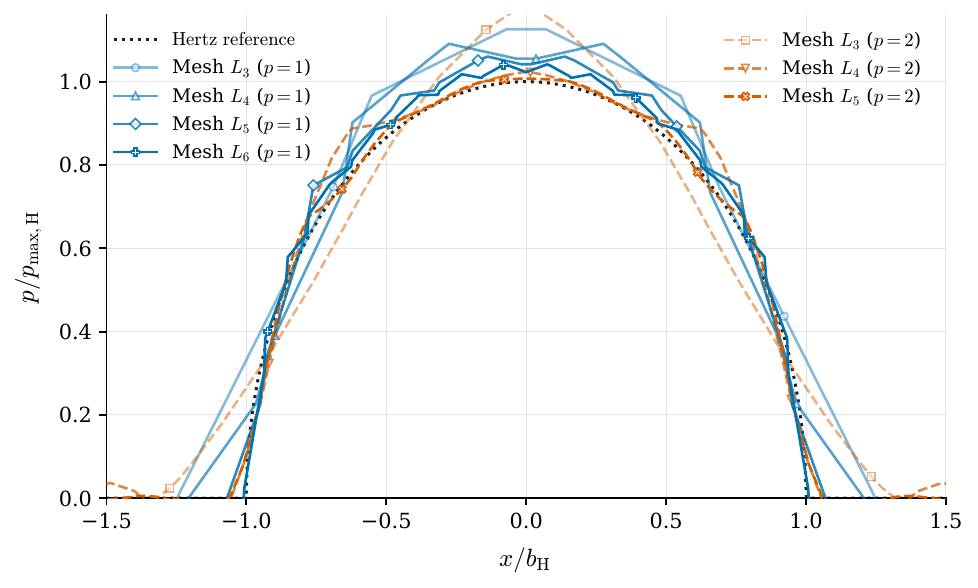}
        \caption{SBM.}
        \label{fig:hertz_profiles_sbm}
    \end{subfigure}
    \hfill
    \begin{subfigure}[t]{0.47\textwidth}
        \centering
        \includegraphics[
            width=\linewidth
        ]{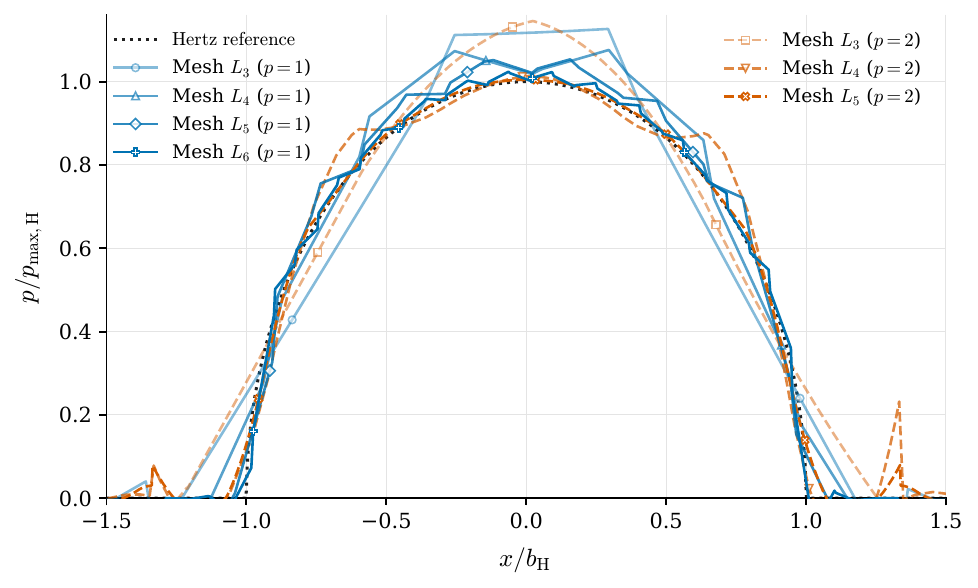}
        \caption{Gap--SBM.}
        \label{fig:hertz_profiles_gap_sbm}
    \end{subfigure}

    \vspace{0.6em}

    \begin{subfigure}[t]{0.56\textwidth}
        \centering
        \includegraphics[
            width=\linewidth
        ]{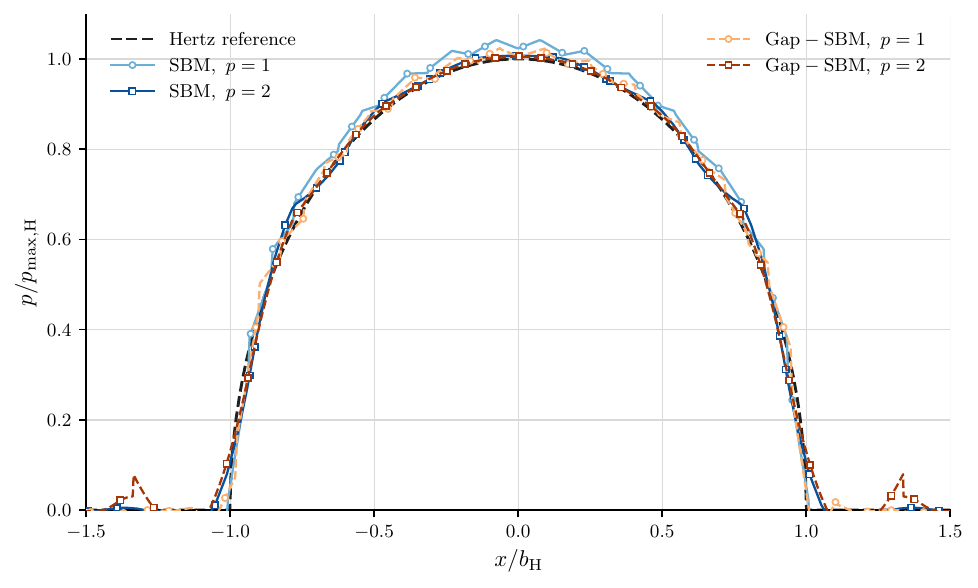}
        \caption{Finest available solutions.}
        \label{fig:hertz_profiles_best}
    \end{subfigure}

    \caption{
        Normalized stress-derived contact-pressure distributions for the Hertzian
        cylinder--cylinder problem.
        Panels~\subref{fig:hertz_profiles_sbm} and
        \subref{fig:hertz_profiles_gap_sbm} show the evolution of the
        numerical pressure profiles under uniform refinement for the SBM and
        Gap--SBM formulations, respectively, using linear ($p=1$) and
        quadratic ($p=2$) spline discretizations.
        Panel~\subref{fig:hertz_profiles_best} compares the finest available
        solution for each polynomial degree directly with the analytical
        Hertz profile.
    }
    \label{fig:hertz_pressure_profiles}

\end{figure*}

In addition to $e_{\sigma_{nn}}$, the relative error in the maximum
stress-derived contact pressure, the relative error in the contact
half-width, and the maximum penetration are defined as
\begin{equation}
    e_{p_{\max}}
    =
    \frac{
        \left|
            p_{\max,h}-p_{\max,\mathrm H}
        \right|
    }{
        p_{\max,\mathrm H}
    },
    \qquad
    e_b
    =
    \frac{
        \left|
            b_h-b_{\mathrm H}
        \right|
    }{
        b_{\mathrm H}
    },
    \label{eq:hertz_scalar_errors}
\end{equation}
and
\begin{equation}
    \delta_{\max}
    =
    \max_{\Gamma_C}
    \max(0,-g_{N,h}),
    \label{eq:hertz_max_penetration}
\end{equation}
respectively. 
The numerical contact half-width $b_h$ is extracted from the stress-derived pressure profile rather than from the discrete contact-segment endpoints. Let $q$ denote the local tangential coordinate along the candidate contact boundary and let $p_h(q)=-\sigma_{nn,h}(q)$, with positive values corresponding to compression. The principal numerical contact patch is defined as the connected compressive lobe containing the maximum pressure. Its left and right boundaries, $q_{L,h}$ and $q_{R,h}$, are obtained by linear interpolation of the zero crossings of the unclipped discrete profile between the last compressive point and the adjacent non-compressive point on each side. The numerical contact center and half-width are then $q_{c,h}=\frac{q_{L,h}+q_{R,h}}{2}, \qquad b_h=\frac{q_{R,h}-q_{L,h}}{2}$. Defining the contact patch from the principal compressive lobe prevents small isolated oscillations outside the main contact region from affecting the reported contact width.
Uniform refinement is organized into six mesh levels, denoted ($L_1$)–($L_6$), with reported normalized local mesh sizes
$h_{\mathrm{loc}}/b_{\mathrm H}
=
2.49$, $1.24$, $0.622$, $0.311$, $0.156$, and $0.0778$.
Each refinement level is obtained by halving the local mesh size.
For each fixed polynomial degree, the same mesh levels are employed for the SBM and Gap–SBM formulations. The linear discretizations ($p=1$) use all six levels, whereas the quadratic discretizations ($p=2$) use $L_1$–$L_5$ and are therefore not computed at the finest level ($L_6$). In Figs. \ref{fig:hertz_profiles_sbm} and
\ref{fig:hertz_profiles_gap_sbm}, pressure profiles are shown for $L_3$–$L_6$ for $p=1$ and for $L_3$–$L_5$ for $p=2$.


Figure~15 shows that both immersed formulations
progressively recover the Hertzian pressure distribution
under uniform refinement, with comparable overall behavior.
The largest discrepancies remain concentrated near the
contact edges.

\begin{rem}
The benefit of increasing the spline degree is strongly
influenced by the local regularity of the contact solution.
As shown in Fig.~15 and Table~1, quadratic discretizations
provide a significantly improved representation of the
smooth interior pressure distribution, reducing the
relative error in the maximum contact pressure by nearly
one order of magnitude.

However, the Hertzian pressure exhibits a square-root
behavior at the contact edges, where its derivative becomes
singular. Consequently, small oscillatory overshoots
remain near the active-contact boundary, the predicted
contact half-width shows a more limited improvement,
and the reduction in the global $L^2(\Gamma_C)$
normal-stress error is less pronounced.
Thus, higher-order approximation improves the smooth
portion of the contact response without eliminating
the effects of its reduced regularity.
\end{rem}


\begin{table*}[htb!]
    \centering
    \caption{
        Quantitative comparison of the SBM and Gap--SBM contact formulations
        at the finest common local mesh resolution considered for both polynomial degrees.
        The relative pressure error is evaluated over the fixed candidate
        contact boundary $\Gamma_C$.
    }
    \label{tab:hertz_uniform_finest}

    \begin{tabular}{
        l
        c
        c
        r
        c
        c
        c
        c
    }
        \toprule
        Method
        &
        $p$
        &
        $h_{\mathrm{loc}}/b_{\mathrm H}$
        &
        DOFs
        &
        $e_{\sigma_{nn}}$
        &
        $e_{p_{\max}}$
        &
        $e_b$
        &
        $\delta_{\max}/b_{\mathrm H}$
        \\
        \midrule

        SBM
        & 1
        & $1.556\times10^{-1}$
        & 446456
        & $8.680\times10^{-2}$
        & $6.021\times10^{-2}$
        & $6.946\times10^{-2}$
        & $1.269\times10^{-4}$
        \\

        SBM
        & 2
        & $1.556\times10^{-1}$
        & 449472
        & $3.719\times10^{-2}$
        & $7.017\times10^{-3}$
        & $6.367\times10^{-2}$
        & $2.232\times10^{-5}$
        \\

        \addlinespace[2pt]

        Gap--SBM
        & 1
        & $1.556\times10^{-1}$
        & 443444
        & $7.699\times10^{-2}$
        & $5.346\times10^{-2}$
        & $6.323\times10^{-2}$
        & $1.443\times10^{-4}$
        \\

        Gap--SBM
        & 2
        & $1.556\times10^{-1}$
        & 446456
        & $3.802\times10^{-2}$
        & $5.590\times10^{-3}$
        & $7.322\times10^{-2}$
        & $2.819\times10^{-5}$
        \\

        \bottomrule
    \end{tabular}
\end{table*}

The equal-mesh comparison of Table~\ref{tab:hertz_uniform_finest} should be
distinguished from the finest-solution comparison shown in
Fig.~\ref{fig:hertz_profiles_best}.
Since linear discretizations are computationally less expensive, the
$p=1$ refinement sequence is continued to finer mesh sizes than the
quadratic one.
Panel~\subref{fig:hertz_profiles_best} therefore compares the finest
available solution for each polynomial degree rather than solutions obtained
at the same mesh size.
The resulting profiles show that further $h$-refinement allows the linear
discretization to recover a pressure distribution comparable to that obtained
with the higher-order approximation, although at the cost of a finer spatial
resolution.


\begin{figure*}[t]

    \captionsetup[subfigure]{
        font=small,
        justification=centering,
        singlelinecheck=true,
        skip=3pt
    }

    \centering

    \begin{subfigure}[t]{0.47\textwidth}
        \centering
        \includegraphics[
            width=\linewidth
        ]{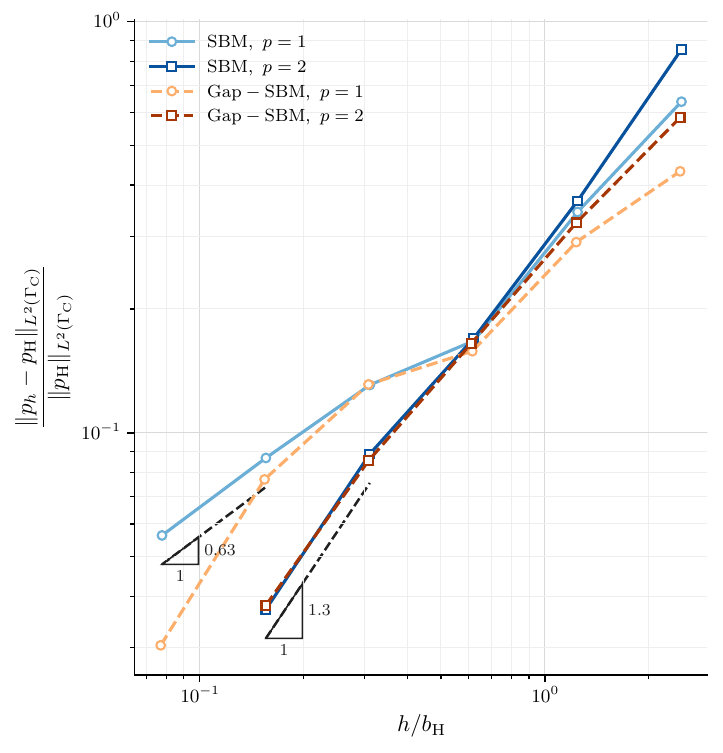}
        \caption{Relative $L^2$ normal-stress error.}
        \label{fig:hertz_pressure_convergence}
    \end{subfigure}
    \hfill
    \begin{subfigure}[t]{0.47\textwidth}
        \centering
        \includegraphics[
            width=\linewidth
        ]{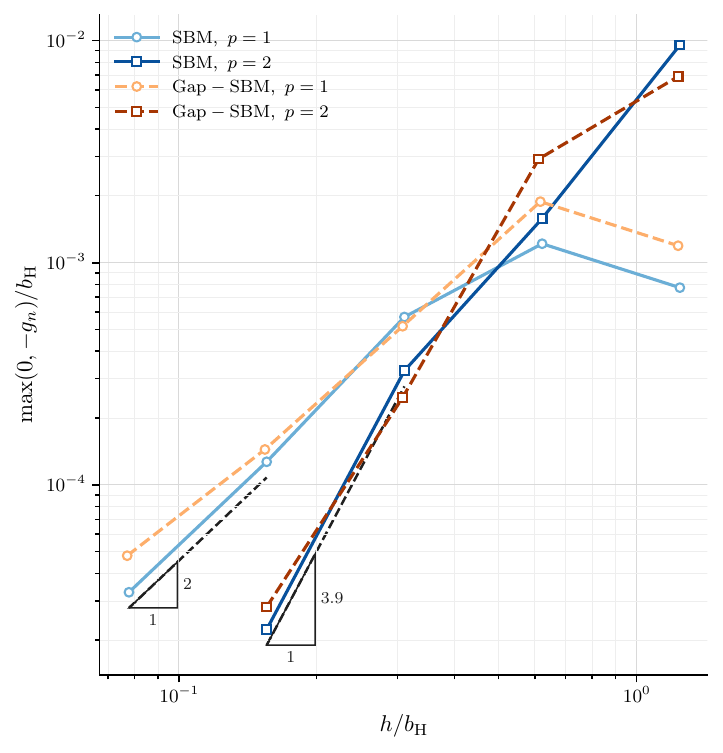}
        \caption{Maximum normal penetration.}
        \label{fig:hertz_penetration_convergence}
    \end{subfigure}

    \caption{
        Convergence of the contact response under uniform refinement.
        Panel~\subref{fig:hertz_pressure_convergence} reports the relative $L^2(\Gamma_C)$ normal-stress error, whereas
        panel~\subref{fig:hertz_penetration_convergence} shows the maximum
        penetration normalized by the Hertzian contact half-width.
        Results are reported for the SBM and Gap--SBM formulations using
        linear ($p=1$) and quadratic ($p=2$) spline discretizations.
        Any slopes included in the plots are shown only as visual reference
        slopes and do not represent theoretical convergence estimates.
    }
    \label{fig:hertz_contact_convergence}

\end{figure*}

Figure~\ref{fig:hertz_contact_convergence} confirms systematic convergence of the boundary normal stress for both contact formulations as the local mesh size is reduced. The quadratic discretizations exhibit a steeper decrease of $e_{\sigma_{nn}}$ than their linear counterparts over the investigated
refinement range. The SBM and Gap--SBM curves remain close, indicating that for this smooth
contact geometry both approaches provide comparable convergence behavior when
the contact region is sufficiently resolved.

The maximum penetration shows an overall decreasing trend under
refinement, with a clearer and steeper reduction for the quadratic
discretizations. This indicates increasingly accurate enforcement of
the unilateral constraint, whereas the remaining normal-stress error is more strongly affected by
the approximation of the traction distribution and of the active-contact
boundary.

\subsection{Local multipatch refinement for Hertzian contact}
\label{subsec:hertz_local_refinement}

The Hertzian benchmark is next employed to assess the effectiveness of the
local multipatch refinement strategies introduced in
Secs.~\ref{subsec:gap_sbm_multipatch} and
\ref{subsec:box_localized_refinement}.
In contrast to Sec.~\ref{subsec:hertz_contact}, where the focus was on the
accuracy of the immersed contact formulations under uniform refinement, the
objective here is to determine whether a comparable local contact resolution
can be obtained while avoiding fine discretization throughout the complete
bodies.

Three discretization strategies are considered: uniform refinement,
boundary-oriented multipatch refinement, and box-localized refinement.
For the boundary-oriented strategy, a fine patch is constructed along the
physical boundary and extended into the interior of each body by an offset of
$0.5$.
The coupling interface between the fine and coarse patches is therefore
located at a distance of $0.5$ from the physical boundary.
For the box-localized strategy, the refined patch is instead restricted to a
rectangular region surrounding the contact zone.
The refinement box is bounded by
$(-1.0,\,7.8)$ and $(1.0,\,8.8)$ for the upper cylinder, and by
$(-1.0,\,7.2)$ and $(1.0,\,8.2)$ for the lower cylinder.
In both multipatch strategies, the fine and coarse patches are coupled through
the Gap--SBM multipatch formulation.


\newcommand{\uxCoarseColorbarHorizontal}{%
\begin{tikzpicture}
    \begin{axis}[
        hide axis,
        scale only axis,
        width=0pt,
        height=0pt,
        point meta min=-0.0013887557087191261,
        point meta max= 0.0013888477052645424,
        colormap/jet,
        colorbar horizontal,
        colorbar style={
            width=0.48\textwidth,
            height=0.10cm,
            scaled x ticks=false, 
            xtick={
                -0.0012410596464346197,
                0,
                0.0012186406775485802
            },
            xticklabels={
                $-1.241\times10^{-3}$,
                $0$,
                $1.241\times10^{-3}$
            },
            tick label style={font=\scriptsize},
            ytick=\empty,
        }
    ]
        \addplot[
            draw=none,
            point meta=explicit
        ]
        coordinates {
            (0,0) [-0.0012410596464346197]
            (1,1) [ 0.0012410596464346197]
        };
    \end{axis}
\end{tikzpicture}%
}


\newcommand{\uyCoarseColorbarHorizontal}{%
\begin{tikzpicture}
    \begin{axis}[
        hide axis,
        scale only axis,
        width=0pt,
        height=0pt,
        point meta min=-0.015884158848849479,
        point meta max=-2.1616217636280089e-07,
        colormap/jet,
        colorbar horizontal,
        colorbar style={
            width=0.48\textwidth,
            scaled x ticks=false, 
            height=0.10cm,
            xtick={
                -0.01578507418002455,
                -2.1616217636280089e-07
            },
            xticklabels={
                $-1.578\times10^{-2}$,
                $0$
            },
            tick label style={font=\scriptsize},
            ytick=\empty,
        }
    ]
        \addplot[
            draw=none,
            point meta=explicit
        ]
        coordinates {
            (0,0) [-0.01578507418002455]
            (1,1) [-2.1616217636280089e-07]
        };
    \end{axis}
\end{tikzpicture}%
}

\begin{figure*}[htb!]
    \centering

    \setlength{\tabcolsep}{1.5pt}
    \renewcommand{\arraystretch}{0.95}

    \begin{tabular}{@{}c c c c@{}}

        &
        {\small\bfseries Uniform refinement}
        &
        {\small\bfseries Boundary multipatch}
        &
        {\small\bfseries Box-localized refinement}
        \\[-1pt]

        \rotatebox{90}{\small Discretization}
        &
        \includegraphics[
            width=0.305\textwidth,
            trim=25 30 25 25,
            clip
        ]{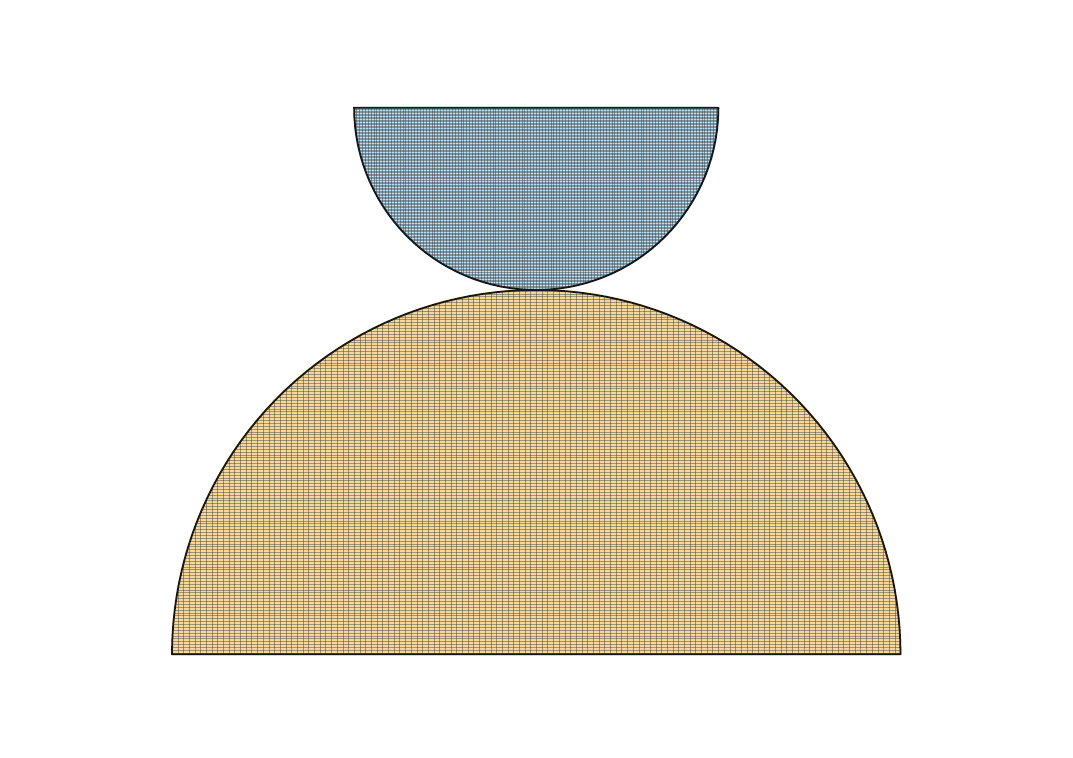}
        &
        \includegraphics[
            width=0.305\textwidth,
            trim=25 30 25 25,
            clip
        ]{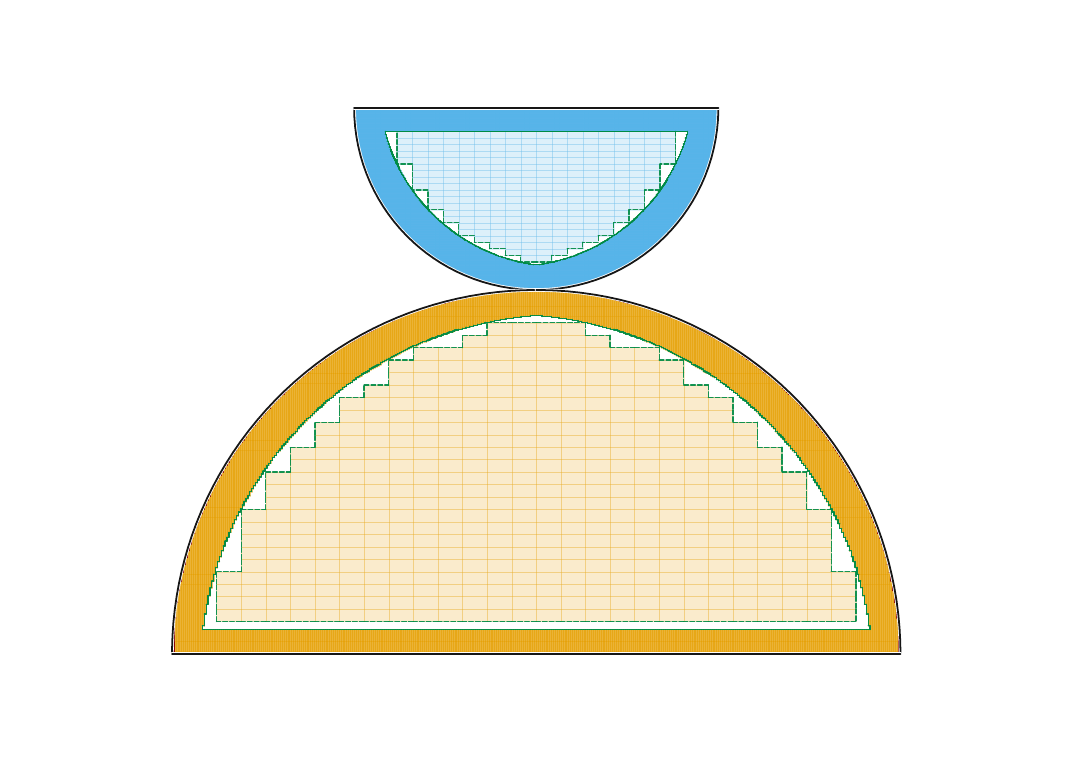}
        &
        \includegraphics[
            width=0.305\textwidth,
            trim=25 30 25 25,
            clip
        ]{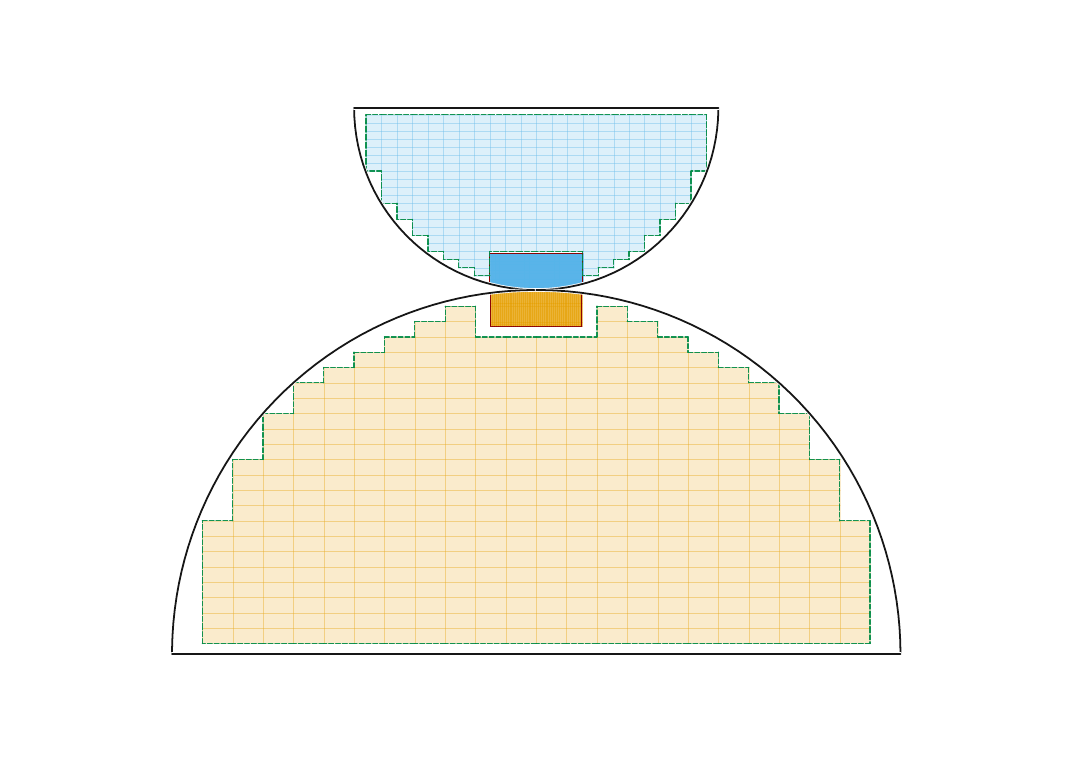}
        \\[-2pt]

        \rotatebox{90}{\small $u_x$}
        &
        \includegraphics[
            width=0.305\textwidth,
            trim=25 30 25 25,
            clip
        ]{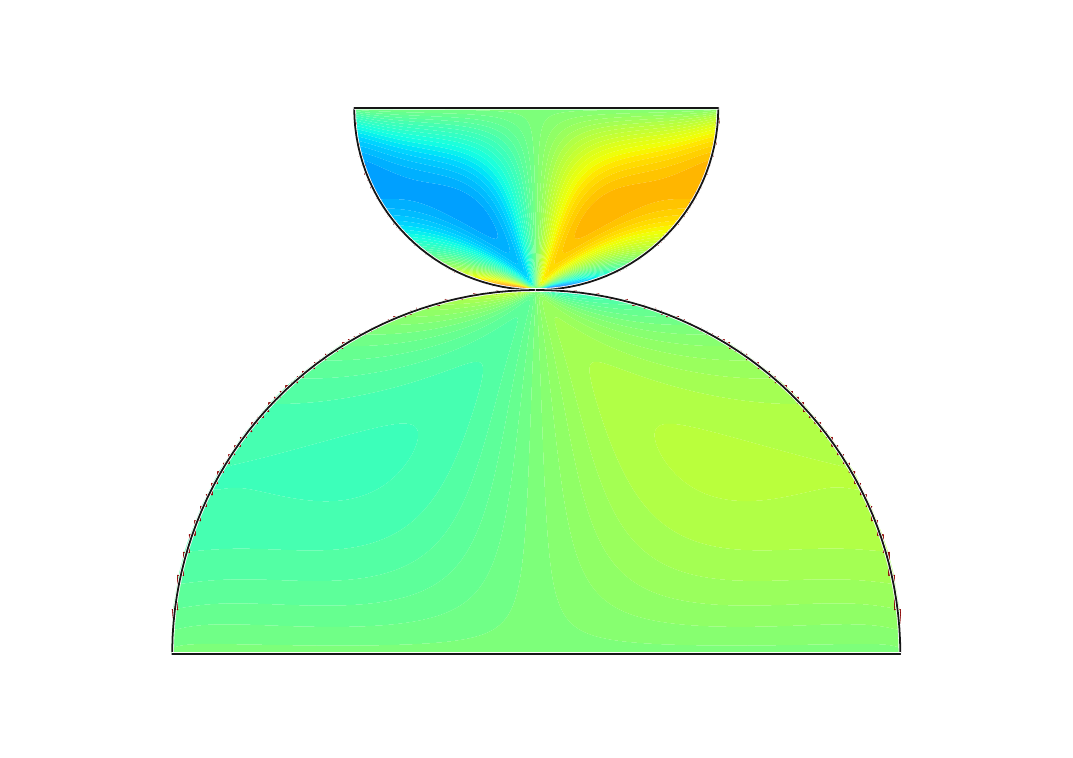}
        &
        \includegraphics[
            width=0.305\textwidth,
            trim=25 30 25 25,
            clip
        ]{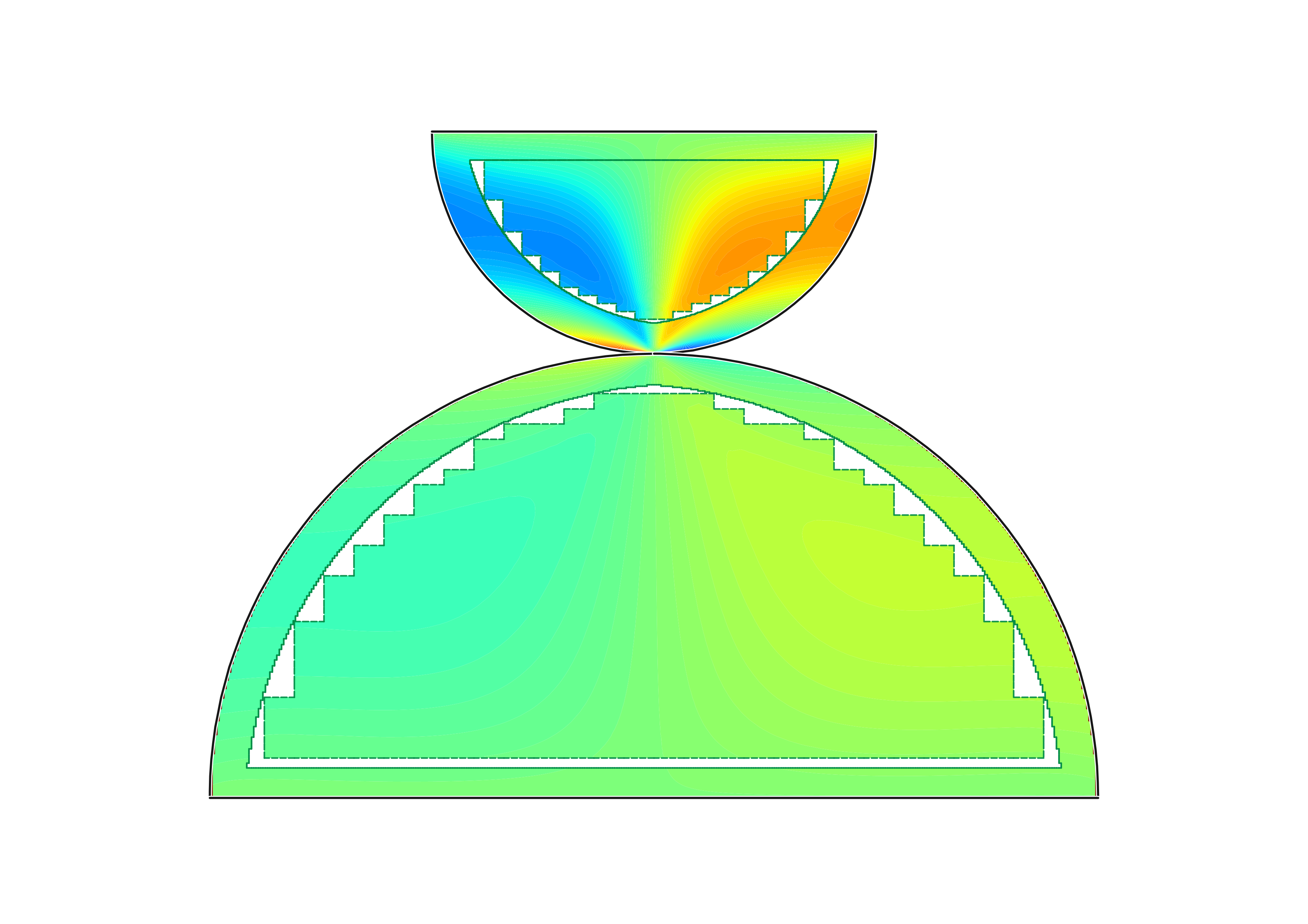}
        &
        \includegraphics[
            width=0.305\textwidth,
            trim=25 30 25 25,
            clip
        ]{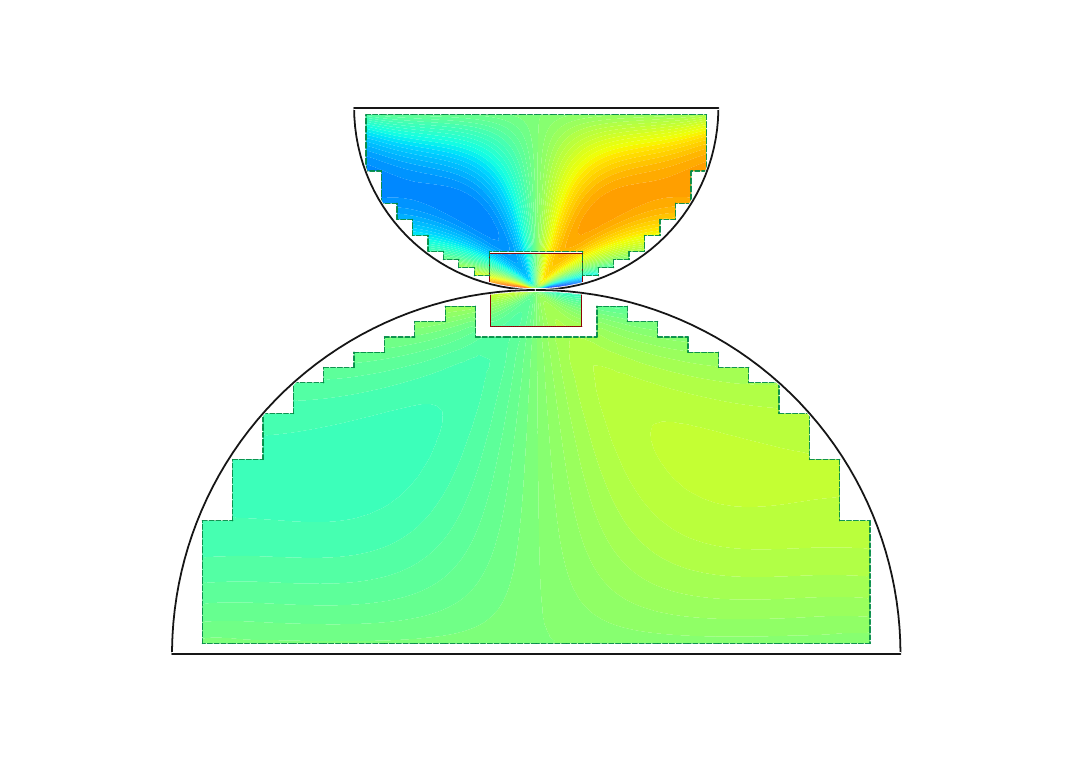}
        \\[-5pt]

        &
        \multicolumn{3}{c}{
            \uxCoarseColorbarHorizontal
        }
        \\[-1pt]

        \rotatebox{90}{\small $u_y$}
        &
        \includegraphics[
            width=0.305\textwidth,
            trim=25 30 25 25,
            clip
        ]{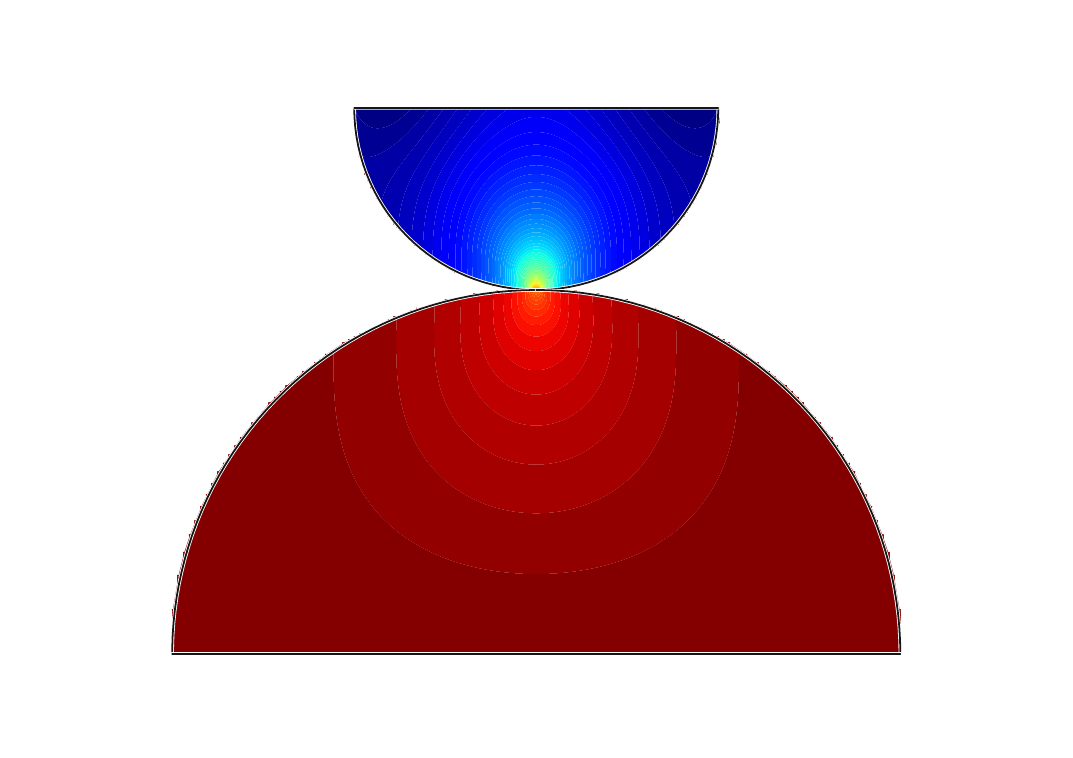}
        &
        \includegraphics[
            width=0.305\textwidth,
            trim=25 30 25 25,
            clip
        ]{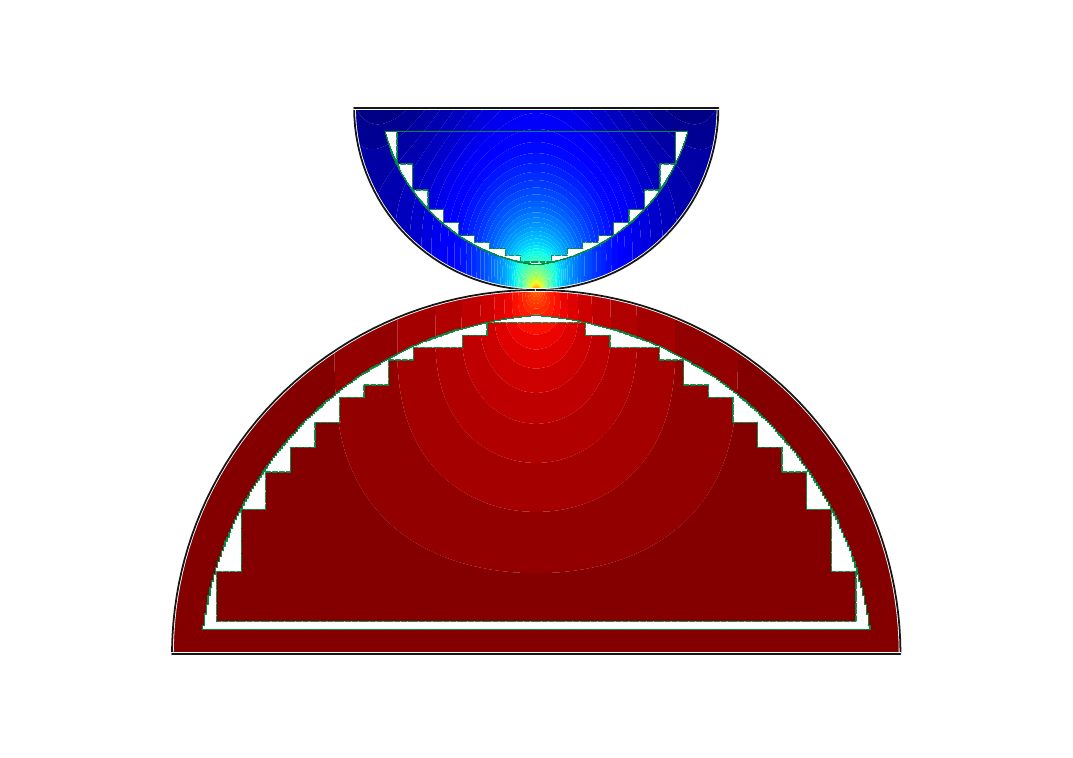}
        &
        \includegraphics[
            width=0.305\textwidth,
            trim=25 30 25 25,
            clip
        ]{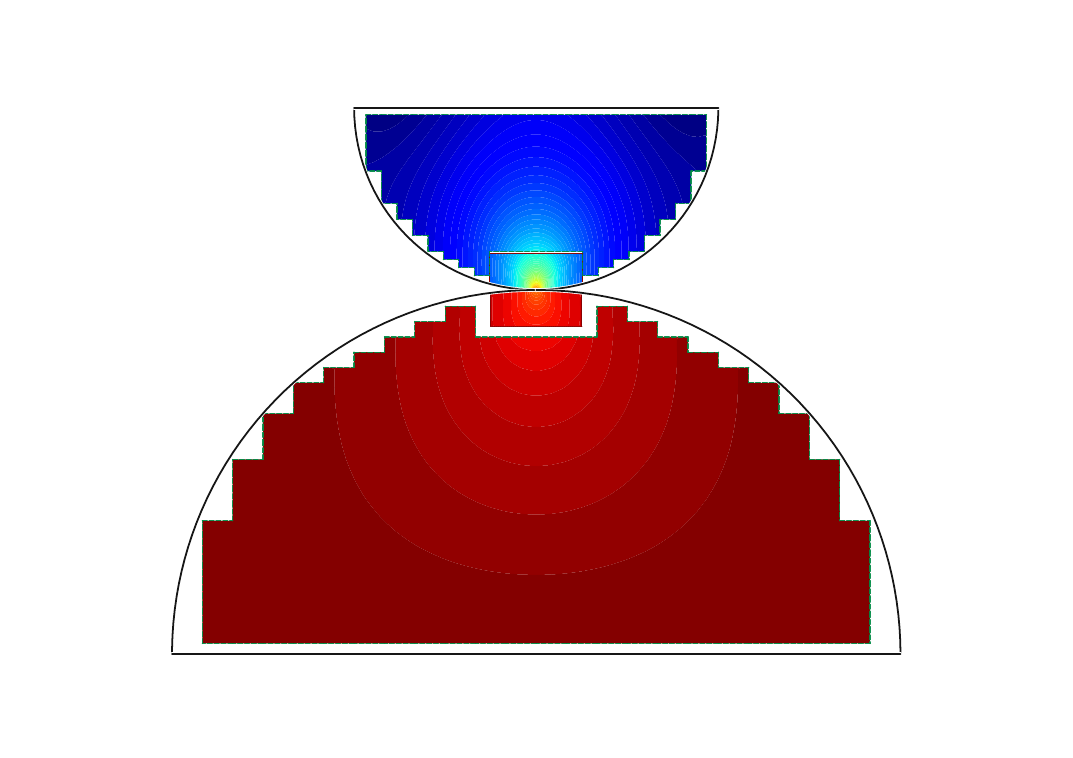}
        \\[-5pt]

        &
        \multicolumn{3}{c}{
            \uyCoarseColorbarHorizontal
        }

    \end{tabular}

    \caption{
        Comparison of uniform, boundary-oriented multipatch, and
        box-localized refinement for the Hertzian contact problem.
        Quadratic approximation is employed in the refined contact region and
        linear approximation in the surrounding region
        ($p_{\mathrm{f}}=2$, $p_{\mathrm{c}}=1$).
        A relatively coarse discretization is deliberately shown to make the
        different refinement layouts clearly visible.
        The first row reports the active discretizations, while the second and
        third rows show the horizontal and vertical displacement fields,
        respectively.
        Common color scales are employed within each displacement row.
        White regions in the multipatch configurations correspond to
        Gap--SBM reconstruction regions and are left uncolored to emphasize
        the patch construction.
    }
    \label{fig:hertz_refinement_displacement_fields}

\end{figure*}

In the following, $p_f$ denotes the spline degree in the refined contact
region, whereas $p_c$ denotes the degree in the surrounding coarse region.
For the configurations shown in
Figs.~\ref{fig:hertz_refinement_displacement_fields} and
\ref{fig:hertz_contact_refinement_stress}, the uniform discretization and
the fine patches of the two localized strategies have the same contact-region
resolution,
\[
    h^s_{f}=0.0213,
    \qquad
    h^m_{f}=0.0417.
\]
For the multipatch configurations, the corresponding coarse resolutions are
$h^s_{c}=0.34$ and $h^m_{c}=0.54$, approximately $16$ and $13$ times
coarser, respectively.
The field comparisons employ $(p_f,p_c)=(2,1)$ for the multipatch
discretizations and $p=2$ throughout the uniformly refined bodies.

For these field visualizations, the same SBM contact treatment is employed
for all three refinement layouts, so that the effect of the refinement
strategy can be examined independently of the choice of contact formulation.
The convergence study is subsequently repeated using both the SBM and
Gap--SBM contact treatments.


\newcommand{\sigmaYYFineColorbar}{%
\begin{tikzpicture}
    \begin{axis}[
        hide axis,
        scale only axis,
        width=0pt,
        height=0pt,
        point meta min=-11.538595168049165,
        point meta max=0.875634,
        colormap/jet,
        colorbar horizontal,
        colorbar style={
            width=0.50\textwidth,
            height=0.10cm,
            xtick={
                -11.538595168049165,
                0,
                0.875634
            },
            xticklabels={
                $-11.539$,
                $0$,
                $0.876$
            },
            tick label style={font=\scriptsize},
            ytick=\empty,
        }
    ]
        \addplot[
            draw=none,
            point meta=explicit
        ]
        coordinates {
            (0,0) [-11.538595168049165]
            (1,1) [0.875634]
        };
    \end{axis}
\end{tikzpicture}%
}

\begin{figure*}[htb!]
    \centering

    \setlength{\tabcolsep}{1.5pt}
    \renewcommand{\arraystretch}{0.95}

    \begin{tabular}{@{}c c c c@{}}

        &
        {\small\bfseries Uniform refinement}
        &
        {\small\bfseries Boundary multipatch}
        &
        {\small\bfseries Box-localized refinement}
        \\[-1pt]

        \rotatebox{90}{\small Contact discretization}
        &
        \includegraphics[
            width=0.31\textwidth,
            trim=88 15 88 15,
            clip
        ]{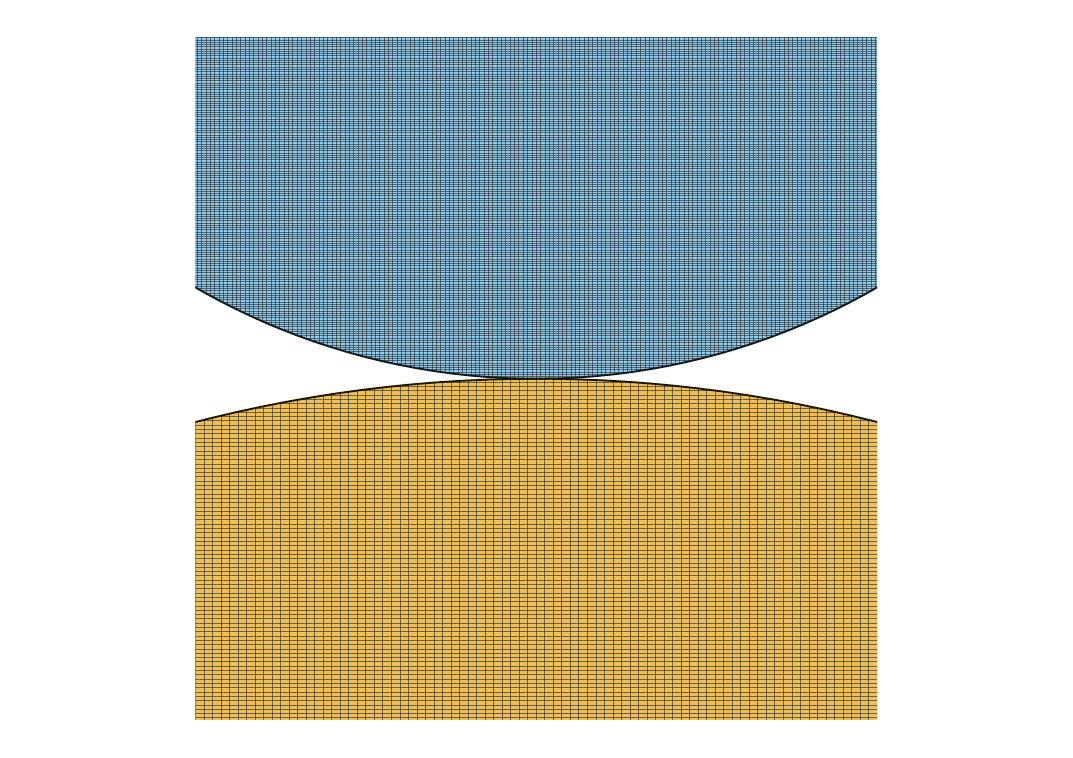}
        &
        \includegraphics[
            width=0.31\textwidth,
            trim=88 15 88 15,
            clip
        ]{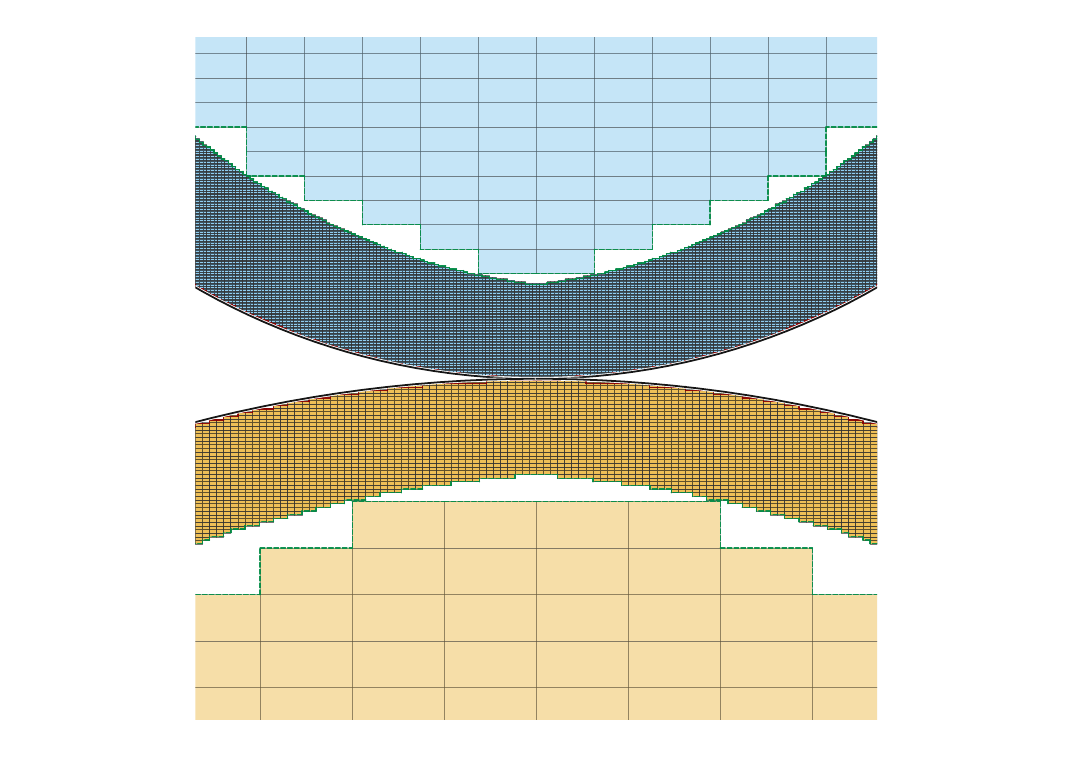}
        &
        \includegraphics[
            width=0.31\textwidth,
            trim=88 15 88 15,
            clip
        ]{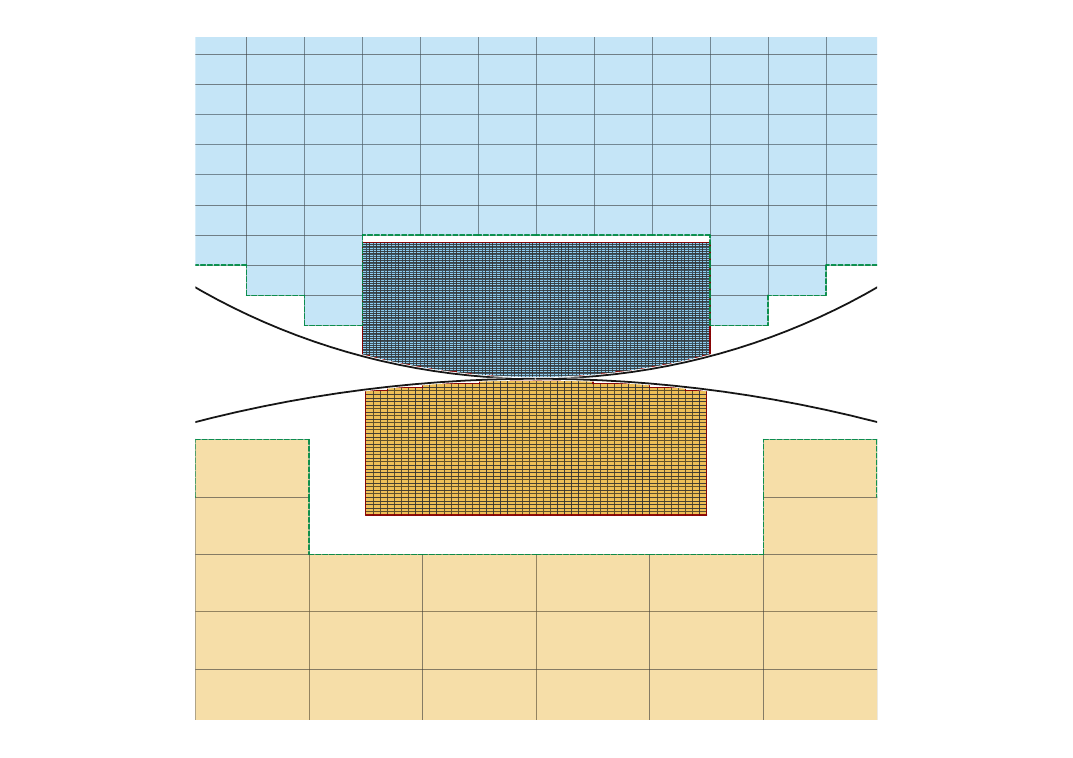}
        \\[-3pt]

        \rotatebox{90}{\small $\sigma_{yy}$}
        &
        \includegraphics[
            width=0.31\textwidth,
            trim=88 15 88 15,
            clip
        ]{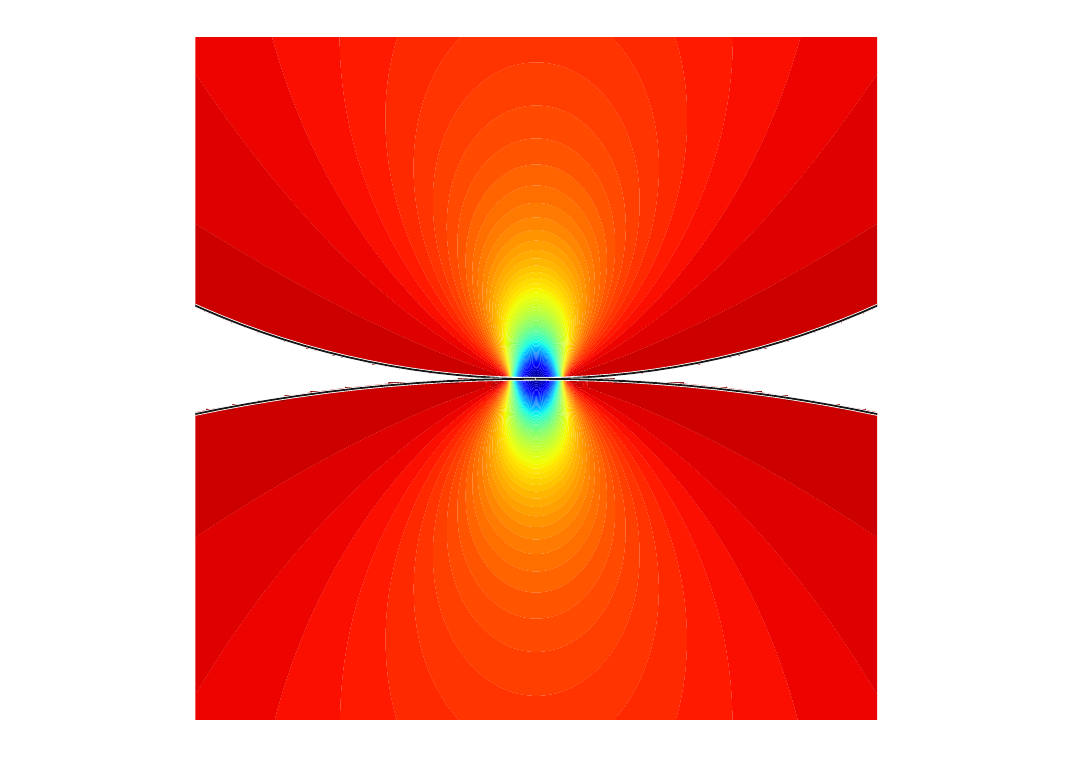}
        &
        \includegraphics[
            width=0.31\textwidth,
            trim=88 15 88 15,
            clip
        ]{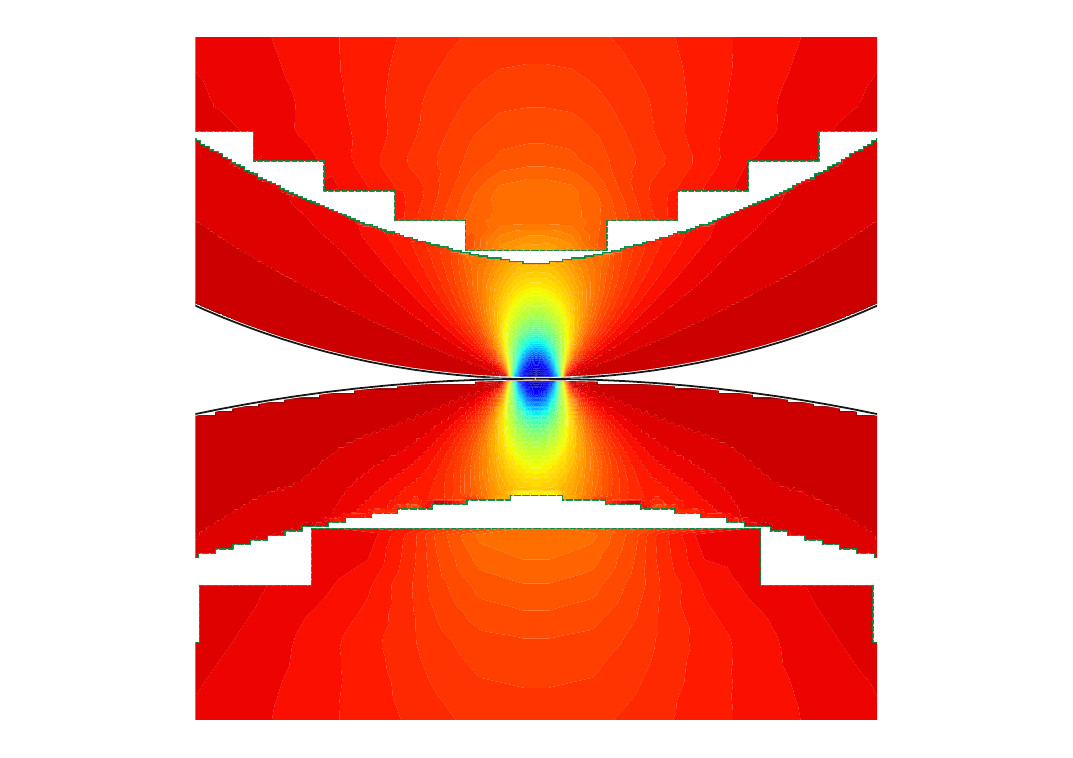}
        &
        \includegraphics[
            width=0.31\textwidth,
            trim=88 15 88 15,
            clip
        ]{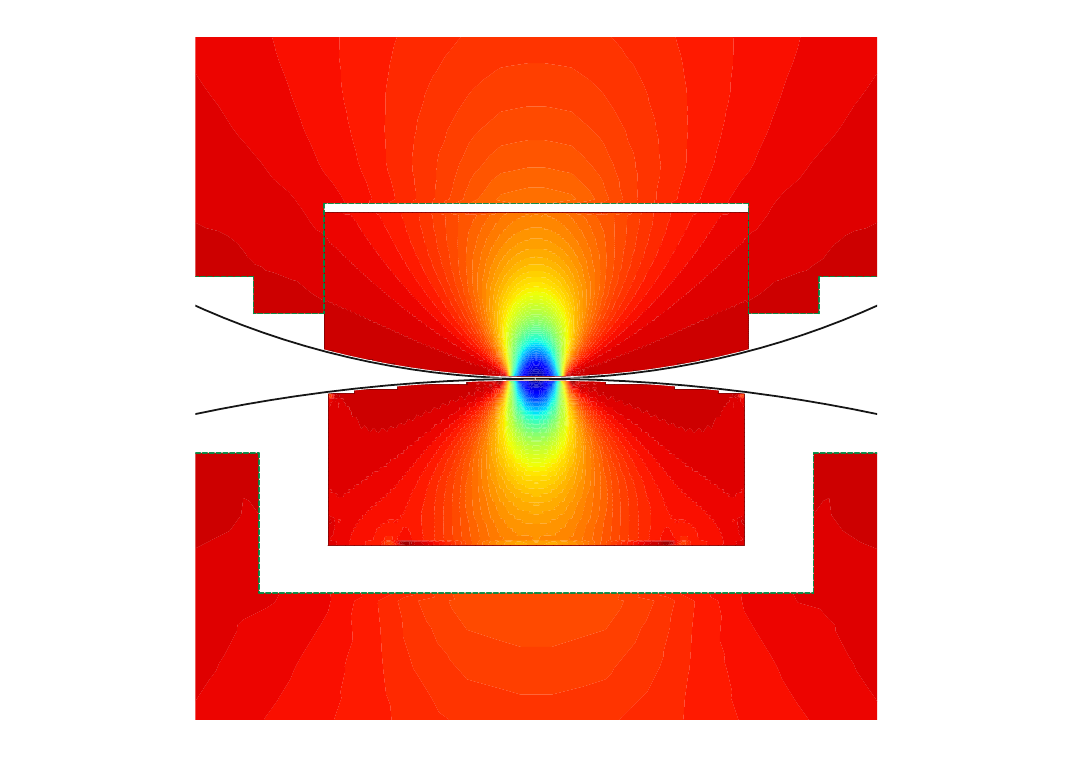}
        \\[-5pt]

        &
        \multicolumn{3}{c}{
            \sigmaYYFineColorbar
        }

    \end{tabular}

    \caption{
        Local comparison of the three refinement strategies in the vicinity
        of the Hertzian contact region for
        $p_{\mathrm{f}}=2$ and $p_{\mathrm{c}}=1$.
        The top row shows the contact-region discretization, while the bottom
        row reports the corresponding vertical normal stress $\sigma_{yy}$
        using a common color scale.
        The white regions in the multipatch configurations identify the
        Gap--SBM reconstruction regions and are intentionally left uncolored.
    }
    \label{fig:hertz_contact_refinement_stress}

\end{figure*}

For clarity, the displacement and stress contour plots in
Figs.~\ref{fig:hertz_refinement_displacement_fields} and
\ref{fig:hertz_contact_refinement_stress}
are restricted to the active background-mesh elements, leaving
the gap-integration regions uncolored. This visualization choice
makes the multipatch construction and the coupling interfaces
more apparent; the gap-integration contributions are fully retained
in the numerical formulation. For completeness, these regions
are explicitly displayed in the next section, for the gear--pinion example.

The three strategies produce visually very similar global displacement
responses despite their markedly different distributions of resolution,
with no visible discontinuities across the multipatch coupling interfaces.

Despite the substantially coarser discretizations adopted away from contact,
the three strategies also produce very similar local stress distributions.
This indicates that the local contact response is primarily controlled by
the resolution retained in the contact region.

\begin{figure*}[htb!]

    \captionsetup[subfigure]{
        font=small,
        justification=centering,
        singlelinecheck=true,
        skip=3pt
    }

    \centering

    \begin{subfigure}[t]{0.47\textwidth}
        \centering
        \includegraphics[
            width=\linewidth
        ]{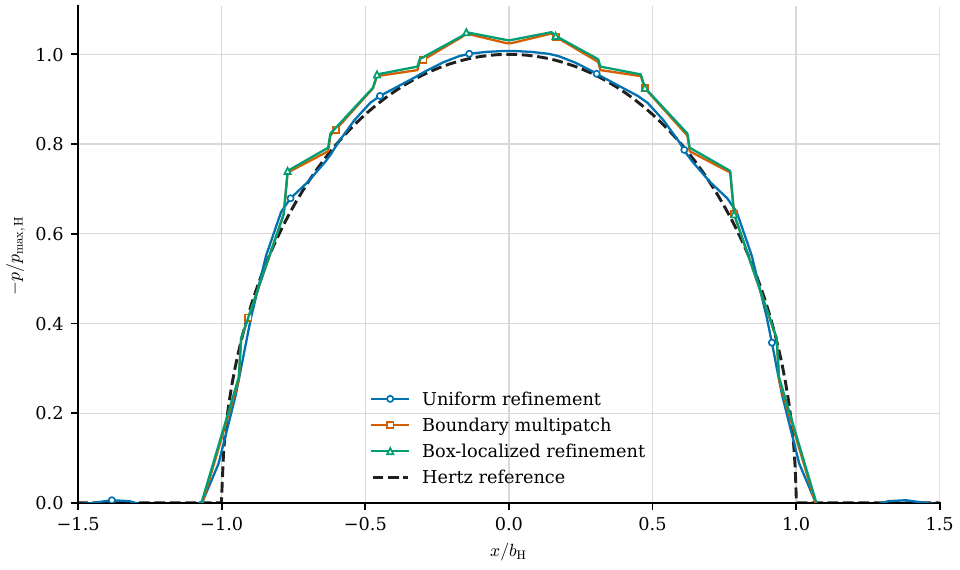}
        \caption{Local degree $p_f=1$.}
        \label{fig:hertz_refinement_profiles_p1}
    \end{subfigure}
    \hfill
    \begin{subfigure}[t]{0.47\textwidth}
        \centering
        \includegraphics[
            width=\linewidth
        ]{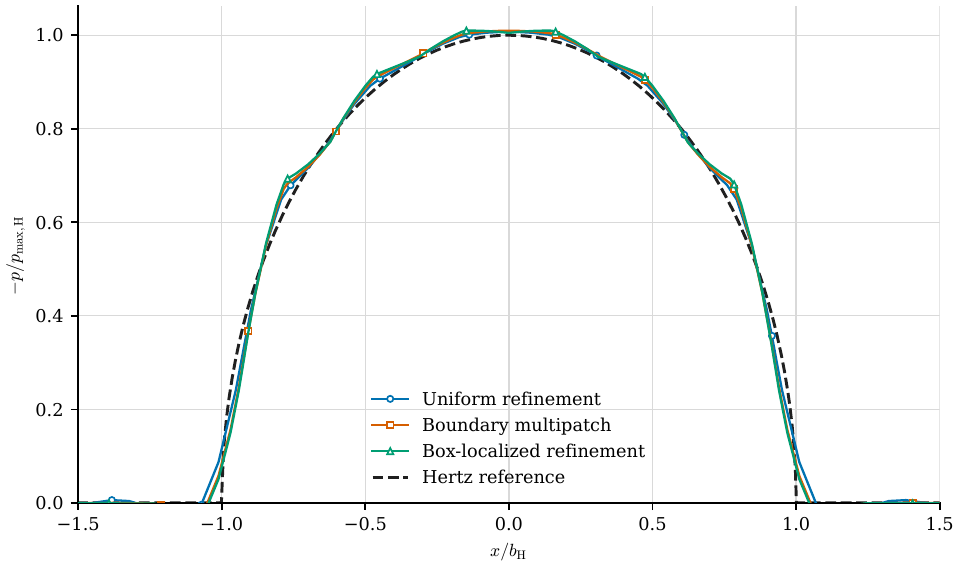}
        \caption{Local degree $p_f=2$.}
        \label{fig:hertz_refinement_profiles_p2}
    \end{subfigure}

    \caption{
        Normalized stress-derived contact-pressure distributions obtained using uniform
        refinement, boundary-oriented multipatch refinement, and
        box-localized refinement with the SBM contact formulation.
        The numerical profiles are compared with the analytical Hertz
        pressure distribution. For the multipatch strategies, the coarse-region degree is fixed to $p_c=1$.
    }
    \label{fig:hertz_refinement_pressure_profiles}

\end{figure*}

The pressure profiles in
Fig.~\ref{fig:hertz_refinement_pressure_profiles} confirm that the localized
multipatch strategies preserve the contact response obtained with uniform
refinement. The largest discrepancies remain concentrated near the contact
edges. For $p_f=2$, the relative error in the maximum contact pressure
remains below approximately $1.5\%$ for all three refinement strategies,
while the contact-half-width error remains within approximately
$4.6$--$7.1\%$. Thus, localizing the fine discretization does not introduce
a significant deterioration of either the pressure peak or the predicted
extent of the active contact region.


\begin{figure*}[htb!]

    \captionsetup[subfigure]{
        font=small,
        justification=centering,
        singlelinecheck=true,
        skip=2pt
    }

    \centering

    \begin{subfigure}[t]{0.235\textwidth}
        \centering
        \includegraphics[
            width=\linewidth,
            trim=3 3 3 3,
            clip
        ]{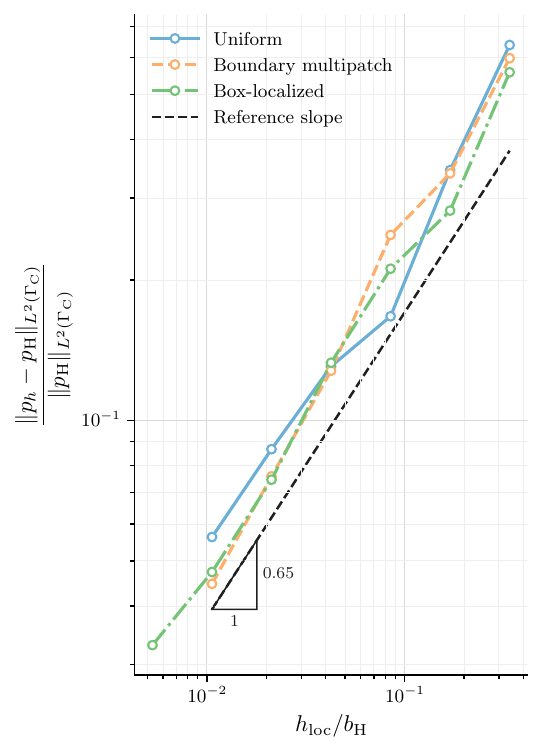}
        \caption{$p_{\mathrm{f}}=1$, mesh size.}
        \label{fig:sbm_conv_p1_h}
    \end{subfigure}
    \hfill
    \begin{subfigure}[t]{0.235\textwidth}
        \centering
        \includegraphics[
            width=\linewidth,
            trim=3 3 3 3,
            clip
        ]{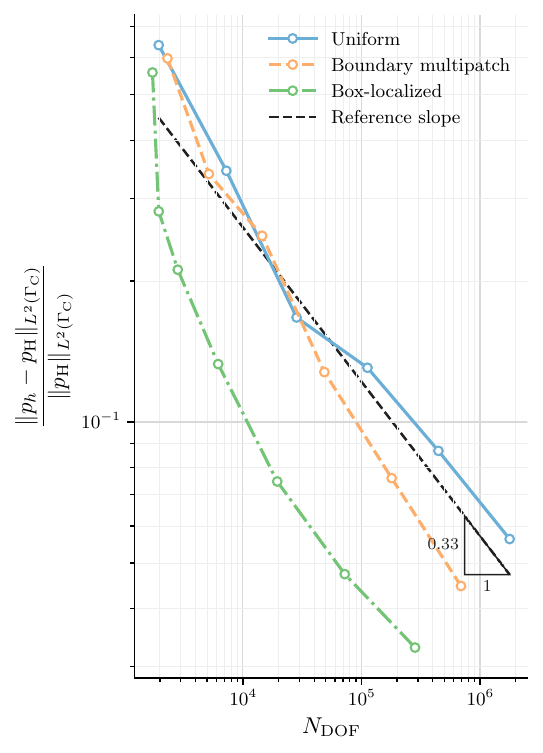}
        \caption{$p_{\mathrm{f}}=1$, DOFs.}
        \label{fig:sbm_conv_p1_dofs}
    \end{subfigure}
    \hfill
    \begin{subfigure}[t]{0.235\textwidth}
        \centering
        \includegraphics[
            width=\linewidth,
            trim=3 3 3 3,
            clip
        ]{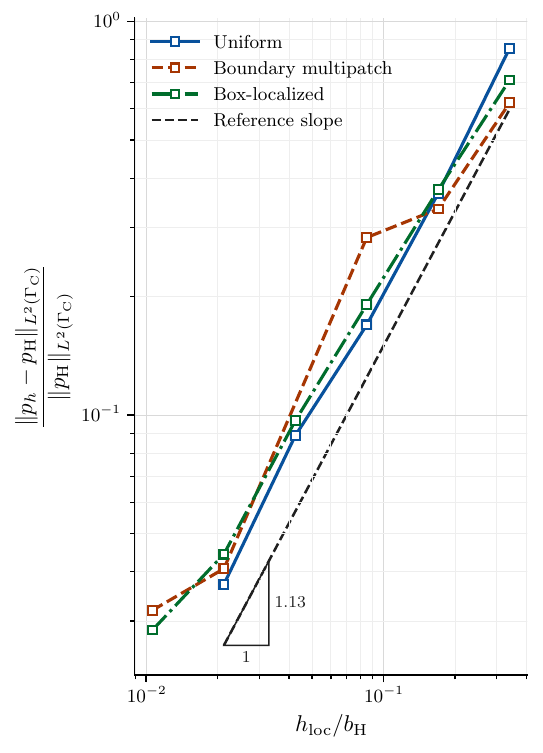}
        \caption{$p_{\mathrm{f}}=2$, mesh size.}
        \label{fig:sbm_conv_p2_h}
    \end{subfigure}
    \hfill
    \begin{subfigure}[t]{0.235\textwidth}
        \centering
        \includegraphics[
            width=\linewidth,
            trim=3 3 3 3,
            clip
        ]{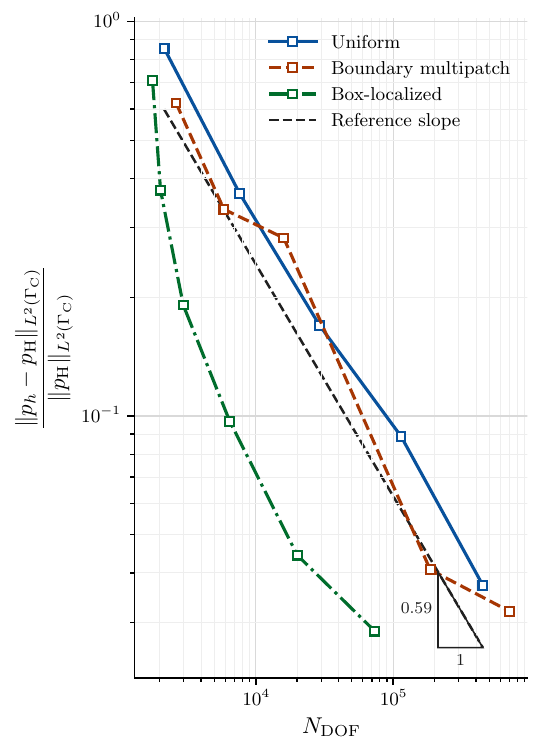}
        \caption{$p_{\mathrm{f}}=2$, DOFs.}
        \label{fig:sbm_conv_p2_dofs}
    \end{subfigure}

   \caption{
    Normal-stress convergence for the SBM contact formulation
    using uniform, boundary-oriented, and box-localized refinement.
    The relative $L^2(\Gamma_C)$ error is plotted against the
    normalized local mesh size
    (\subref{fig:sbm_conv_p1_h}, \subref{fig:sbm_conv_p2_h})
    and the total DOFs
    (\subref{fig:sbm_conv_p1_dofs}, \subref{fig:sbm_conv_p2_dofs}).
    Reference slopes are shown for comparison.
    For multipatch refinement, $p_{\mathrm{c}}=1$.
}
    \label{fig:sbm_refinement_convergence}

\end{figure*}

\begin{figure*}[htb!]

    \captionsetup[subfigure]{
        font=small,
        justification=centering,
        singlelinecheck=true,
        skip=2pt
    }

    \centering

    \begin{subfigure}[t]{0.235\textwidth}
        \centering
        \includegraphics[
            width=\linewidth,
            trim=3 3 3 3,
            clip
        ]{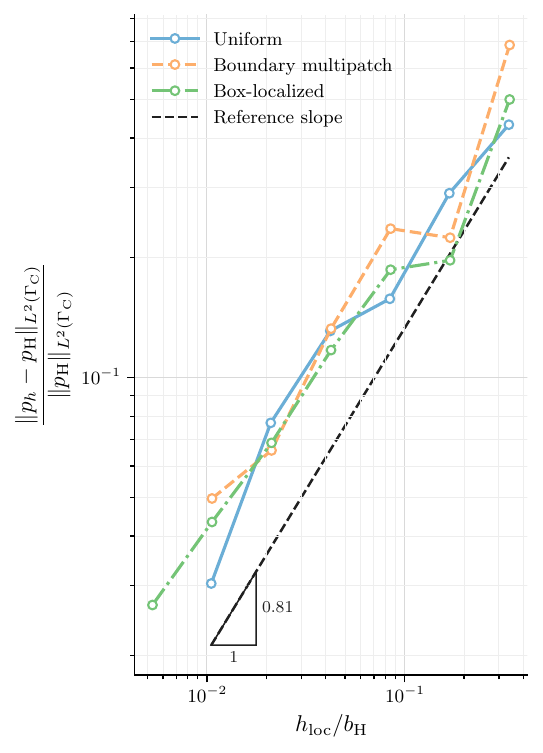}
        \caption{$p_{\mathrm{f}}=1$, mesh size.}
        \label{fig:gap_sbm_conv_p1_h}
    \end{subfigure}
    \hfill
    \begin{subfigure}[t]{0.235\textwidth}
        \centering
        \includegraphics[
            width=\linewidth,
            trim=3 3 3 3,
            clip
        ]{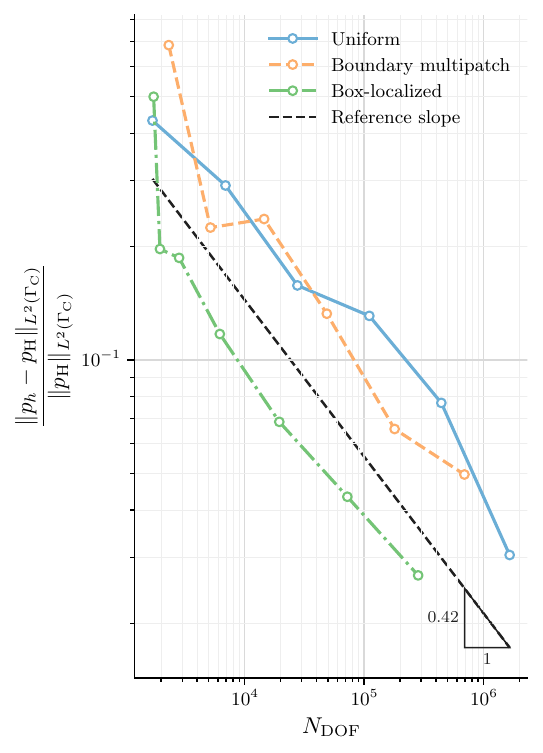}
        \caption{$p_{\mathrm{f}}=1$, DOFs.}
        \label{fig:gap_sbm_conv_p1_dofs}
    \end{subfigure}
    \hfill
    \begin{subfigure}[t]{0.235\textwidth}
        \centering
        \includegraphics[
            width=\linewidth,
            trim=3 3 3 3,
            clip
        ]{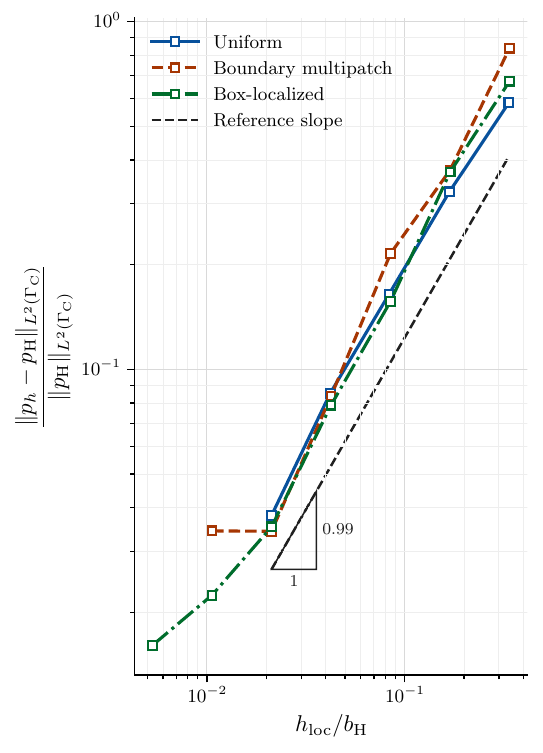}
        \caption{$p_{\mathrm{f}}=2$, mesh size.}
        \label{fig:gap_sbm_conv_p2_h}
    \end{subfigure}
    \hfill
    \begin{subfigure}[t]{0.235\textwidth}
        \centering
        \includegraphics[
            width=\linewidth,
            trim=3 3 3 3,
            clip
        ]{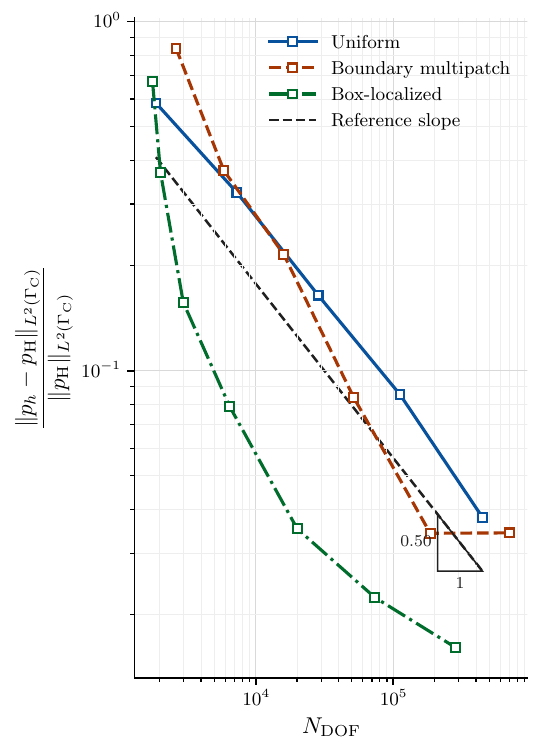}
        \caption{$p_{\mathrm{f}}=2$, DOFs.}
        \label{fig:gap_sbm_conv_p2_dofs}
    \end{subfigure}

    \caption{
    Normal-stress convergence for the Gap--SBM contact formulation
    using uniform, boundary-oriented, and box-localized refinement.
    The relative $L^2(\Gamma_C)$ error is plotted against the
    normalized local mesh size
    (\subref{fig:gap_sbm_conv_p1_h}, \subref{fig:gap_sbm_conv_p2_h})
    and the total DOFs
    (\subref{fig:gap_sbm_conv_p1_dofs}, \subref{fig:gap_sbm_conv_p2_dofs}).
    Reference slopes are shown for comparison.
    For multipatch refinement, $p_{\mathrm{c}}=1$.
}
    \label{fig:gap_sbm_refinement_convergence}

\end{figure*}

Figures~\ref{fig:sbm_refinement_convergence} and
\ref{fig:gap_sbm_refinement_convergence} show that, when measured against
the local mesh size, the three refinement strategies exhibit comparable
normal-stress convergence along the candidate contact boundary.
This indicates that the accuracy of the local contact response is
governed primarily by the resolution retained in the active contact
region. 
At the finest refinement levels, some of the normal-stress error curves
exhibit a tendency to level off. This behavior may partly reflect the
discrepancy between the idealized Hertzian reference solution and the
actual finite-domain elasticity problem, rather than being exclusively
attributable to discretization errors.

When the same normal-stress error is considered against the total number
of degrees of freedom, the advantage of localization becomes apparent. Both multipatch
strategies achieve comparable contact-pressure accuracy with substantially
fewer global unknowns than uniform refinement, with the box-localized
strategy providing the strongest reduction. The same behavior is observed
for the SBM and Gap--SBM contact treatments, indicating that this gain in
DOF efficiency is primarily associated with the localization strategy rather
than with the specific contact formulation.

While the previous comparisons show that the contact response is primarily
controlled by the resolution retained in the refined region, a more aggressive
coarsening of the surrounding domain may still affect the global displacement
field. To quantify this effect, the relative displacement difference with
respect to the corresponding uniformly refined quadratic solution is defined as
\begin{equation}
    \delta_u^{\mathrm{unif}}
    =
    \frac{
        \left\|
            \mathbf{u}_h^{\mathrm{loc}}
            -
            \mathbf{u}_h^{\mathrm{unif}}
        \right\|_{L^2(\Omega)}
    }{
        \left\|
            \mathbf{u}_h^{\mathrm{unif}}
        \right\|_{L^2(\Omega)}
    }.
    \label{eq:hertz_displacement_difference}
\end{equation}
In Table \ref{tab:hertz_displacement_local_refinement} each refined solution is compared with the uniform quadratic
solution obtained using the same contact formulation and the same local
resolution in the contact region.

\begin{table}[htb!]
    \centering
    \caption{
    Relative $L^2$ difference of the displacement field for the locally
    refined discretizations with respect to the corresponding uniformly
    refined quadratic solution.
    The polynomial degree in the refined contact region is fixed to
    $p_{\mathrm{f}}=2$, while the degree in the surrounding coarse region
    is varied between $p_{\mathrm{c}}=1$ and $p_{\mathrm{c}}=2$.
    All comparisons employ the same local mesh resolution in the contact
    region. The reference uniform discretizations contain approximately
    $4.49\times10^5$ DOFs for SBM and $4.46\times10^5$ DOFs for Gap--SBM.
}
    \label{tab:hertz_displacement_local_refinement}

    \begin{tabular}{llccc}
        \toprule
        Method &
        Refinement strategy &
        $p_c/p_f$ &
        DOFs &
        $\delta_u^{\mathrm{unif}}$
        \\
        \midrule

        \multicolumn{5}{l}{\textit{SBM}}\\
        \addlinespace[2pt]

        & Boundary multipatch
        & $1/2$
        & $1.86 \times 10^{5}$
        & $1.14 \times 10^{-2}$  \\

        & Boundary multipatch
        & $2/2$
        & $1.89 \times 10^{5}$
        & $4.59 \times 10^{-3}$ \\

        \addlinespace[2pt]

        & Box-localized
        & $1/2$
        & $2.00 \times 10^{4}$
        & $1.55 \times 10^{-2}$ \\

        & Box-localized
        & $2/2$
        & $2.02 \times 10^{4}$
        & $3.65 \times 10^{-3}$ \\

        \midrule

        \multicolumn{5}{l}{\textit{Gap--SBM}}\\
        \addlinespace[2pt]

        & Boundary multipatch
        & $1/2$
        & $1.86 \times 10^{5}$
        & $8.97 \times 10^{-3}$  \\

        & Boundary multipatch
        & $2/2$
        & $1.89 \times 10^{5}$
        & $2.3 \times 10^{-3}$ \\

        \addlinespace[2pt]

        & Box-localized
        & $1/2$
        & $2.00 \times 10^{4}$
        & $7.39 \times 10^{-3}$  \\

        & Box-localized
        & $2/2$
        & $2.02 \times 10^{4}$
        & $1.25 \times 10^{-3}$  \\

        \bottomrule
    \end{tabular}
\end{table}

\begin{rem}
The results in Table~2 highlight the different roles
of the refined and coarse approximation spaces.
While the local contact response is primarily governed
by the resolution retained near the contact interface,
the global displacement field remains sensitive to the
approximation order in the surrounding bulk.

With $p_f=2$ fixed, increasing the coarse-region degree
from $p_c=1$ to $p_c=2$ reduces the displacement
difference with respect to uniform refinement by factors
of approximately $2.5$--$5.9$, while increasing the
total number of degrees of freedom by only
$1$--$1.6\%$.

Thus, independently selecting the spline degree in the
surrounding region provides a computationally inexpensive
way to improve the global solution while preserving
the efficiency of localized refinement.
In particular, the box-localized strategy retains a
DOF reduction of approximately $95.5\%$ compared
with uniform refinement.
\end{rem}

\subsection{Gear--pinion contact}
\label{sec:gear_pinion}

The final example considers frictionless contact between a selected
pair of spur-gear teeth. Unlike the preceding Hertzian
cylinder--cylinder benchmark, the contacting surfaces are embedded
in deformable teeth and exhibit continuously varying curvature along
the tooth flanks. Moreover, tooth bending may alter the effective
location of the contact region under load. This problem is therefore
used to assess the proposed immersed contact formulations in a more
representative mechanical configuration and to examine the
performance of localized multipatch refinement in the presence of
strongly localized contact stresses.


\begin{figure*}[htb!]

    \captionsetup[subfigure]{
        font=small,
        justification=centering,
        singlelinecheck=true,
        skip=3pt
    }

    \centering

    \begin{subfigure}[t]{0.32\textwidth}
        \centering

        \begin{tikzpicture}

            \node[inner sep=0] (img) {
                \includegraphics[
                    width=\linewidth,
                    height=0.34\textheight,
                    keepaspectratio
                ]{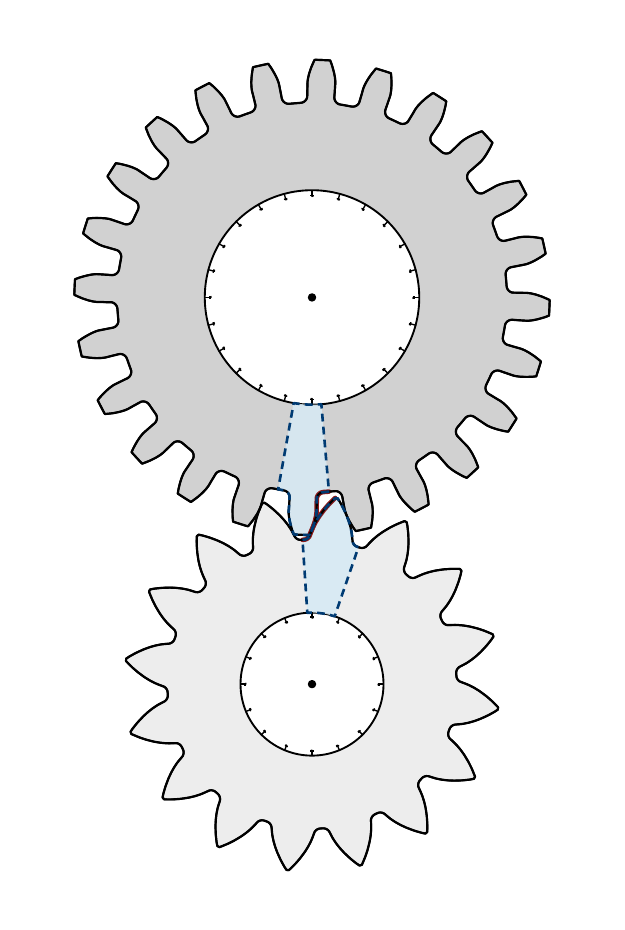}
            };

            \begin{scope}[
                shift={(img.south west)},
                x={($(img.south east)-(img.south west)$)},
                y={($(img.north west)-(img.south west)$)}
            ]

                \node[
                    font=\small\bfseries,
                    inner sep=0pt
                ] at (0.50,0.965) {Gear};

                \node[
                    font=\small\bfseries,
                    inner sep=0pt
                ] at (0.50,0.035) {Pinion};

                \coordinate (Cg) at (0.500,0.665);

                \node[
                    font=\scriptsize,
                    anchor=south west,
                    inner sep=0.5pt
                ] at ($(Cg)+(1.2mm,1.0mm)$)
                {$C_g$};

                \coordinate (Cp) at (0.500,0.250);

                \node[
                    font=\scriptsize,
                    anchor=south west,
                    inner sep=0.5pt
                ] at ($(Cp)+(1.1mm,1.0mm)$)
                {$C_p$};

                \node[
                    font=\scriptsize,
                    anchor=east,
                    fill=white,
                    fill opacity=0.85,
                    text opacity=1,
                    inner sep=0.8pt
                ] (gearbc) at (0.245,0.705)
                {$u_r^{g}=0$};

                \draw[
                    -{Latex[length=1.2mm,width=0.8mm]},
                    line width=0.4pt
                ]
                (gearbc.east) -- (0.345,0.700);

                \node[
                    font=\scriptsize,
                    anchor=east,
                    fill=white,
                    fill opacity=0.85,
                    text opacity=1,
                    inner sep=0.8pt
                ] (pinionbc) at (0.255,0.235)
                {$u_r^{p}=0$};

                \draw[
                    -{Latex[length=1.2mm,width=0.8mm]},
                    line width=0.4pt
                ]
                (pinionbc.east) -- (0.390,0.240);

                \draw[
                    -{Latex[length=1.4mm,width=0.9mm]},
                    line width=0.5pt
                ]
                ($(Cp)+(215:4.0mm)$)
                arc[
                    start angle=215,
                    end angle=325,
                    radius=4.0mm
                ];

                \node[
                    font=\scriptsize,
                    anchor=north,
                    inner sep=0.4pt
                ] at ($(Cp)+(0,-0.38mm)$)
                {$M_p$};

            \end{scope}

        \end{tikzpicture}

        \caption{Complete gear--pinion configuration.}
        \label{fig:gear_pinion_complete}

    \end{subfigure}
    \hfill
    \begin{subfigure}[t]{0.32\textwidth}
        \centering

        \includegraphics[
            width=\linewidth,
            height=0.34\textheight,
            keepaspectratio
        ]{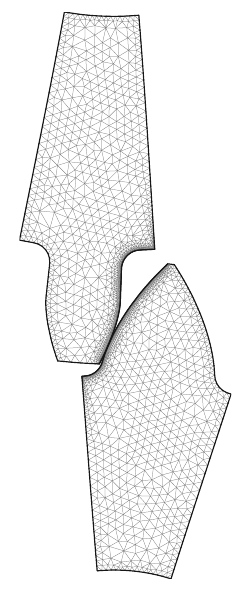}

        \caption{Body-fitted FEM discretization.}
        \label{fig:gear_pinion_fem_mesh}

    \end{subfigure}
    \hfill
    \begin{subfigure}[t]{0.33\textwidth}
        \centering

        \includegraphics[
            width=\linewidth,
            height=0.35\textheight,
            keepaspectratio
        ]{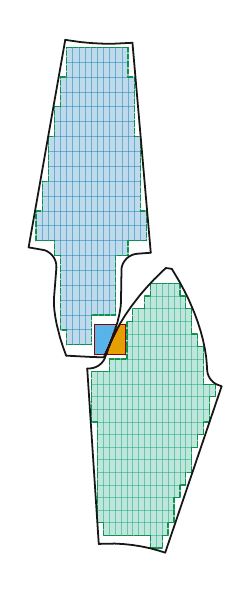}

        \caption{Immersed SBM discretization with local refinement.}
        \label{fig:gear_pinion_discretization}

    \end{subfigure}

    \caption{
        Geometrical and computational setup of the gear--pinion contact
        problem.
        Panel~\subref{fig:gear_pinion_complete} shows the gear and pinion
        centers $C_g$ and $C_p$, the radial constraints on the inner
        boundaries, and the counter-clockwise torque $M_p$ applied to
        the pinion.
        Panels~\subref{fig:gear_pinion_fem_mesh} and
        \subref{fig:gear_pinion_discretization} show the body-fitted
        FEM mesh and the immersed SBM discretization with local
        refinement, respectively, for the selected tooth pair.
    }
    \label{fig:gear_pinion_setup}

\end{figure*}
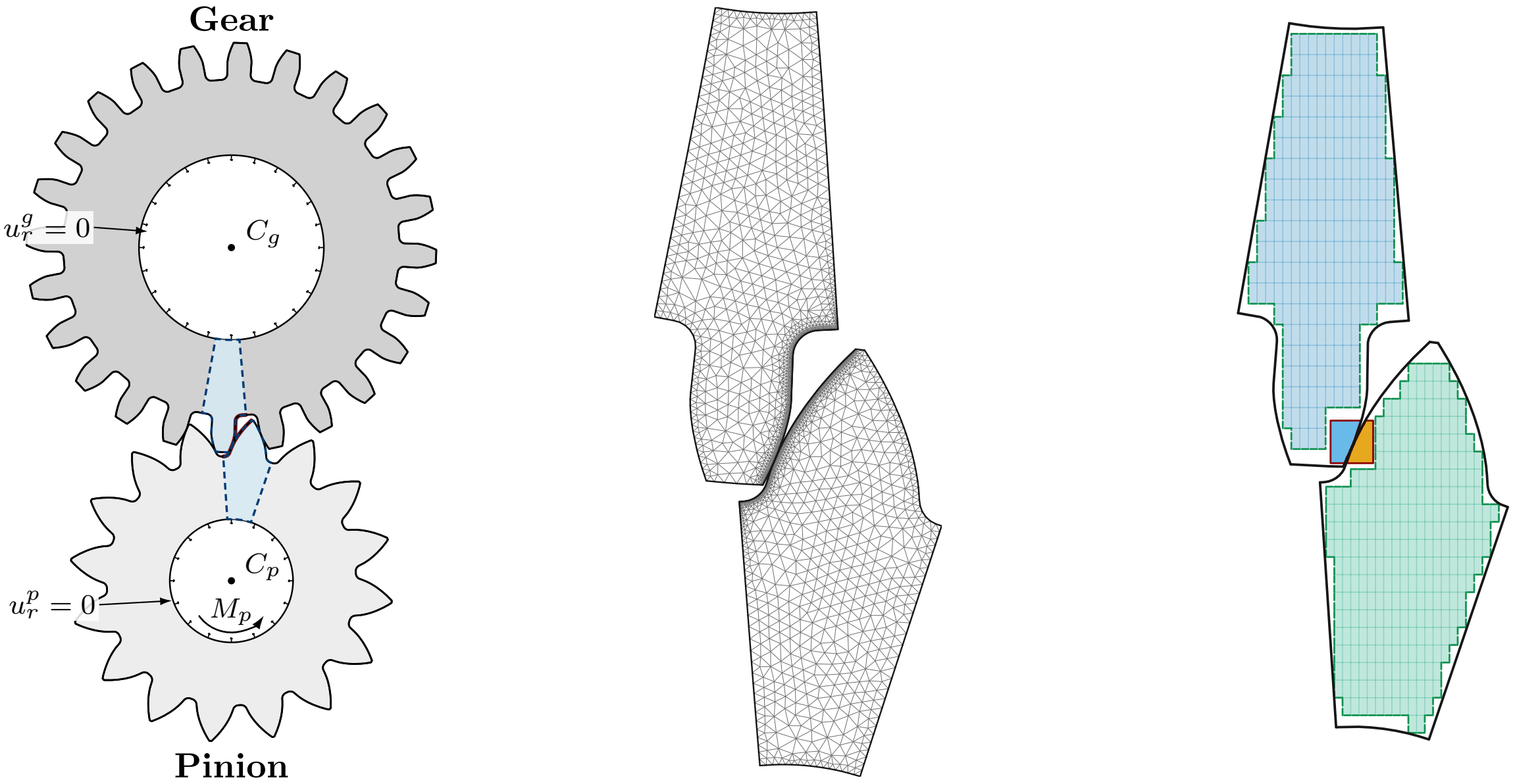

The geometry is constructed from NURBS representations of a pinion
and a gear with 16 and 24 teeth, respectively. Their centers of
rotation are located at
$C_p=(0,0)\,\mathrm{mm}$ and
$C_g=(0,91.5)\,\mathrm{mm}$, corresponding to a center distance of
$91.5\,\mathrm{mm}$ and nominal pitch radii of
$36.6\,\mathrm{mm}$ and $54.9\,\mathrm{mm}$.
The corresponding tooth-tip radii are approximately
$44.385\,\mathrm{mm}$ and $56.25\,\mathrm{mm}$.
The initial configuration is selected in the vicinity of the
theoretical pitch point, with the contacting tooth flanks initially
tangent.

As illustrated in Fig.~\ref{fig:gear_pinion_setup}, the computational
model retains the selected pair of interacting teeth and the
corresponding portions of the gear and pinion bodies. The radial
displacement is constrained along the inner boundaries, while a
counter-clockwise torque $M_p$ is applied to the pinion. The model is
intended to investigate the normal contact response of a single
interacting tooth pair rather than the load-sharing behavior of the
complete gear transmission.

Both bodies are assumed to be homogeneous, isotropic, and linearly
elastic, with
\[
E_g=E_p=2.1\times10^5\,\mathrm{MPa},
\qquad
\nu_g=\nu_p=0.29.
\]
The out-of-plane thickness is $B=20\,\mathrm{mm}$.
The nominal applied torque is
$M_p=5.345\times10^5\,\mathrm{N\,mm}$, corresponding, from moment
equilibrium about the pinion center and the local contact-normal
direction, to an approximate normal contact force
$F_N=15\,800\,\mathrm{N}$ for the selected tooth pair.
Three load levels are considered, namely $M_p/10$, $M_p/5$, and
$M_p$. The transmitted normal force is scaled accordingly with the
applied torque. All computations are performed under small-strain
conditions and frictionless contact is assumed.

The pinion is selected as the slave body and therefore acts as the
integration side of the biased one-pass contact formulation, whereas
the gear provides the master contact surface. For both immersed
contact formulations, the Nitsche stabilization parameter is defined
as
\[
\gamma_N=\gamma_0\frac{p^2}{h_C},
\qquad
\gamma_0=E_g=2.1\times10^5\,\mathrm{MPa}.
\]



\newcommand{\gearContourColorbar}[4]{%
\begin{tikzpicture}
    \begin{axis}[
        hide axis,
        scale only axis,
        width=0pt,
        height=0pt,
        point meta min=#1,
        point meta max=#2,
        colormap/jet,
        colorbar horizontal,
        colorbar style={
            width=0.175\textwidth,
            height=0.15cm,
            xtick={#1,#2},
            xticklabels={#3,#4},
            tick label style={font=\scriptsize},
            xtick style={draw=black, line width=0.35pt},
            ytick=\empty,
        }
    ]
        \addplot[
            draw=none,
            point meta=explicit
        ] coordinates {
            (0,0) [#1]
            (1,1) [#2]
        };
    \end{axis}
\end{tikzpicture}%
}


\newcommand{\gearContourPanel}[1]{%
    \makebox[0.195\textwidth][c]{%
        \includegraphics[
            width=0.16\textwidth
        ]{#1}%
    }%
}


\begin{figure*}[htb!]
    \centering

    \setlength{\tabcolsep}{1pt}
    \renewcommand{\arraystretch}{0.9}

    \begin{tabular}{@{}r@{\hspace{3pt}}ccc@{}}

        &
        {\small\bfseries $u_x\,[\mathrm{mm}]$}
        &
        {\small\bfseries $u_y\,[\mathrm{mm}]$}
        &
        {\small\bfseries $\sigma_{\mathrm{VM}}\,[\mathrm{MPa}]$}
        \\[2pt]

        &
        \gearContourColorbar
            {-0.72547899045407105}
            {0.00050213624143931356}
            {$-0.725479$}
            {$5.02\times10^{-4}$}
        &
        \gearContourColorbar
            {-0.12561397522576037}
            {0.16476260132242718}
            {$-0.125614$}
            {$0.164763$}
        &
        \gearContourColorbar
            {0.36060863424148548}
            {3140.3522004163069}
            {$0.360609$}
            {$3140.35$}
        \\[4pt]

        \rotatebox{90}{\small\bfseries FEM}
        &
        \gearContourPanel{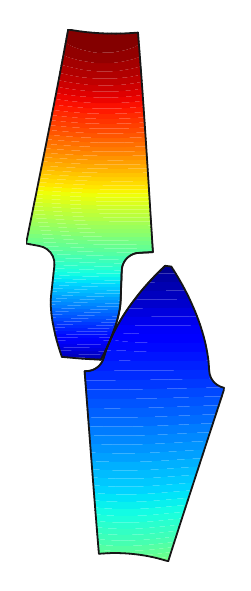}
        &
        \gearContourPanel{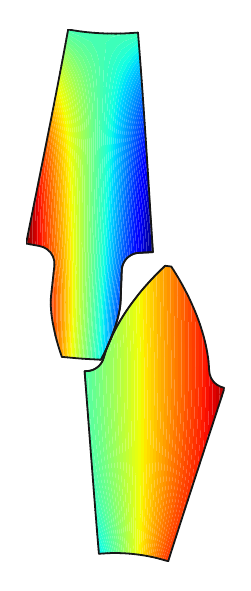}
        &
        \gearContourPanel{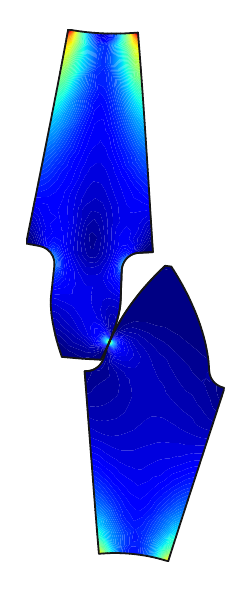}
        \\[1pt]

        \rotatebox{90}{\small\bfseries SBM}
        &
        \gearContourPanel{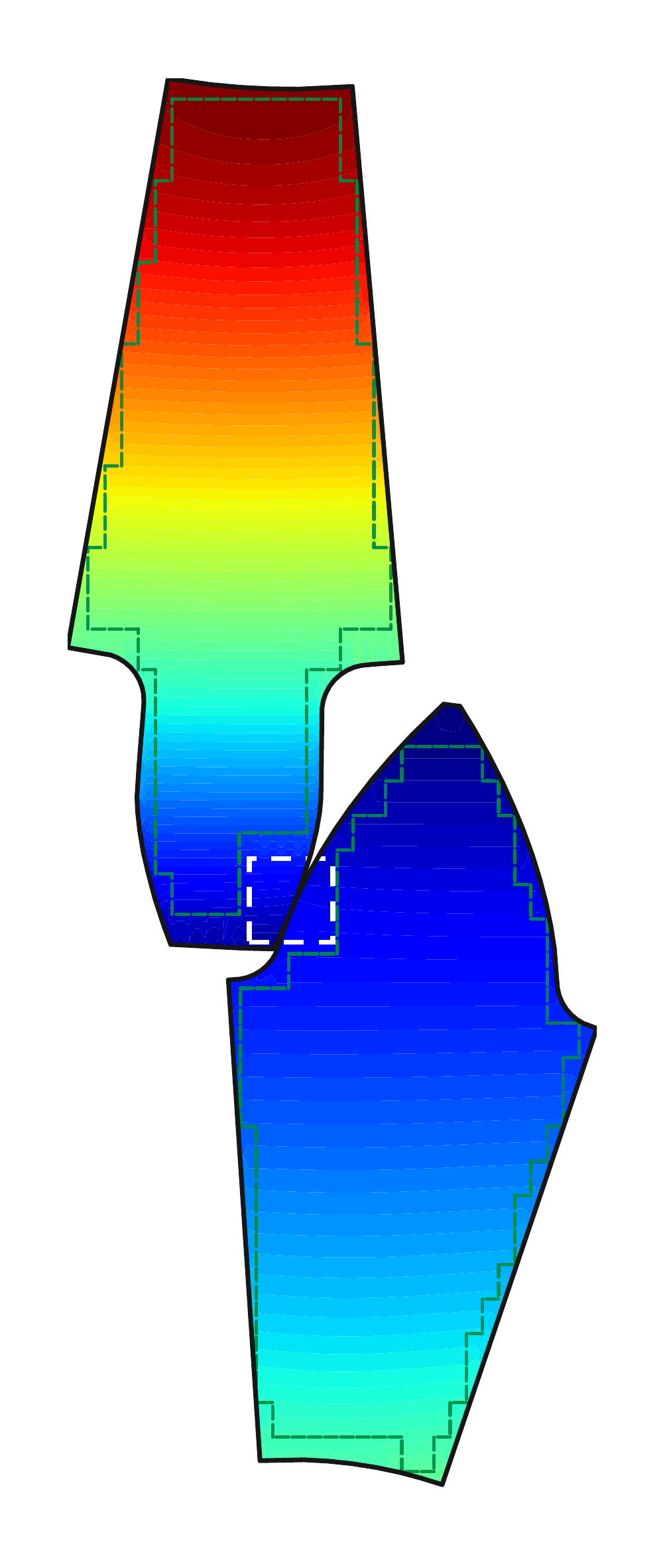}
        &
        \gearContourPanel{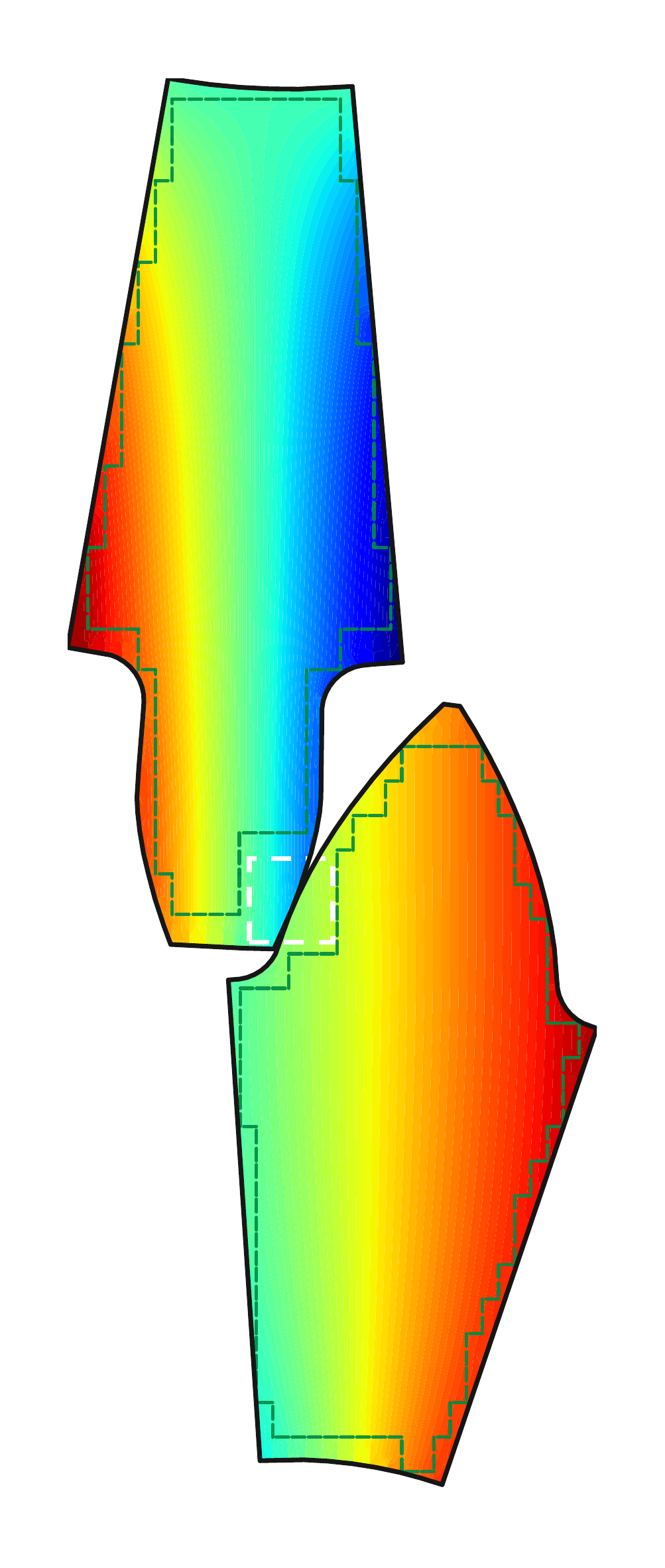}
        &
        \gearContourPanel{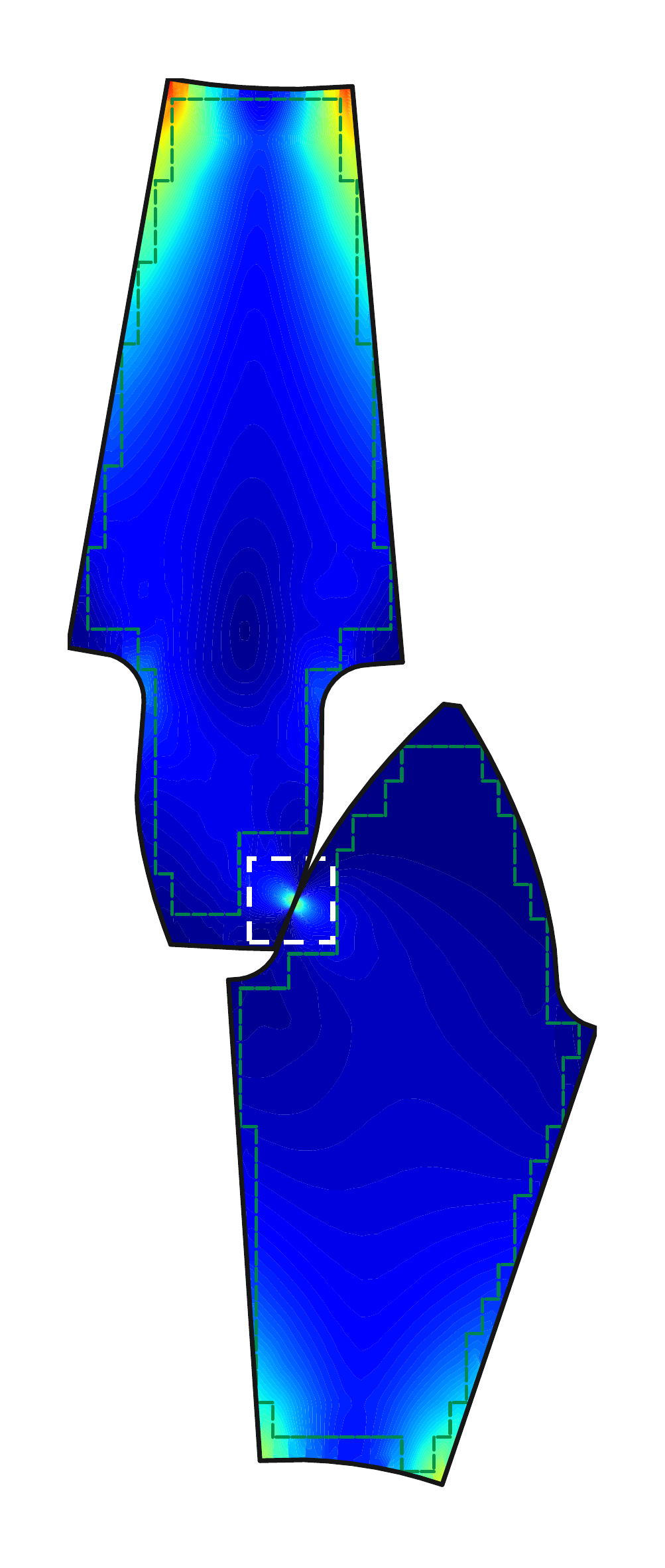}

    \end{tabular}

    \caption{
        Comparison of the global displacement and von Mises stress fields
        obtained with body-fitted FEM (top row) and immersed SBM
        (bottom row) for the gear--pinion contact problem.
        Both discretizations employ approximately the same local mesh
        size in the contact region, $h_{\mathrm{loc}}\approx0.05\,\mathrm{mm}$.
        The SBM discretization uses quadratic B-splines in both the
        refined and surrounding patches
        ($p_{\mathrm{f}}=p_{\mathrm{c}}=2$).
        Common color scales are used for each field.
    }
    \label{fig:gear_global_contours}

\end{figure*}

The body-fitted FEM calculations are performed in Kratos Multiphysics
\cite{dadvand2010object,dadvand2013migration} using an unstructured body-fitted mesh of
three-node linear triangular small-displacement elements and a
linear-elastic plane-strain constitutive law. Frictionless contact is
enforced using the Augmented Lagrangian mortar formulation available in
the Contact Structural Mechanics Application. The applied load is ramped
quasi-statically over 10 load increments, with a maximum of 20 nonlinear
iterations allowed at each increment. The resulting FEM solutions are
used as an independent body-fitted numerical comparison rather than as
an exact reference. The immersed SBM and Gap--SBM calculations use the same plane-strain
material model and number of quasi-static load
increments. In both numerical settings, the pseudo-time
variable is used only as a load-continuation parameter and has no
physical time dependence. Convergence at each load increment is assessed using a combined displacement and residual criterion, with relative and absolute tolerances of \(10^{-4}\) and \(10^{-4}\) for the displacement increment, and \(10^{-3}\) and \(10^{-4}\) for the residual, respectively. The immersed discretizations employ
localized multipatch refinement in the vicinity of the selected
contact region. Quadratic B-splines are used in both the refined and
surrounding patches,
$p_{\mathrm{f}}=p_{\mathrm{c}}=2$.
In both immersed configurations, the interfaces between the locally
refined and surrounding patches are coupled through the Gap--SBM
multipatch formulation. The denominations SBM and Gap--SBM used
below therefore refer specifically to the treatment of the physical
contact interface.

For the field visualizations in
Figs.~\ref{fig:gear_global_contours} and
\ref{fig:gear_pinion_local_contact_comparison}, the body-fitted and
immersed discretizations employ a comparable local mesh size of
approximately
$h_{\mathrm{loc}}=0.05\,\mathrm{mm}$ in the contact region.
Finer discretizations are subsequently employed for the quantitative
pressure and convergence analyses.
For the comparisons below, $h_{\mathrm{loc}}$ denotes the average element size in the FEM contact region and the local knot-span size in the immersed spline discretizations.

Figure~\ref{fig:gear_global_contours} compares the displacement
components and von Mises stress fields obtained with the body-fitted
FEM and immersed SBM discretizations at the nominal load.
The two formulations exhibit very similar global displacement
patterns and stress distributions. The deformation is dominated by
the bending response of the interacting teeth, whereas the von Mises
stress field highlights the localized contact stresses and the stress
concentrations developing near the tooth roots.

The corresponding global fields obtained with the Gap--SBM contact
treatment are visually very similar and are therefore omitted from
this comparison. A more detailed assessment of the contact region,
including both immersed contact formulations, is provided in
Fig.~\ref{fig:gear_pinion_local_contact_comparison}.


\newcommand{\sigmaNNGearColorbar}{%
\begin{tikzpicture}
    \begin{axis}[
        hide axis,
        scale only axis,
        width=0pt,
        height=0pt,
        point meta min=-1972.6510109927756,
        point meta max=106.37831355793286,
        colormap/jet,
        colorbar horizontal,
        colorbar style={
            width=0.54\textwidth,
            height=0.16cm,
            title={$\sigma_{nn}$ [MPa]},
            title style={
                font=\scriptsize,
                yshift=1pt
            },
            xtick={
                -1972.6510109927756,
                106.37831355793286
            },
            xticklabels={
                $-1972.65$,
                $106.378$
            },
            tick label style={font=\scriptsize},
            ytick=\empty,
        }
    ]
        \addplot[
            draw=none,
            point meta=explicit
        ]
        coordinates {
            (0,0) [-1972.6510109927756]
            (1,1) [106.37831355793286]
        };
    \end{axis}
\end{tikzpicture}%
}


\begin{figure*}[htb!]
    \centering

    \setlength{\tabcolsep}{2pt}
    \renewcommand{\arraystretch}{0.96}

    \begin{tabular}{@{}c c c c@{}}

        &
        {\small\bfseries FEM}
        &
        {\small\bfseries SBM}
        &
        {\small\bfseries Gap--SBM}
        \\[-1pt]

        \rotatebox{90}{\small Contact discretization}
        &
        \includegraphics[
            width=0.285\textwidth
        ]{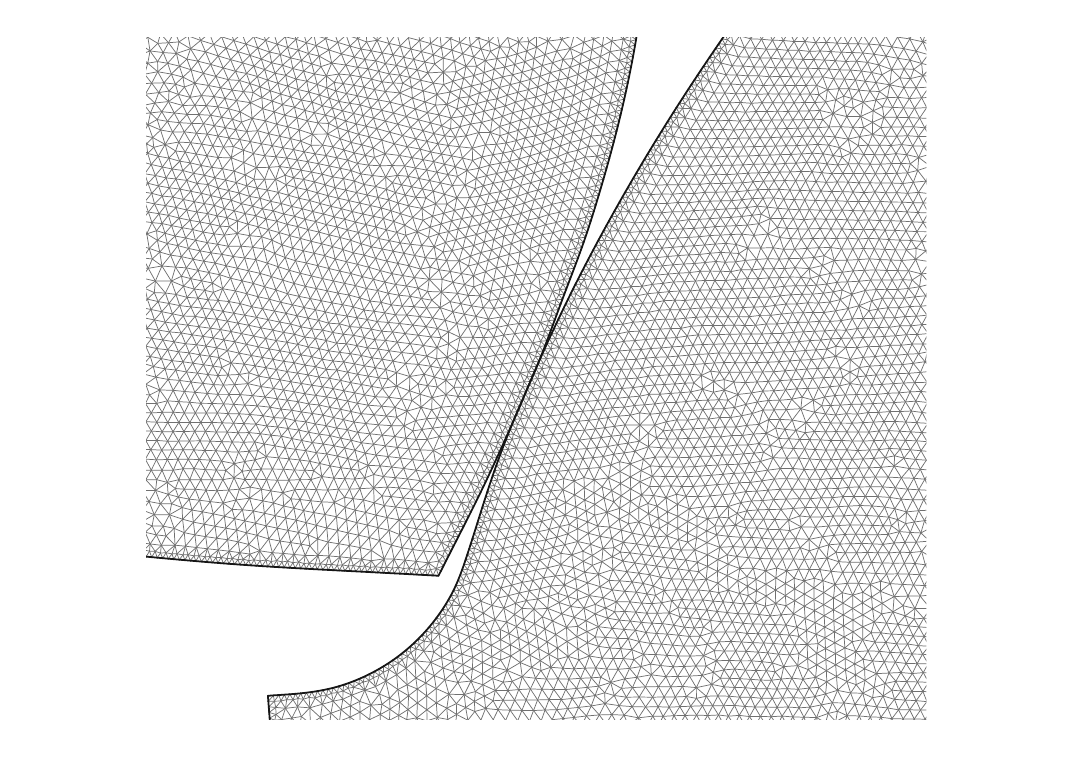}
        &
        \includegraphics[
            width=0.285\textwidth
        ]{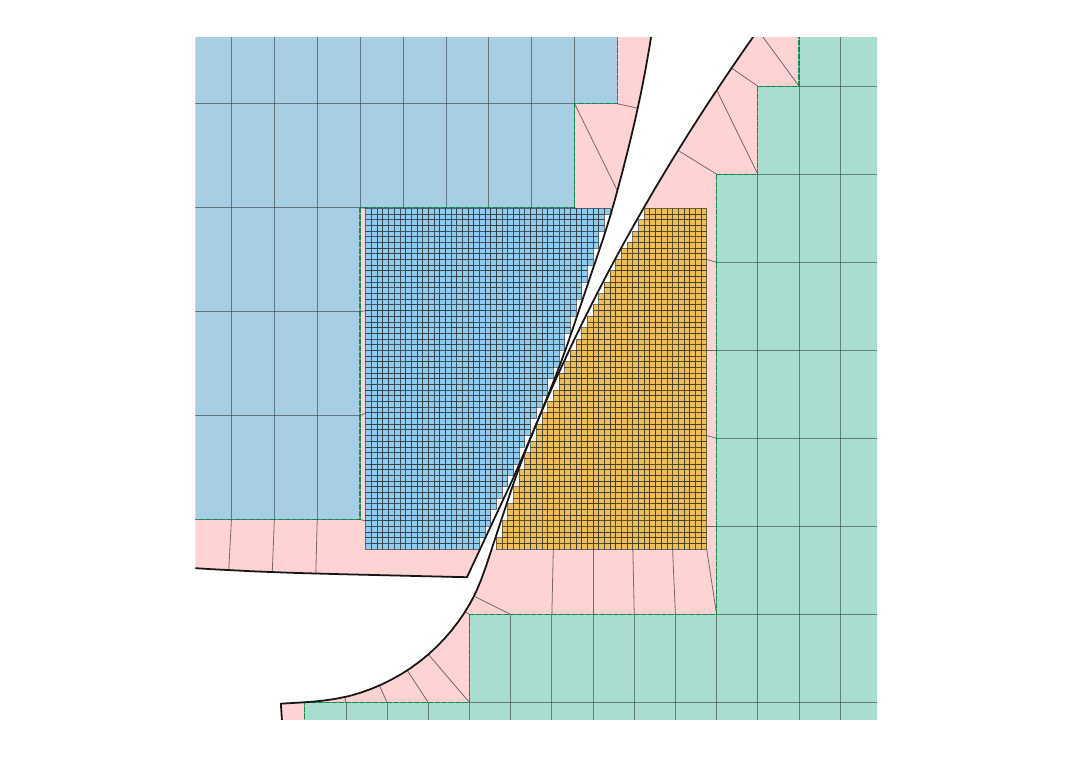}
        &
        \includegraphics[
            width=0.285\textwidth
        ]{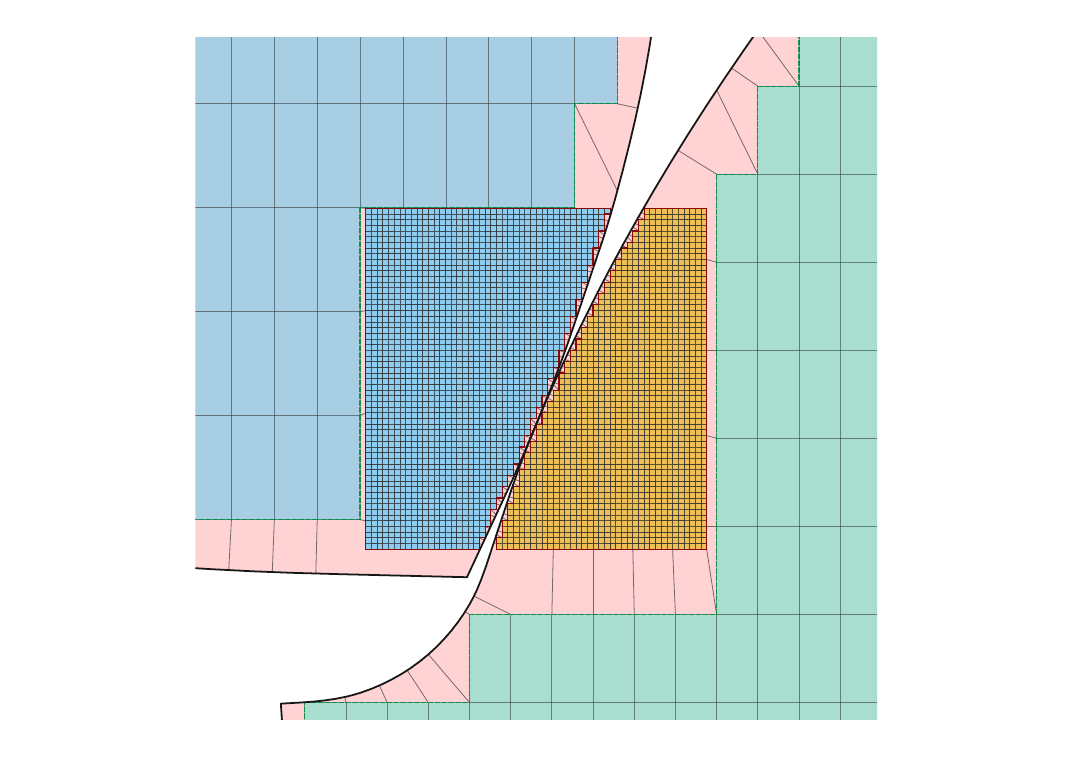}
        \\[1pt]

        \rotatebox{90}{\small $\sigma_{nn}$}
        &
        \includegraphics[
            width=0.285\textwidth
        ]{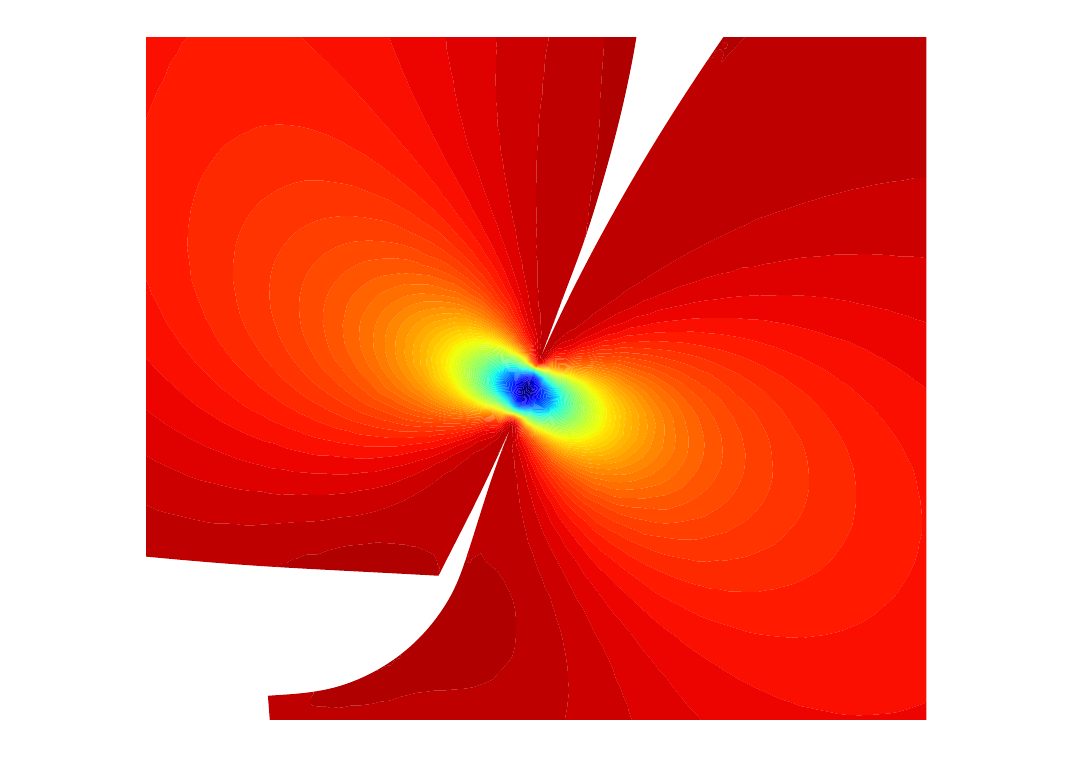}
        &
        \includegraphics[
            width=0.285\textwidth
        ]{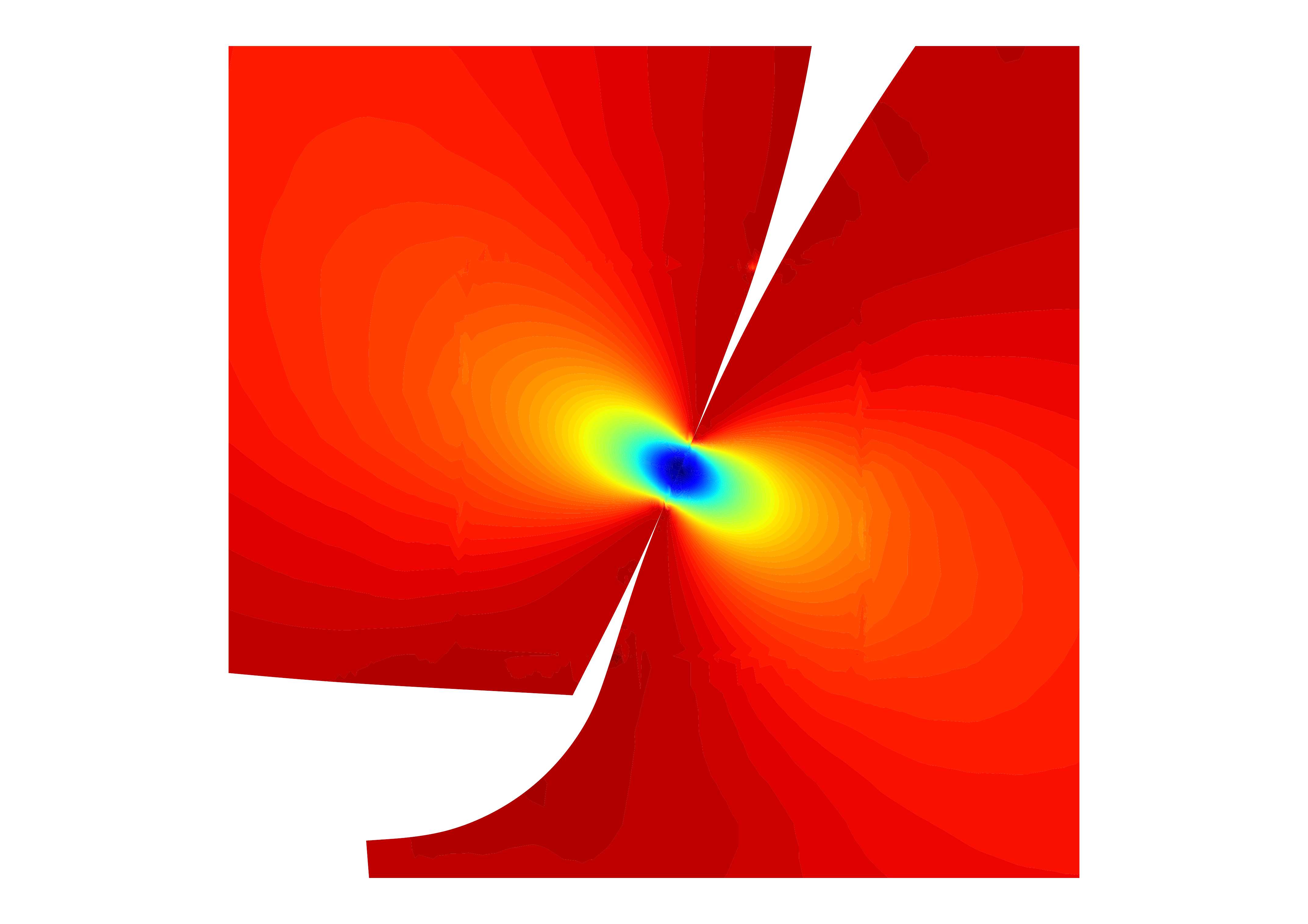}
        &
        \includegraphics[
            width=0.285\textwidth
        ]{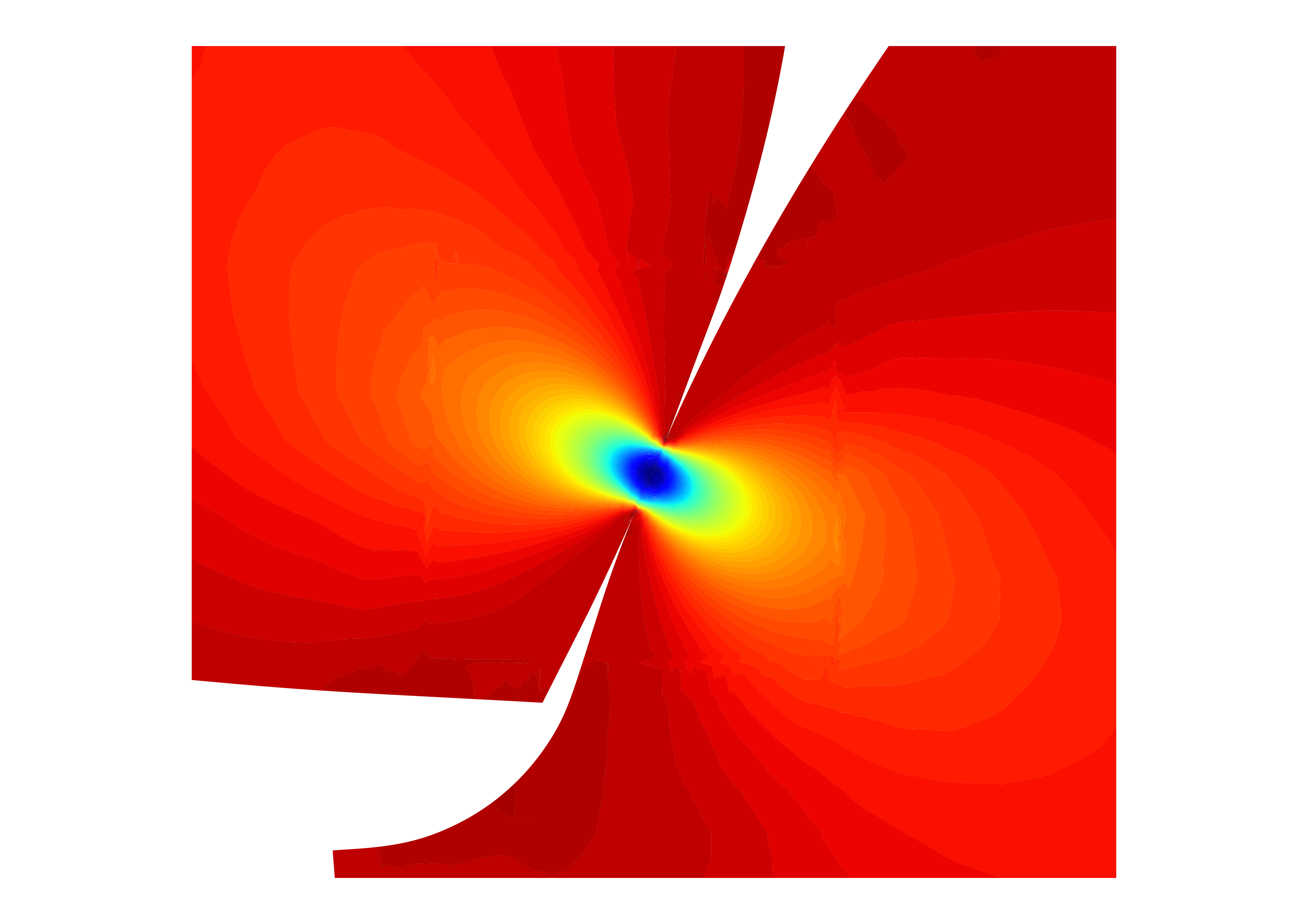}
        \\[-4pt]

        &
        \multicolumn{3}{c}{
            \sigmaNNGearColorbar
        }

    \end{tabular}

    \caption{
        Local comparison of the contact-region discretization and of the
        normal contact stress for the selected gear--pinion tooth pair.
        From left to right, the columns report the body-fitted FEM solution,
        the immersed SBM solution, and the immersed Gap--SBM solution.
        The top row shows the corresponding local discretizations in the
        vicinity of the contact zone, while the bottom row reports the
        corresponding normal stress $\sigma_{nn}$ using a common color scale.
        The FEM and immersed discretizations employ approximately the same
        local mesh size at the contact region
        ($h_{\mathrm{loc}}\approx 0.05\,\mathrm{mm}$).
        For the immersed discretization, quadratic B-splines are used both in
        the refined patch and in the surrounding region
        ($p_{\mathrm{f}}=p_{\mathrm{c}}=2$).
        In the immersed discretizations, the pink regions identify the
        Gap--SBM integration regions associated with the multipatch coupling
        and with the Gap--SBM contact treatment.
    }
    \label{fig:gear_pinion_local_contact_comparison}

\end{figure*}

Figure~\ref{fig:gear_pinion_local_contact_comparison} shows that the
compressive normal stress is strongly localized around the contact
region for all three discretizations. Despite the different
geometrical representations of the interface, FEM, SBM, and
Gap--SBM reproduce the same principal features of the local response,
with only limited differences in the detailed stress distribution
close to the contact zone.

In the immersed discretizations, the highlighted gap-integration
regions originate from the Gap--SBM multipatch coupling and, for the
Gap--SBM contact formulation, from the reconstruction of the physical
contact interface. These regions participate fully in the numerical
integration and are shown explicitly here to illustrate the
multipatch construction.

For localized contact between two smooth elastic profiles, the
Hertzian solution provides an analytical estimate of the contact
pressure based on the local radii of curvature and the transmitted
normal force. Its application to gear-tooth contact has been
investigated by González-Pérez et
al.~\cite{gonzalez2011implementation}, among others, through
comparisons with finite element solutions.

The application of Hertzian theory to gear-tooth contact requires
particular consideration of the varying geometry of the contacting
flanks. As discussed by Bruzzone et
al.~\cite{bruzzone2021nonhertzian}, the curvature of involute tooth
profiles changes continuously along the contact path and may be
further affected by tooth deformation. Variations of the relative
curvature across the contact region may therefore produce
non-Hertzian and potentially asymmetric pressure distributions
\cite{beghini2004contact}. In addition, tooth deformation can displace
the effective contact region from the location predicted by the
undeformed geometry
\cite{bruzzone2021nonhertzian,sun2020contactmigration}.

To distinguish the effect of contact migration from the limitations of the
local Hertzian approximation, two Hertzian estimates are considered.

The initial estimate is constructed from the local curvatures of the
undeformed NURBS profiles at the initial tangency point, located approximately
at $(x,y)=(0.0,36.6)\,\mathrm{mm}$. The corresponding local radii of
curvature are
\[
    R_1^0 = 11.48\,\mathrm{mm},
    \qquad
    R_2^0 = 34.10\,\mathrm{mm}.
\]

To account for migration of the contact region under load, an updated local
Hertzian estimate is constructed independently for each load level. The
effective contact location is identified from the pressure centroid of the
refined body-fitted FEM solution on the deformed contact configuration.
Denoting by $q$ the local coordinate along the contact profile, the centroid
is evaluated as
\begin{equation}
    q_{\mathrm{FEM}}
    =
    \frac{
        \displaystyle\int_{\Gamma_C}
        q\,p_N^{\mathrm{FEM}}\,\mathrm{d}\Gamma
    }{
        \displaystyle\int_{\Gamma_C}
        p_N^{\mathrm{FEM}}\,\mathrm{d}\Gamma
    }.
    \label{eq:gear_fem_pressure_centroid}
\end{equation}
Here, \(p_N^{\mathrm{FEM}}\) denotes the compressive pressure obtained from the reconstructed FEM normal-stress profile.
The corresponding material point is then identified on the undeformed
geometry, where the local curvatures of the two NURBS profiles are evaluated.
Together with the prescribed normal line load
\begin{equation}
    P=\frac{F_N}{B},
\end{equation}
these curvatures define the load-dependent updated Hertzian estimate.

For the profile comparison, the coordinate $q$ is measured along the tangent
to the initial contact configuration, which is kept fixed for all load levels.

Only the effective contact location is extracted from the FEM solution.
The Hertzian contact half-width and maximum pressure are subsequently
determined from the local undeformed curvatures and the prescribed normal
load and are not fitted to the numerical pressure profile. For each load
level, the resulting Hertzian parameters are kept fixed for the comparison
with FEM, SBM, and Gap--SBM.

The updated construction accounts for migration of the contact region
along the original tooth profiles, but it does not reproduce the
variation of curvature throughout the complete active contact region
or the changes in surface curvature induced by deformation.
Accordingly, it is interpreted as a local analytical estimate,
particularly representative in the vicinity of the contact center,
rather than as an exact solution of the complete deformable
gear--pinion problem.
For the body-fitted FEM solution, the normal-stress profile is reconstructed from nodal stresses recovered in post-processing. The stress tensor is first averaged over the integration points of each element. At each master contact-boundary node, the recovered stress is then computed as an area-weighted average of the adjacent elements containing at least two master boundary nodes. The normal stress is obtained by projecting the recovered tensor onto the local normal of the deformed contact boundary, and the resulting nodal values are interpolated along the contact profile. For the two immersed formulations, the reconstruction procedure follows that introduced in the previous section.


\begin{figure*}[htb!]

    \captionsetup[subfigure]{
        font=small,
        justification=centering,
        singlelinecheck=true,
        skip=3pt
    }

    \centering

    \begin{subfigure}[t]{0.32\textwidth}
        \centering

        \includegraphics[
            width=\linewidth
        ]{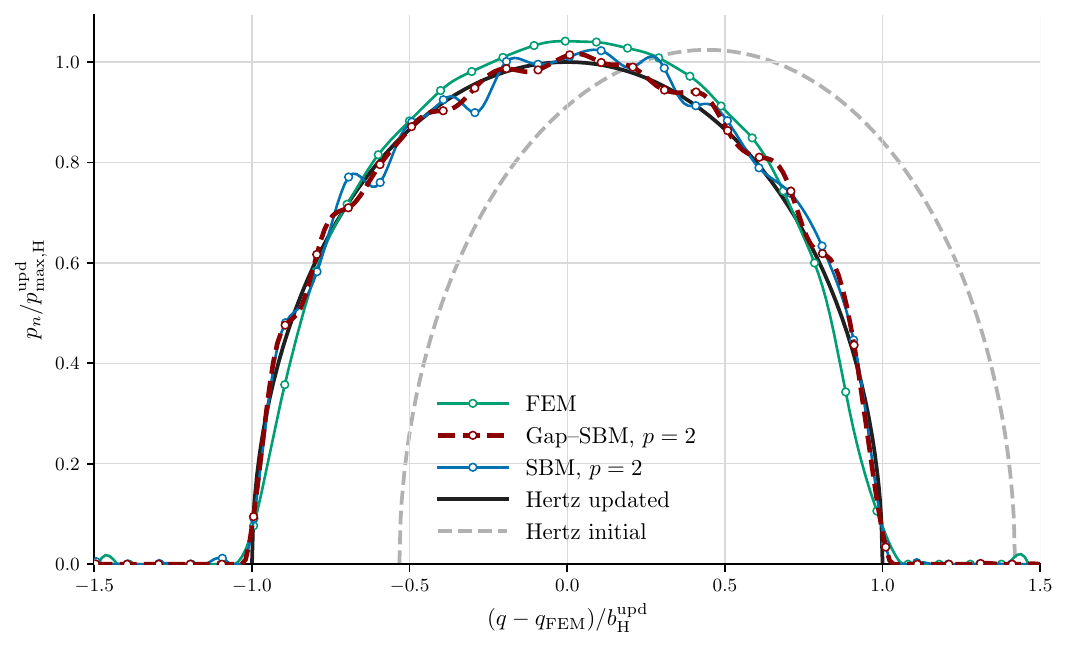}

        \caption{$M_p/10$}
        \label{fig:gear_pressure_profiles_10}

    \end{subfigure}
    \hfill
    \begin{subfigure}[t]{0.32\textwidth}
        \centering

        \includegraphics[
            width=\linewidth
        ]{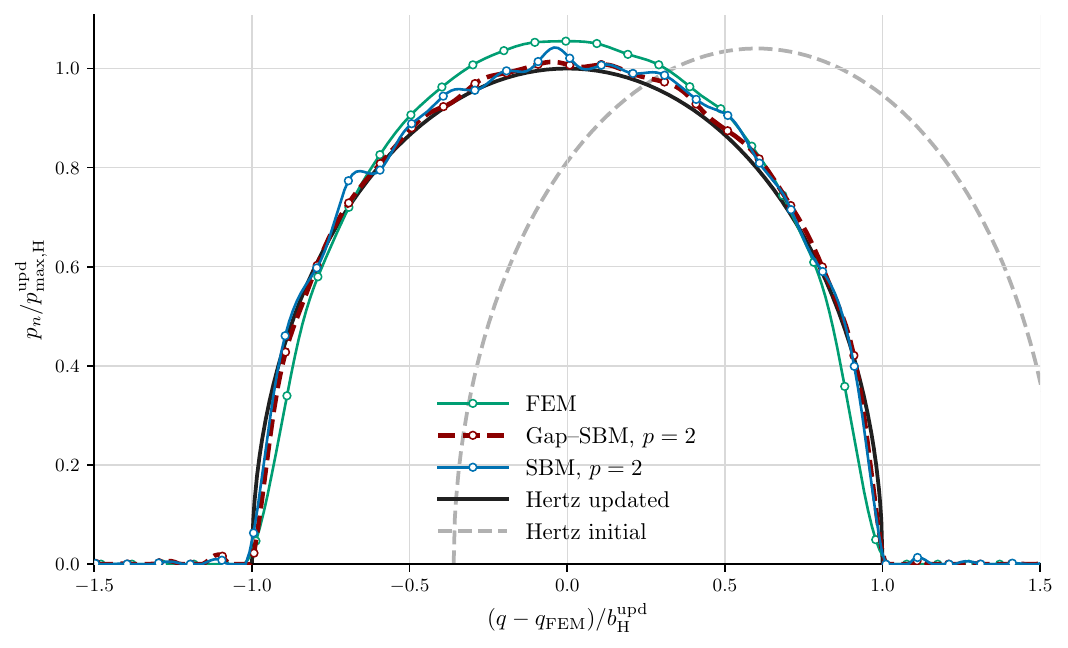}

        \caption{$M_p/5$}
        \label{fig:gear_pressure_profiles_5}

    \end{subfigure}
    \hfill
    \begin{subfigure}[t]{0.32\textwidth}
        \centering

        \includegraphics[
            width=\linewidth
        ]{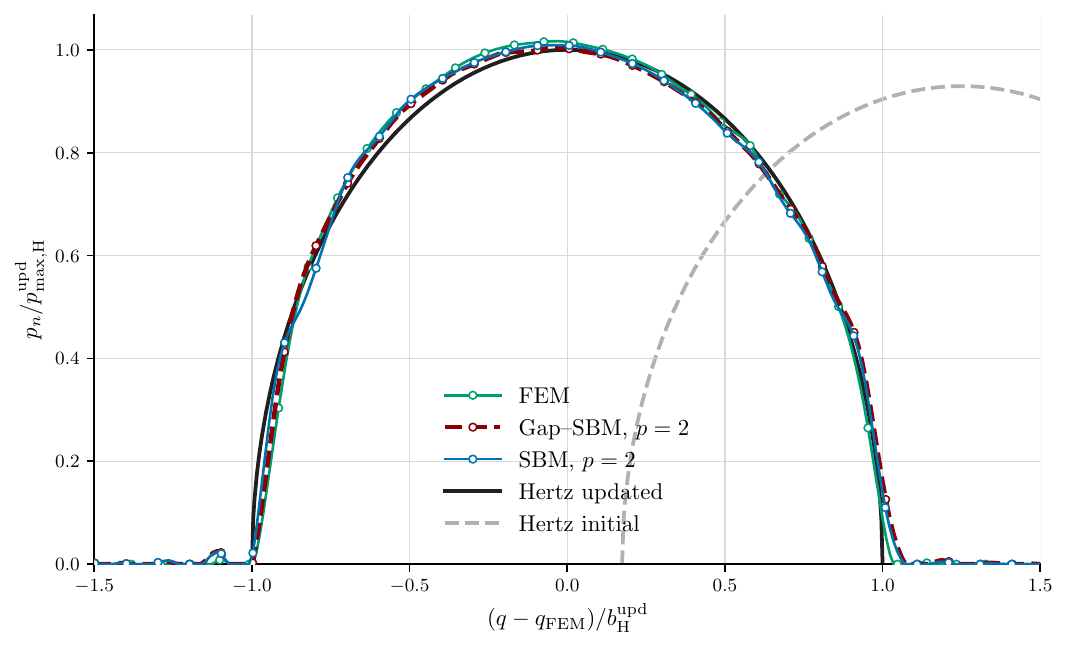}

        \caption{$M_p$}
        \label{fig:gear_pressure_profiles_full}

    \end{subfigure}

    \caption{
        Comparison of the normal contact-pressure profiles obtained
        with body-fitted FEM, SBM, and Gap--SBM for three applied
        torque levels.
        The immersed formulations employ quadratic B-splines
        ($p=2$), and all discretizations use a comparable local
        mesh size of approximately
        $h_{\mathrm{loc}}=6.25\times10^{-3}\,\mathrm{mm}$.
        Two Hertzian estimates are shown: the initial estimate,
        constructed at the initial tangency point, and the
        FEM-informed estimate, updated using the effective contact
        location identified in the refined FEM solution.
        The updated Hertzian contact half-widths are
        $b_H^{\mathrm{upd}}=0.0889$, $0.127$, and
        $0.255\,\mathrm{mm}$ for panels (a)--(c), respectively,
        with corresponding peak pressures
        $p_{\max,H}^{\mathrm{upd}}=565$, $787$, and
        $1970\,\mathrm{MPa}$.
        The contact coordinate is measured relative to the
        FEM-identified contact center and normalized by
        $b_H^{\mathrm{upd}}$, while the pressure is normalized
        by $p_{\max,H}^{\mathrm{upd}}$.
    }
    \label{fig:gear_pressure_profiles}

\end{figure*}

\begin{table}[htb!]
\centering
\caption{Local geometrical and Hertzian parameters used for the updated
Hertz comparison.}
\label{tab:gear_updated_hertz_parameters}
\begin{tabular}{lcccc}
\hline
Load &
$R_1^{\mathrm{upd}}$ [mm] &
$R_2^{\mathrm{upd}}$ [mm] &
$b_H^{\mathrm{upd}}$ [mm] &
$p_{\max,H}^{\mathrm{upd}}$ [MPa]
\\
\hline
$M_p/10$ & 11.916 & 36.943 & 0.0889 & 565.7 \\
$M_p/5$  & 12.359 & 37.514 & 0.1277 & 787.5 \\
$M_p$    & 16.272 & 13.636 & 0.2551 & 1971.2 \\
\hline
\end{tabular}
\end{table}
Figure~\ref{fig:gear_pressure_profiles} compares the normal
contact-pressure distributions at the three applied torque levels.
The Hertzian estimate constructed at the initial tangency point
exhibits a noticeable displacement with respect to the numerical
contact region. Updating the effective contact location and the
corresponding local curvatures substantially improves the agreement,
and the resulting Hertzian estimate closely reproduces both the
maximum pressure and the contact width for all three load levels.
As shown in Table~\ref{tab:gear_updated_hertz_parameters}, the effect of this update is most pronounced at the nominal load,
where the change in the local tooth-flank curvatures reduces the
equivalent radius with respect to the initial-contact estimate,
resulting in a narrower Hertzian contact region and a higher maximum
pressure. At the reduced load levels, the curvature correction is
considerably smaller.

At the reduced loads, the numerical pressure distributions are nearly
symmetric and almost coincide with the updated Hertzian profiles.
At the nominal load, FEM, SBM, and Gap--SBM exhibit a slight
asymmetry, whereas the Hertzian profile remains symmetric by
construction. Nevertheless, the agreement remains very close,
including in terms of both peak pressure and contact width.
The small residual difference in shape is consistent with the larger
portion of the tooth flanks sampled by the wider contact region and
with the corresponding variation of the local osculating curvatures.

The FEM, SBM, and Gap--SBM solutions themselves remain close at all
three load levels. At comparable local resolution, the FEM pressure
profiles show a somewhat larger deviation from the updated Hertzian
estimate than the immersed solutions. Since the Hertzian estimate is
not an exact solution of the deformable gear--pinion problem, this
difference is not interpreted as a direct measure of numerical
accuracy. The numerical formulations are therefore assessed further
through mesh refinement and displacement-based comparisons.

The apparent quality of the numerical pressure profiles must also be
interpreted in relation to the effective resolution of the active
contact region. For the quantitative comparison,
\[
h_{\mathrm{loc}}
\simeq
6.25\times10^{-3}\,\mathrm{mm},
\]
whereas the updated Hertzian half-widths are
$0.0889$, $0.127$, and $0.255\,\mathrm{mm}$ for
$M_p/10$, $M_p/5$, and $M_p$, respectively. Hence,
\[
\frac{b_H^{\mathrm{upd}}}{h_{\mathrm{loc}}}
\simeq
14,\;20,\;41.
\]
The contact half-width at the nominal load therefore spans
approximately 41 local element sizes, compared with only about 14 at
the lowest load.
The nominal-load pressure distribution is consequently resolved by
substantially more elements, providing a reasonable explanation for the
smoother profiles and the particularly close agreement among the numerical
formulations in that case.


To complement the pressure-profile comparison, the maximum contact pressure
and contact half-width are compared quantitatively with the updated Hertzian
estimate. Since the latter is not an exact solution of the deformable
gear--pinion problem, the corresponding quantities are expressed as relative
differences rather than errors:
\begin{equation}
    \Delta p_{\max}
    =
    \frac{
        \left|
            p_{\max,h}
            -
            p_{\max,\mathrm H}^{\mathrm{upd}}
        \right|
    }{
        p_{\max,\mathrm H}^{\mathrm{upd}}
    },
    \qquad
    \Delta b
    =
    \frac{
        \left|
            b_h
            -
            b_{\mathrm H}^{\mathrm{upd}}
        \right|
    }{
        b_{\mathrm H}^{\mathrm{upd}}
    }.
    \label{eq:gear_hertz_relative_differences}
\end{equation}

Here, $p_{\max,h}$ denotes the maximum of the reconstructed numerical pressure profile within the discrete active contact interval. The numerical contact half-width \(b_h\) is evaluated using the zero-crossing interpolation procedure introduced in Sec.~\ref{subsec:hertz_contact}.

\begin{table*}[htb!]
    \centering
    \caption{
        Relative differences in maximum contact pressure and contact
        half-width with respect to the updated Hertzian estimate for the
        three applied load levels. The Hertzian values are used as a local
        analytical comparison and not as an exact reference solution of the
        gear--pinion problem.
    }
    \label{tab:gear_hertz_summary}

    \begin{tabular}{l cc cc cc}
        \toprule
        & \multicolumn{2}{c}{$M_p/10$}
        & \multicolumn{2}{c}{$M_p/5$}
        & \multicolumn{2}{c}{$M_p$} \\
        \cmidrule(lr){2-3}
        \cmidrule(lr){4-5}
        \cmidrule(lr){6-7}

        Method
        & $\Delta p_{\max}$ [\%]
        & $\Delta b$ [\%]
        & $\Delta p_{\max}$ [\%]
        & $\Delta b$ [\%]
        & $\Delta p_{\max}$ [\%]
        & $\Delta b$ [\%]
        \\
        \midrule

        FEM              & 4.14 & 6.11 & 5.52 & 1.78 & 1.54 & 0.70 \\
        Gap--SBM, $p=1$  & 4.25 & 2.11 & 2.13 & 1.97 & 0.71 & 0.78 \\
        Gap--SBM, $p=2$  & 1.36 & 0.71 & 0.74 & 0.79 & 0.22 & 0.35 \\
        SBM, $p=1$       & 2.06 & 5.02 & 1.06 & 1.21 & 0.66 & 2.61 \\
        SBM, $p=2$       & 1.03 & 1.17 & 2.66 & 1.18 & 0.27 & 1.20 \\

        \bottomrule
    \end{tabular}
\end{table*}

Table~\ref{tab:gear_hertz_summary} confirms that all numerical approaches
predict local contact characteristics close to those obtained from the
updated Hertzian construction. Over the complete load range,
$\Delta p_{\max}$ remains below approximately $5.5\%$, while
$\Delta b$ remains below approximately $6.1\%$.
The quadratic Gap--SBM discretization provides the most uniform agreement
with the updated Hertzian estimate, with differences below approximately
$1.4\%$ in the pressure peak and $0.8\%$ in the contact half-width for all
three loads. The quadratic SBM results are similarly close, while somewhat
larger variations in the predicted contact width are observed for the linear
SBM discretization.

These differences are not interpreted as direct measures of numerical
accuracy, since the updated Hertzian solution remains a local analytical
approximation. Rather, they show that FEM, SBM, and Gap--SBM predict
comparable values of the principal local contact quantities over the full
range of applied loads.


To assess the numerical behavior independently of the local Hertzian
approximation, a self-convergence analysis is performed on the displacement
field. For two successive discretizations characterized by mesh sizes $h$
and $h/2$, the relative displacement differences are defined as
\begin{equation}
    \eta_u^{L^2}(h)
    =
    \frac{
        \left\|
            \mathbf{u}_h-\mathbf{u}_{h/2}
        \right\|_{L^2(\Omega_h^\cap)}
    }{
        \left\|
            \mathbf{u}_{h/2}
        \right\|_{L^2(\Omega_h^\cap)}
    },
    \qquad
    \eta_u^{H^1}(h)
    =
    \frac{
        \left|
            \mathbf{u}_h-\mathbf{u}_{h/2}
        \right|_{H^1(\Omega_h^\cap)}
    }{
        \left|
            \mathbf{u}_{h/2}
        \right|_{H^1(\Omega_h^\cap)}
    },
    \label{eq:gear_displacement_self_convergence}
\end{equation}
where $\Omega_h^\cap$ denotes the domain common to the two successive
discretizations and the $H^1$ seminorm is defined as
\begin{equation}
    \left|\mathbf{v}\right|_{H^1(\Omega_h^\cap)}
    =
    \left(
        \int_{\Omega_h^\cap}
        \nabla\mathbf{v}:\nabla\mathbf{v}\,
        \mathrm{d}\Omega
    \right)^{1/2}.
    \label{eq:gear_h1_seminorm}
\end{equation}
For the immersed formulations, $\Omega_h^\cap$ corresponds to the
intersection of the active knot spans of the two refinement levels.
The solutions are evaluated directly over this common domain, without
introducing any transfer or interpolation operator between the two discrete
spaces. The same measures are evaluated independently for FEM, SBM, and
Gap--SBM, using the finer solution of each pair for normalization.

It is important to emphasize that
Eq.~\eqref{eq:gear_displacement_self_convergence} defines a
\emph{self-convergence} measure and not an error with respect to an exact
solution. Moreover, for the immersed formulations the surrogate geometry
changes under refinement and, consequently, the common integration domain
$\Omega_h^\cap$ is itself mesh dependent. The slopes extracted from these
curves are therefore interpreted only as observed self-convergence behavior
and not as theoretical convergence orders.

The enforcement of the unilateral contact constraint is examined
independently through the maximum normal overlap, using the same definition
introduced in Eq.~\eqref{eq:hertz_max_penetration}.


\begin{figure*}[t]

    \captionsetup[subfigure]{
        font=small,
        justification=centering,
        singlelinecheck=true,
        skip=3pt
    }

    \centering

    \begin{subfigure}[t]{0.32\textwidth}
        \centering
        \includegraphics[
            width=\linewidth
        ]{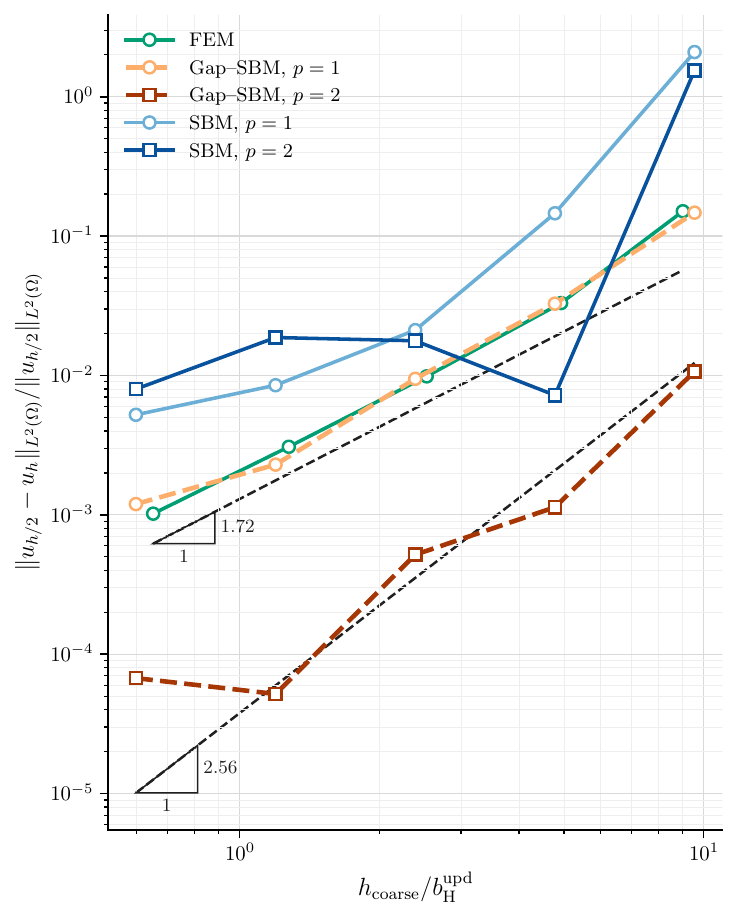}
        \caption{
            Displacement self-convergence in $L^2$.
        }
        \label{fig:gear_self_convergence_l2}
    \end{subfigure}
    \hfill
    \begin{subfigure}[t]{0.32\textwidth}
        \centering
        \includegraphics[
            width=\linewidth
        ]{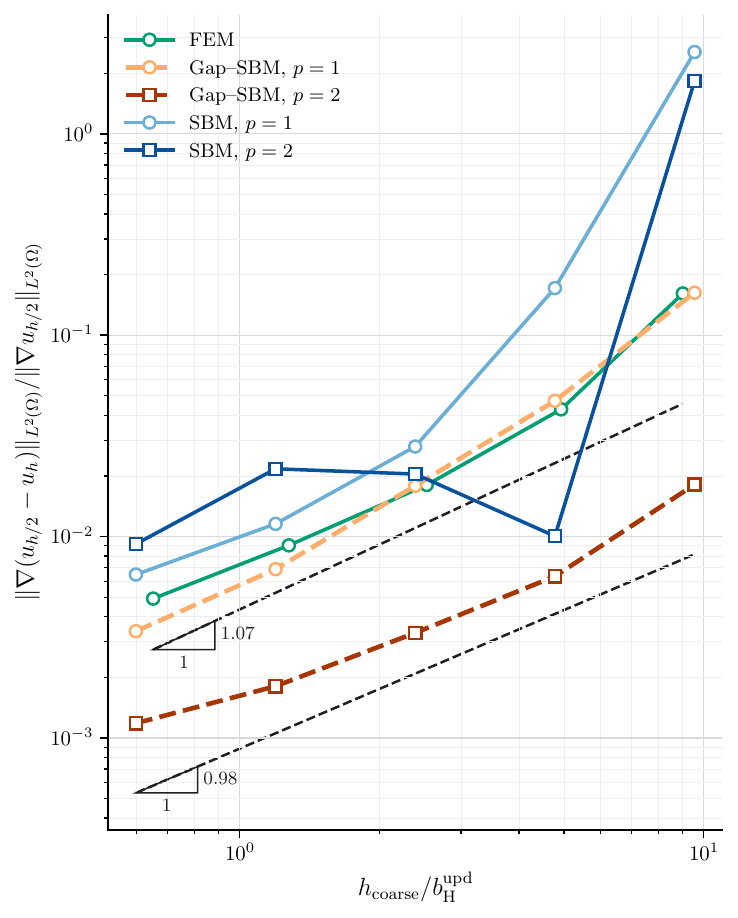}
        \caption{
            Displacement self-convergence in the $H^1$ seminorm.
        }
        \label{fig:gear_self_convergence_h1}
    \end{subfigure}
    \hfill
    \begin{subfigure}[t]{0.32\textwidth}
        \centering
        \includegraphics[
            width=\linewidth
        ]{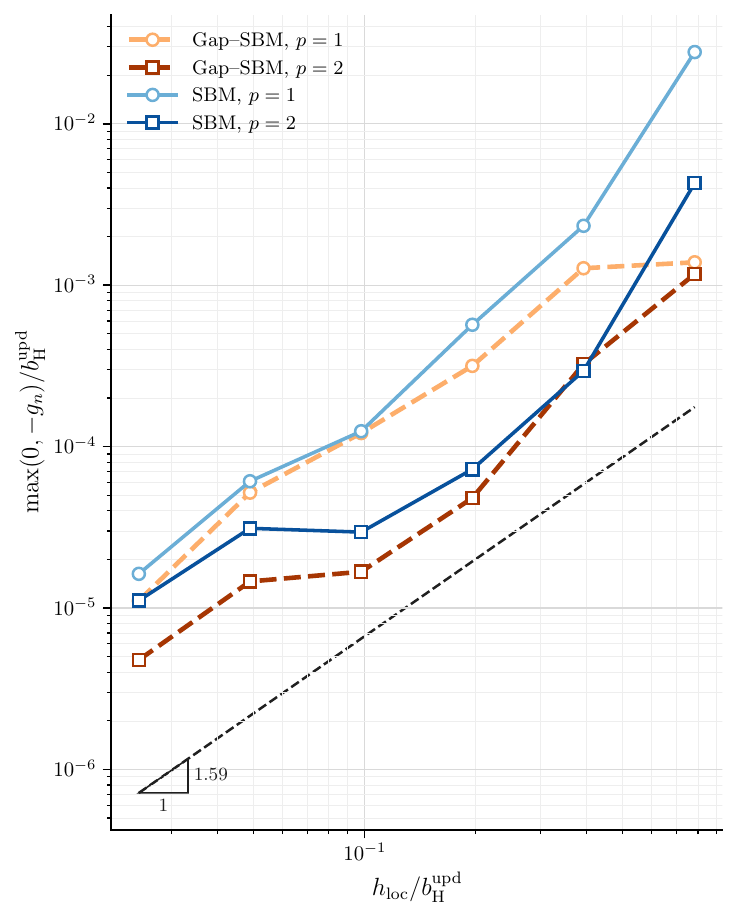}
        \caption{
            Maximum normal overlap.
        }
        \label{fig:gear_max_overlap}
    \end{subfigure}

    \caption{
        Mesh-refinement behavior for the gear--pinion problem at the nominal
        applied torque $M_p$.
        Panels~\subref{fig:gear_self_convergence_l2} and
        \subref{fig:gear_self_convergence_h1} report the relative displacement
        differences between successive refinement levels, measured in the
        $L^2$ norm and the $H^1$ seminorm, respectively.
        Panel~\subref{fig:gear_max_overlap} shows the maximum normal overlap,
        normalized by the updated Hertzian contact half-width
        $b_{\mathrm H}^{\mathrm{upd}}$, for the SBM and Gap--SBM contact
        formulations.
        Linear ($p=1$) and quadratic ($p=2$) spline discretizations are
        considered for the immersed formulations.
        The indicated slopes characterize the observed behavior over the
        corresponding refinement ranges and are not interpreted as
        theoretical convergence orders.
    }
    \label{fig:gear_contact_convergence}

\end{figure*}

At the nominal load,
Fig.~\ref{fig:gear_contact_convergence} shows that the FEM and Gap--SBM
displacement sequences exhibit a particularly regular self-convergence
behavior. For the linear Gap--SBM discretization, the displacement
self-differences are close to those obtained using the body-fitted FEM
in both the $L^2$ norm and the $H^1$ seminorm. The observed slopes
for Gap--SBM with $p=1$ are approximately $1.72$ in $L^2$ and $1.07$
in the $H^1$ seminorm.

Increasing the spline degree to $p=2$ substantially reduces the
displacement self-differences, with the most pronounced improvement
observed in the $L^2$ measure. The corresponding observed slopes
are approximately $2.56$ in $L^2$ and $0.98$ in the $H^1$ seminorm.
Thus, while the quadratic approximation yields smaller differences
between successive displacement fields and their gradients, the
$H^1$-seminorm results do not exhibit an increased self-convergence
rate over the investigated refinement range.

The SBM displacement self-differences are generally larger and exhibit a less
regular evolution under refinement, particularly for the quadratic
discretization. This behavior should not, however, be interpreted as a loss
of convergence of the contact solution itself. In contrast to the
Gap--SBM reconstruction, the surrogate domain of the refined patch and its boundary vary directly
with the active background discretization in the standard SBM. Since the
self-difference is evaluated only over the domain common to two successive
meshes, changes in the surrogate geometry can contribute to the variability
of the measured pairwise differences.

A more direct assessment of the enforcement of the contact constraint is
provided by the maximum normal overlap in
Fig.~\ref{fig:gear_max_overlap}. For both SBM and Gap--SBM, and for both
polynomial degrees, the overlap decreases systematically as the local
contact mesh is refined. The two formulations exhibit closely comparable
behavior, with the quadratic discretizations generally yielding smaller
overlaps. This result provides the clearest indication that the unilateral
contact condition is progressively enforced under refinement, independently
of the different behavior observed in the displacement self-convergence
curves.

The body-fitted FEM overlap is not included in this comparison because its
frictionless Augmented Lagrangian formulation enforces the normal-gap
constraint through a different mechanism, so that the resulting overlap
measure is not directly comparable with that of the SBM and Gap--SBM
formulations.

As a final cross-comparison, the displacement fields on the finest nominal-load
discretizations were also compared directly between the body-fitted FEM
solution and each immersed solution. The relative differences remain below
$0.5\%$ in both the $L^2$ and $H^1$ norms for all immersed configurations.
Together with the systematic decrease of the maximum overlap and the close
agreement in pressure peak and contact half-width reported in
Table~\ref{tab:gear_hertz_summary}, this indicates that the different
discretizations approach closely comparable mechanical solutions despite
their distinct geometrical representations and contact-enforcement
strategies.

Taken together, the global displacement fields, local stress distributions,
contact-pressure profiles, Hertzian comparisons, and refinement results show
that both immersed contact formulations reproduce the principal mechanical
features of the body-fitted solution while retaining the flexibility of
localized non-matching multipatch discretizations.
At the nominal load, the slight asymmetry of the numerical pressure
distribution further reflects the influence of the varying tooth-flank
curvature beyond the strictly local Hertzian approximation.

\section{Conclusions}
\label{sec:conclusions}

\definecolor{revisionBlue}{HTML}{2058A5}
\definecolor{revisionGreen}{HTML}{16734B}
\definecolor{revisionOrange}{HTML}{B05A16}

This work develops immersed isogeometric formulations for frictionless
contact between elastic bodies represented by independent, non-matching
spline discretizations. Two contact treatments are formulated within
a common framework, based on the Shifted Boundary Method (SBM)
and the Gap-Shifted Boundary Method (Gap--SBM).
The interacting bodies may employ independent background meshes, active
domains, surrogate boundaries, mesh resolutions, and polynomial degrees,
without requiring a common computational contact interface.
A biased one-pass master--slave formulation with
segmentation-based mortar integration and Nitsche enforcement provides the
common contact framework used for both immersed geometrical treatments.

The contact patch tests highlighted the role of the geometrical representation
of the immersed interface.
The rotated contact patch test highlighted the sensitivity of the SBM formulation to the adopted surrogate-to-physical boundary mapping near mixed-boundary corners. The standard closest-point projection resulted in incomplete traction transfer and a loss of patch-test exactness, whereas an alternative boundary assignment recovered the uniform stress state to numerical precision. However, this result relies on the particular constant-stress configuration and does not represent a general solution to the mapping ambiguity. The Gap–SBM achieved comparable accuracy through direct reconstruction of the physical interface, without requiring this mapping correction.

For the smooth Hertzian benchmark, both SBM and Gap--SBM progressively recover
the analytical pressure distribution and show comparable overall convergence
behavior.
Increasing the spline degree from $p=1$ to $p=2$ improves the pressure peak
and the smooth interior of the contact-pressure profile, although the
reduction in the global $L^2(\Gamma_C)$ normal-stress error is more moderate
due to the reduced regularity at the contact edges.

The Gap--SBM multipatch construction was further extended to a box-localized
refinement strategy in which the fine spline discretization is generated only
inside prescribed regions surrounding the contact zone.
Both boundary-oriented and box-localized refinement reproduced the contact
response obtained with uniform refinement while requiring substantially fewer
global degrees of freedom.
The box-localized strategy achieved a reduction of approximately $95.5\%$
in the total number of degrees of freedom.
The results also showed that local contact accuracy is primarily governed
by the resolution near contact, whereas the global displacement field is
more sensitive to the approximation order in the surrounding bulk.
Increasing the coarse-patch degree from $p_c=1$ to $p_c=2$, with $p_f=2$,
reduced the displacement difference relative to the uniformly refined
reference by factors of approximately $2.5$--$5.9$, with only a
$1$--$1.6\%$ increase in degrees of freedom.

The gear--pinion example confirmed that the same immersed framework can treat
deformable contact with spatially varying curvature and strongly localized
stresses.
Body-fitted FEM, SBM, and Gap--SBM produced closely comparable
displacement and contact-pressure responses over the investigated load range,
and the maximum normal overlap decreased systematically under refinement
for both immersed formulations.
The Gap--SBM also exhibited more regular displacement self-convergence
behavior, particularly in the $L^2$ measure for quadratic splines.
However, these mesh-dependent self-convergence measures do not establish
asymptotic convergence orders, and no corresponding improvement of the
observed $H^1$ self-convergence rate was found.
On the finest nominal-load discretizations, the immersed
displacement fields differed from the body-fitted FEM solution by less than
$0.5\%$ in the reported $L^2$ and $H^1$ measures.

Overall, the results demonstrate the potential of immersed isogeometric
contact formulations combined with localized Gap--SBM multipatch coupling.
The Gap--SBM provides both an accurate reconstruction of the physical
contact interface and the flexibility to introduce independent spline
discretizations with localized refinement.
Future work will address three-dimensional contact, adaptive placement of
the local refinement regions as the active contact zone evolves, and
finite-deformation and frictional contact.

\section*{CRediT authorship contribution statement}
\textbf{Andrea Gorgi:} Software, Validation, Investigation, Conceptualization, Writing - Original Draft, Visualization. 
\textbf{Kangan Li:} Conceptualization, Writing - Review \& Editing. 
\noindent \textbf{Nicol\`o Antonelli:} Software, Writing - Review \& Editing. 
\textbf{Alejandro Cornejo:} Writing - Review \& Editing, Supervision.
\textbf{Riccardo Rossi:} Conceptualization, Writing - Review \& Editing, Supervision, Funding acquisition.
\textbf{Guglielmo Scovazzi:} Writing - Review \& Editing.

\section*{Declaration of competing interest}
\noindent The authors declare that they have no known competing financial interests or personal relationships that could have appeared to influence the work reported in this paper.

\section*{Declaration of generative AI and AI-assisted technologies in the manuscript preparation process}
During the preparation of this manuscript, the authors used ChatGPT (OpenAI) to assist with language editing and improving the clarity and readability of the text. After using this tool, the authors reviewed and edited the content as needed and take full responsibility for the content of the published article.

\section*{Data availability}
\noindent Data will be made available on request.

\section*{Acknowledgments}

\noindent The authors would like to thank Thomas Lillieskold for his careful reading
of the manuscript and for helpful comments on its presentation and graphical
content.

\noindent The authors gratefully acknowledge the Design for IGA-type discretization workflows (GECKO) project.
The Design for IGA-type discretization workflows has received funding from the European Union's Horizon Europe research and Innovation programme under grant agreement No 101073106 Call: HORIZON-MSCA-2021-DN-01.

\noindent This research is partly supported by the European High-Performance Computing Joint Undertaking (JU) through the project eFlows4HPC (grant agreement No 955558).
The JU receives support from the European Union Horizon 2020 research and innovation program and Spain, Germany, France, Italy, Poland, Switzerland, Norway.
The R\&D project PCI2021-121944, financed by MCIN/AEI/10.13039/501100011033 and by the ``European Union NextGenerationEU/PRTR'' is also acknowledged.

\noindent Riccardo Rossi acknowledges the research project TED2021-130471B-I00, financed by MICIU/ AEI /10.13039/501100011033 and by the ``European Union Next GenerationEU/ PRTR''.

Alejandro Cornejo is a Serra Húnter fellow.
GS has been partly supported by the National Science Foundation, under the grant DMS 2409919 (Computational Mathematics Program, Division of Mathematical Sciences).
\bibliographystyle{elsarticle-num} 
\bibliography{REFERENCES}

@article{dadvand2010object,
  title={An object-oriented environment for developing finite element codes for multi-disciplinary applications},
  author={Dadvand, Pooyan and Rossi, Riccardo and O{\~n}ate, Eugenio},
  journal={Archives of computational methods in engineering},
  volume={17},
  number={3},
  pages={253--297},
  year={2010},
  publisher={Springer}
}

@article{dadvand2013migration,
  title={Migration of a generic multi-physics framework to HPC environments},
  author={Dadvand, Pooyan and Rossi, Riccardo and Gil, Marisa and Martorell, Xavier and Cotela, Jordi and Juanpere, Estanislao and Idelsohn, Sergio R and O{\~n}ate, Eugenio},
  journal={Computers \& Fluids},
  volume={80},
  pages={301--309},
  year={2013},
  publisher={Elsevier}
}

@article{seitz2016isogeometric,
  author  = {Seitz, Alexander and Farah, Philipp and
             Kremheller, Johannes and Wohlmuth, Barbara I. and
             Wall, Wolfgang A. and Popp, Alexander},
  title   = {Isogeometric dual mortar methods for computational
             contact mechanics},
  journal = {Computer Methods in Applied Mechanics and Engineering},
  volume  = {301},
  pages   = {259--280},
  year    = {2016},
  doi     = {10.1016/j.cma.2015.12.018}
}

@article{popp2014dual,
  author  = {Popp, Alexander and Wall, Wolfgang A.},
  title   = {Dual mortar methods for computational contact mechanics
             -- overview and recent developments},
  journal = {GAMM-Mitteilungen},
  volume  = {37},
  number  = {1},
  pages   = {66--84},
  year    = {2014},
  doi     = {10.1002/gamm.201410004}
}

@article{farah2015segment,
  author  = {Farah, Philipp and Popp, Alexander and Wall, Wolfgang A.},
  title   = {Segment-based vs. element-based integration for mortar
             methods in computational contact mechanics},
  journal = {Computational Mechanics},
  volume  = {55},
  number  = {1},
  pages   = {209--228},
  year    = {2015},
  doi     = {10.1007/s00466-014-1093-2}
}

@article{annavarapu2014nitsche,
  author  = {Annavarapu, Chandrasekhar and Hautefeuille, Martin
             and Dolbow, John E.},
  title   = {A {Nitsche} stabilized finite element method for frictional
             sliding on embedded interfaces. Part I: Single interface},
  journal = {Computer Methods in Applied Mechanics and Engineering},
  volume  = {268},
  pages   = {417--436},
  year    = {2014},
  doi     = {10.1016/j.cma.2013.09.002}
}

@article{brivadis2015isogeometric,
  author  = {Brivadis, Ericka and Buffa, Annalisa and
             Wohlmuth, Barbara and Wunderlich, Linus},
  title   = {Isogeometric mortar methods},
  journal = {Computer Methods in Applied Mechanics and Engineering},
  volume  = {284},
  pages   = {292--319},
  year    = {2015},
  doi     = {10.1016/j.cma.2014.09.012}
}

@article{temizer2016hierarchical,
  author  = {Temizer, Ilker and Hesch, Christian},
  title   = {Hierarchical {NURBS} in frictionless contact},
  journal = {Computer Methods in Applied Mechanics and Engineering},
  volume  = {299},
  pages   = {161--186},
  year    = {2016},
  doi     = {10.1016/j.cma.2015.11.006}
}

@article{villeda2026embedded,
  title={An embedded mesh approach for isogeometric boundary layers in contact mechanics},
  author={Villeda, Eugenia Gabriela Loera and Steinbrecher, Ivo and Popp, Alexander},
  journal={Computer Methods in Applied Mechanics and Engineering},
  volume={461},
  pages={119207},
  year={2026},
  publisher={Elsevier}
}

@article{li2026gap,
  title={The Gap-Shifted Boundary Method for solid mechanics problems: Linear elasticity, hyperelasticity and elastoplasticity},
  author={Li, Kangan and Mittal, Tushar and Collins, J Haydel and Scovazzi, Guglielmo},
  journal={Computer Methods in Applied Mechanics and Engineering},
  volume={462},
  pages={119282},
  year={2026},
  publisher={Elsevier}
}

@article{collins2026gap,
  title={Gap-SBM: A new conceptualization of the shifted boundary method with optimal convergence for the Neumann and Dirichlet problems},
  author={Collins, J Haydel and Li, Kangan and Lozinski, Alexei and Scovazzi, Guglielmo},
  journal={Computer Methods in Applied Mechanics and Engineering},
  volume={453},
  pages={118793},
  year={2026},
  publisher={Elsevier}
}

@article{popp2009mortar,
  author  = {Popp, Alexander and Gee, Michael W. and Wall, Wolfgang A.},
  title   = {A finite deformation mortar contact formulation using a primal--dual active set strategy},
  journal = {International Journal for Numerical Methods in Engineering},
  volume  = {79},
  number  = {11},
  pages   = {1354--1391},
  year    = {2009},
  doi     = {10.1002/nme.2614}
}

@article{temizer2012mortar,
  author  = {Temizer, I. and Wriggers, P. and Hughes, T. J. R.},
  title   = {Three-dimensional mortar-based frictional contact treatment in isogeometric analysis with {NURBS}},
  journal = {Computer Methods in Applied Mechanics and Engineering},
  volume  = {209--212},
  pages   = {115--128},
  year    = {2012},
  doi     = {10.1016/j.cma.2011.10.014}
}

@book{johnson1985contact,
  author    = {Johnson, K. L.},
  title     = {Contact Mechanics},
  publisher = {Cambridge University Press},
  address   = {Cambridge},
  year      = {1985},
  doi       = {10.1017/CBO9781139171731}
}

@article{antolin2019apriori,
  author  = {Antolin, Pablo and Buffa, Annalisa and Fabre, Mathieu},
  title   = {A priori error for unilateral contact problems with Lagrange multipliers and isogeometric analysis},
  journal = {IMA Journal of Numerical Analysis},
  volume  = {39},
  number  = {4},
  pages   = {1627--1651},
  year    = {2019},
  doi     = {10.1093/imanum/dry041}
}

@article{agrawal2025varyingorder,
  author  = {Agrawal, Vishal},
  title   = {Three-dimensional varying-order NURBS discretization method for enhanced IGA of large deformation frictional contact problems},
  journal = {Computer Methods in Applied Mechanics and Engineering},
  volume  = {439},
  pages   = {117853},
  year    = {2025},
  doi     = {10.1016/j.cma.2025.117853}
}

@article{chouly2013nitsche,
  author  = {Chouly, Franz and Hild, Patrick},
  title   = {A Nitsche-based method for unilateral contact problems: numerical analysis},
  journal = {SIAM Journal on Numerical Analysis},
  volume  = {51},
  number  = {2},
  pages   = {1295--1307},
  year    = {2013},
  doi     = {10.1137/12088344X}
}

@article{chouly2015symmetric,
  author  = {Chouly, Franz and Hild, Patrick and Renard, Yves},
  title   = {Symmetric and non-symmetric variants of Nitsche's method for contact problems in elasticity: theory and numerical experiments},
  journal = {Mathematics of Computation},
  volume  = {84},
  number  = {293},
  pages   = {1089--1112},
  year    = {2015},
  doi     = {10.1090/S0025-5718-2014-02913-X}
}

@article{li2025shiftedcontact,
  author  = {Li, Kangan and Gorgi, Andrea and Rossi, Riccardo and Scovazzi, Guglielmo},
  title   = {The Shifted Boundary Method for contact problems},
  journal = {Computer Methods in Applied Mechanics and Engineering},
  volume  = {440},
  pages   = {117940},
  year    = {2025}
}

@article{hughes2005isogeometric,
  title={Isogeometric analysis: CAD, finite elements, NURBS, exact geometry and mesh refinement},
  author={Hughes, Thomas JR and Cottrell, John A and Bazilevs, Yuri},
  journal={Computer methods in applied mechanics and engineering},
  volume={194},
  number={39-41},
  pages={4135--4195},
  year={2005},
  publisher={Elsevier}
}

@book{cottrell2009isogeometric,
  title={Isogeometric analysis: toward integration of CAD and FEA},
  author={Cottrell, J Austin and Hughes, Thomas JR and Bazilevs, Yuri},
  year={2009},
  publisher={John Wiley \& Sons}
}

@article{temizer2011contact,
  title={Contact treatment in isogeometric analysis with NURBS},
  author={Temizer, I and Wriggers, P and Hughes, TJR2796147},
  journal={Computer Methods in Applied Mechanics and Engineering},
  volume={200},
  number={9-12},
  pages={1100--1112},
  year={2011},
  publisher={Elsevier}
}

@article{main2018shifted,
  title={The shifted boundary method for embedded domain computations. Part I: Poisson and Stokes problems},
  author={Main, Alex and Scovazzi, Guglielmo},
  journal={Journal of Computational Physics},
  volume={372},
  pages={972--995},
  year={2018},
  publisher={Elsevier}
}

@article{main2018shifted2,
title = {The shifted boundary method for embedded domain computations. {P}art {II}: {L}inear advection–diffusion and incompressible {N}avier–{S}tokes equations},
journal = {Journal of Computational Physics},
volume = {372},
pages = {996-1026},
year = {2018},
issn = {0021-9991},
author = {A. Main and G. Scovazzi}
}

@article{atallah2020second,
  title={The second-generation shifted boundary method and its numerical analysis},
  author={Atallah, Nabil M and Canuto, Claudio and Scovazzi, Guglielmo},
  journal={Computer Methods in Applied Mechanics and Engineering},
  volume={372},
  pages={113341},
  year={2020},
  publisher={Elsevier}
}

@article{atallah2021shifted,
  title={The shifted boundary method for solid mechanics},
  author={Atallah, Nabil M and Canuto, Claudio and Scovazzi, Guglielmo},
  journal={International Journal for Numerical Methods in Engineering},
  volume={122},
  number={20},
  pages={5935--5970},
  year={2021},
  publisher={Wiley Online Library}
}

@article{atallah2022high,
  title={The high-order shifted boundary method and its analysis},
  author={Atallah, Nabil M and Canuto, Claudio and Scovazzi, Guglielmo},
  journal={Computer Methods in Applied Mechanics and Engineering},
  volume={394},
  pages={114885},
  year={2022},
  publisher={Elsevier}
}

@article{antonelli2024shifted,
  title={The shifted boundary method in isogeometric analysis},
  author={Antonelli, Nicol{\`o} and Aristio, Ricky and Gorgi, Andrea and Zorrilla, Rub{\'e}n and Rossi, Riccardo and Scovazzi, Guglielmo and W{\"u}chner, Roland},
  journal={Computer Methods in Applied Mechanics and Engineering},
  volume={430},
  pages={117228},
  year={2024},
  publisher={Elsevier}
}

@article{atallah2024nonlinear,
  title={Nonlinear elasticity with the shifted boundary method},
  author={Atallah, Nabil M and Scovazzi, Guglielmo},
  journal={Computer Methods in Applied Mechanics and Engineering},
  volume={426},
  pages={116988},
  year={2024},
  publisher={Elsevier}
}

@article{yang2024optimal,
  title={Optimal surrogate boundary selection and scalability studies for the shifted boundary method on octree meshes},
  author={Yang, Cheng-Hau and Saurabh, Kumar and Scovazzi, Guglielmo and Canuto, Claudio and Krishnamurthy, Adarsh and Ganapathysubramanian, Baskar},
  journal={Computer Methods in Applied Mechanics and Engineering},
  volume={419},
  pages={116686},
  year={2024},
  publisher={Elsevier}
}

@article{atallah2021analysis,
  title={Analysis of the shifted boundary method for the Poisson problem in domains with corners},
  author={Atallah, Nabil M and Canuto, Claudio and Scovazzi, Guglielmo},
  journal={Mathematics of Computation},
  volume={90},
  number={331},
  pages={2041--2069},
  year={2021}
}

@article{antonelli2026isogeometric,
  title={Isogeometric multipatch coupling with arbitrary refinement and parametrization using the Gap--Shifted Boundary Method},
  author={Antonelli, Nicol{\`o} and Gorgi, Andrea and Zorrilla, Rub{\'e}n and Rossi, Riccardo},
  journal={Computer Methods in Applied Mechanics and Engineering},
  volume={456},
  pages={118913},
  year={2026},
  publisher={Elsevier}
}

@article{gorgi2026isogeometric,
  author  = {Gorgi, Andrea and Antonelli, Nicol{\`o} and
             Cornejo, Alejandro and Scovazzi, Guglielmo and
             Rossi, Riccardo},
  title   = {The isogeometric {Gap-Shifted Boundary Method}},
  journal = {Computer Methods in Applied Mechanics and Engineering},
  volume  = {462},
  pages   = {119293},
  year    = {2026},
  doi     = {10.1016/j.cma.2026.119293}
}

@article{gonzalez2011implementation,
  title={Implementation of Hertz theory and validation of a finite element model for stress analysis of gear drives with localized bearing contact},
  author={Gonzalez-Perez, Ignacio and Iserte, Jose L and Fuentes, Alfonso},
  journal={Mechanism and Machine Theory},
  volume={46},
  number={6},
  pages={765--783},
  year={2011},
  publisher={Elsevier}
}

@article{beghini2004contact,
    title   = {Analysis of the contact between cubic profiles},
    author  = {Beghini, M. and Santus, C.},
    journal = {International Journal of Mechanical Sciences},
    volume  = {46},
    number  = {4},
    pages   = {609--621},
    year    = {2004},
    doi     = {10.1016/j.ijmecsci.2004.05.001}
}

@article{bruzzone2021nonhertzian,
    title   = {{2D} nonlinear and non-{Hertzian} gear teeth deflection
               model for static transmission error calculation},
    author  = {Bruzzone, Fabio and Maggi, Tommaso and
               Marcellini, Claudio and Rosso, Carlo},
    journal = {Mechanism and Machine Theory},
    volume  = {166},
    pages   = {104471},
    year    = {2021},
    doi     = {10.1016/j.mechmachtheory.2021.104471}
}

@article{sun2020contactmigration,
    title   = {{EHL} Analysis of Spiral Bevel Gear Pairs considering
               the Contact Point Migration due to Deformation under Load},
    author  = {Sun, Xiaoyu and Liu, Yanping and
               Zhao, Yongqiang and Liu, Ming},
    journal = {Mathematical Problems in Engineering},
    volume  = {2020},
    pages   = {2047876},
    year    = {2020},
    doi     = {10.1155/2020/2047876}
}

@article{hu2018skew,
  title={Skew-symmetric Nitsche’s formulation in isogeometric analysis: Dirichlet and symmetry conditions, patch coupling and frictionless contact},
  author={Hu, Qingyuan and Chouly, Franz and Hu, Ping and Cheng, Gengdong and Bordas, St{\'e}phane PA},
  journal={Computer Methods in Applied Mechanics and Engineering},
  volume={341},
  pages={188--220},
  year={2018},
  publisher={Elsevier}
}

@article{kim2009isogeometric,
title = {Isogeometric analysis for trimmed {CAD} surfaces},
journal = {Computer Methods in Applied Mechanics and Engineering},
volume = {198},
number = {37},
pages = {2982-2995},
year = {2009},
issn = {0045-7825},
author = {Hyun-Jung Kim and Yu-Deok Seo and Sung-Kie Youn}
}

@article{schmidt2012isogeometric,
title = {Isogeometric analysis of trimmed {NURBS} geometries},
journal = {Computer Methods in Applied Mechanics and Engineering},
volume = {241-244},
pages = {93-111},
year = {2012},
issn = {0045-7825},
author = {Robert Schmidt and Roland Wüchner and Kai-Uwe Bletzinger}
}

@article{schillinger2012isogeometric,
title = {An isogeometric design-through-analysis methodology based on adaptive hierarchical refinement of {NURBS}, immersed boundary methods, and {T}-spline {CAD} surfaces},
journal = {Computer Methods in Applied Mechanics and Engineering},
volume = {249-252},
pages = {116-150},
year = {2012},
note = {Higher Order Finite Element and Isogeometric Methods},
issn = {0045-7825},
author = {Dominik Schillinger and Luca Dedè and Michael A. Scott and John A. Evans and Michael J. Borden and Ernst Rank and Thomas J.R. Hughes}
}

\end{document}